%% file: main.tex
\documentclass[11pt,a4paper]{article}
\usepackage[T1]{fontenc}
\usepackage{lmodern}
\usepackage[a4paper,margin=26mm]{geometry}
\usepackage{microtype}
\usepackage{amsmath,amssymb,amsthm,mathtools,graphicx}
\usepackage{tikz}
\usetikzlibrary{arrows.meta,positioning}
\usepackage[hidelinks]{hyperref}
\newtheorem{theorem}{Theorem}
\newtheorem{lemma}[theorem]{Lemma}
\newtheorem{corollary}[theorem]{Corollary}
\newtheorem{proposition}[theorem]{Proposition}
\theoremstyle{definition}

\newcommand{\R}{\mathbb R}
\newcommand{\Q}{\mathbb Q}
\newcommand{\poly}{\operatorname{poly}}

\newcommand{\F}{\mathbf F}
\newcommand{\cost}{\operatorname{cost}}
\newcommand{\Wone}{\ensuremath{\mathrm{W}[1]}}
\title{Geometric Graph Editing on the Line\\with Prescribed Proximity Counts}
\author{Bodhayan Roy\\[-.1em]
  \small Indian Institute of Technology Kharagpur
  \and
  Vorapong Suppakitpaisarn\\[-.1em]
  \small The University of Tokyo}
\date{December 2026}
\hypersetup{pdftitle={Geometric Graph Editing on the Line with Prescribed Proximity Counts},pdfauthor={Bodhayan Roy and Vorapong Suppakitpaisarn},pdfkeywords={Geometric editing, proximity counts, semilinear graphs, twin-width, unit interval graphs, unit disk graphs, differential privacy, inverse sensitivity}}
\begin{document}
\maketitle
\input{paper}

\section*{Acknowledgements}
The authors thank Quentin Emmanuel Hillebrand, Sia Susanne Lykke Sejer, and Lukas Retschmeier for helpful discussions.

\input{references}
\section*{AI Statement}
Generative AI (ChatGPT, developed by OpenAI) was used extensively throughout this work, including problem formulation, conjectures, mathematical results and proofs, algorithms, constructions and reductions, complexity analysis, counterexamples, correctness checks, verification code, literature and novelty searches, and writing and revising the manuscript. The authors assume full responsibility for the correctness and originality of the results.
\clearpage
\appendix
\section*{Appendix: Additional proof details}
\input{appendix}

\end{document}

%% file: paper.tex
\input{introduction_new}
\section{A finite universe for continuous edits}\label{sec:normal}
The first step replaces real insertion positions by one finite set of rational coordinates, without guessing the deleted originals. We require a stronger property than preserving only the final pair counts: every affine atom and every point identity is preserved.

\begin{lemma}[Universal affine sample]\label{lem:universe}
For $B\ge1$, a set $U\supseteq P$ of rational coordinates of size at most $(n+1)[24(t+2)]^{B+1}$ can be constructed in $(n+1)(t+2)^{O(B+1)}\poly(B,L)$ bit operations. For any output with at most $B$ insertions, its inserted coordinates can be replaced by points of $U\setminus P$ while preserving their order, their order relative to every original, and all atom truth values on pairs from the union of originals and insertions. In particular, all retained originals, pair counts and the edit cost are preserved.
\end{lemma}

\paragraph*{From signatures to bounded polytopes.}
Fix any feasible configuration with $k\le B$ inserted points $z_1<\cdots<z_k$. Record the truth value of each affine atom on every increasing pair involving an insertion, and all comparisons of inserted points with each other and with \emph{all} originals. The latter include deleted originals; otherwise an insertion could become a retained original. Each recorded condition is one weak or strict inequality in at most two unknowns. Add the order atom $x-y<0$ to the input language.

There are global rational constants $M_0>0$ and $\delta>0$, of bit length polynomial in $B+L$, with the following property: every feasible recorded system has a feasible solution in $[-M_0,M_0]^k$ after replacing every strict row $\alpha z<\beta$ by $\alpha z\le\beta-\delta$. Indeed, choose $H=O(L+1)$ bounding the rational heights of all row coefficients after substituting at most one original. Set $\Lambda=(B+1)!2^{(B+1)(B+2)H}$, $M_0=\Lambda$, and $\delta=1/\Lambda$. A slack-maximization and determinant argument establishes the property (Appendix~\ref{app:margin}). Crucially, these constants do not depend on the signature.

Choose a vertex of the resulting nonempty bounded polytope and a full-rank basis of $k$ tight rows. After undoing possible negations, each tight binary equation is $ax+by=c+\eta\delta$, where $\eta\in\{-1,0,1\}$ and $(a,b,c)$ comes from an original atom or the order atom. If both coefficients are nonzero, the equation gives a pair of inverse affine maps. Let $\mathcal T$ be the alphabet of all such maps, with $|\mathcal T|\le6(t+1)$. Unary tight equations anchor a coordinate at a box boundary, a unary constant, or a value $T(p)$ with $T\in\mathcal T$ and $p\in P$. Let $A_0$ contain all originals, both box boundaries and all possible unary constants; $|A_0|\le n+3t+2$.

\begin{figure}[tb]
 \centering
 \includegraphics[width=.88\linewidth]{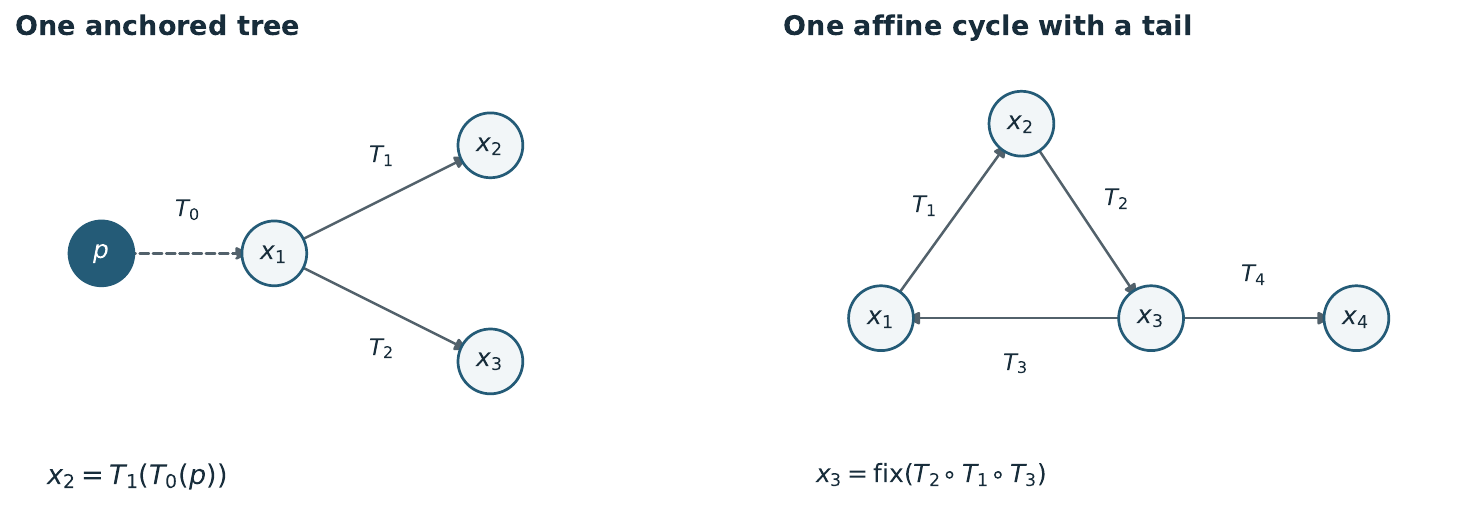}
 \caption{Two possible components of the tight affine basis. An anchored tree propagates one anchor; a cycle determines its own anchor through a fixed-point equation.}
 \label{fig:basis}
\end{figure}

\paragraph*{The affine-basis graph.}
Build a multigraph on the $k$ unknowns, with a binary basis row as an edge and a unary row as an anchor at its variable. Within a connected component with $v$ variables, $e$ edges and $u$ anchors, full rank and independence imply $e+u=v$. Since $e\ge v-1$, either the component is a tree with one anchor, or it has exactly one cycle and no anchor (Figure~\ref{fig:basis}). This simple observation eliminates the need to enumerate tuples of original points.
In the tree case, each coordinate is a composition of at most $v$ maps applied to an element of $A_0$, allowing one initial map if the anchor was $T(p)$. In the unicyclic case, going around the cycle yields a nonempty affine word $W$ with $z=W(z)=\alpha z+\beta$. Necessarily $\alpha\ne1$: otherwise the cycle is inconsistent or dependent. Thus its fixed point is $\beta/(1-\alpha)$. Following the tree path to any other coordinate gives $V(\operatorname{fix}(W))$, where $|W|+|V|\le v$. Parallel edges give a length-two cycle and are covered. Rows with zero coefficients have already been treated as unary or constant.

\paragraph*{Enumerating words instead of bases.}
Take $U$ to be the union of $V(a)$ for $a\in A_0$, $|V|\le B$, and $V(\operatorname{fix}(W))$ for $1\le |W|$, $|W|+|V|\le B$ and slope of $W$ different from one. All words use $\mathcal T$. With $C=6(t+1)$, the number of candidates before deduplication is at most
\[
 (n+3t+2)\sum_{j=0}^B C^j+\sum_{j=1}^B jC^j
 \le (n+1)[24(t+2)]^{B+1}.
\]
Every chosen vertex coordinate occurs in this enumeration, while its tightened system preserves the signature. Products and sums along words of length at most $B$, and the cycle fixed-point calculation, have polynomial bit complexity per word in $B+L$. This proves Lemma~\ref{lem:universe}.

The complete-signature sampling bound cannot always be polynomial in $B$. Fix the two predicates $y=2x$ and $y=2x+1$ on increasing pairs, and $P=\{1\}$. For each binary string of length $B$ the recurrence $z_0=1$, $z_i=2z_{i-1}+b_i$ gives a distinct complete signature whose successive equalities force every coordinate. The final coordinate ranges over $2^B$ values. Thus a sample with the complete-signature guarantee of Lemma~\ref{lem:universe} can require at least $2^B$ coordinates even for a fixed language. This is a limitation of the sampling guarantee, not an algorithmic lower bound for aggregate-count editing.

\section{One contraction sequence for all pair relations}\label{sec:contraction}
The finite universe alone does not suffice: selecting up to $B$ edits by brute force still takes $|U|^{O(B)}$ time. We exploit its order to construct a common representation of all relations.

Partition the increasingly ordered universe $U$ into consecutive nonempty bags. Call a pair of distinct bags \emph{mixed} (or red) if the vector of $q$ relation indicators is nonconstant on their Cartesian product. Otherwise it has a uniform relation vector. The red degree of a bag is the number of other bags with which its interaction is mixed. We start with singleton bags and repeatedly merge two neighboring bags until one remains.

\begin{lemma}[Simultaneous interval contraction]\label{lem:contraction}
For $t$ affine atoms, a sequence of adjacent merges with red degree at most $D=64t^2$ throughout is constructible in polynomial time. The same sequence works simultaneously for all Boolean formulas using these atoms.
\end{lemma}
\begin{proof}
For $t=0$ all relations are constant. Otherwise consider a partition with $k$ bags. For a single atom $ax+by\mathrel{\triangleleft}c$ with both coefficients nonzero, order row bags by increasing $ax$ and column bags by decreasing $by$. Two mixed rectangles cannot have row indices $i<i'$ and column indices $j>j'$: all values in the first rectangle would be smaller than all in the second, so both cannot straddle the threshold. Mixed rectangles therefore form a chain in the product order and number at most $2k-1$. A unary atom is mixed in at most $k$ rectangles. A red interaction requires a mixed atom in the appropriate increasing-order rectangle. Hence the number $e$ of red bag pairs is at most $2tk$.

For neighboring bags $A,B$, say that an external bag $C$ has a \emph{birth} at their merge if both $AC$ and $BC$ are uniform and their vectors differ. Only a birth can increase an old bag's red degree. Fixing one representative per bag, each atom changes value at most once along the bags left of $C$ and at most once along those to its right. Every birth is detected by a change at representatives. Thus each bag has births at at most $2t$ candidate merges.

More generally, suppose $e\le\alpha k$ and each bag has at most $\beta$ births. For a candidate boundary $AB$, let $J(A,B)$ denote its birth set and let $l(A,B)=\deg(A)+\deg(B)+|J(A,B)|$. The merged bag has degree at most $l(A,B)$. Summing over all adjacent candidate pairs gives
\[
 \sum l(A,B)\le4e+\sum_C b(C)\le(4\alpha+\beta)k,
\]
where $b(C)$ counts births at $C$. Inductively assume every current degree is at most $D$. There are at most $2\alpha k/D$ saturated bags of degree $D$. At most $2\alpha\beta k/D$ boundaries create births at them, and at most $(4\alpha+\beta)k/D$ boundaries have $l(A,B)>D$. If $D>2(4\alpha+\beta+2\alpha\beta)$, fewer than $k/2\le k-1$ boundaries are bad for $k\ge2$. Merge a remaining pair: the new degree is at most $D$, and no saturated old bag increases. All other degrees increase by at most one. Taking $\alpha=\beta=2t$ and $D=64t^2$ proves the invariant, starting with degree zero.

A direct implementation computes the initial vectors and scans candidate boundaries. After a merge an interaction is red exactly if an old interaction is red or the two old uniform vectors differ. The total construction time is polynomial in $|U|$, the relation descriptions and the coordinate bit length.
\end{proof}

\section{Computing the exact local spectrum}\label{sec:algorithm}
We now have a finite universe and a bounded-degree red graph at every stage. The remaining difficulty is that deletions and insertions can cancel numerically, and we need all attainable exact vectors, not just extremal values. Our dynamic program extends population-based optimization on contraction sequences to signed edits and multiple resources.

\paragraph*{Signed count changes.}
For an edited coordinate $x\in U$, define its sign $\sigma(x)=-1$ if $x\in P$, and $+1$ otherwise. Its unary contribution to statistic $h$ is $w_h(x)=\sigma(x)\sum_{p\in P\setminus\{x\}} E_h(x,p)$, where relation indicators are interpreted as zero or one. Toggling an edit set $S\subseteq U$ produces $P\triangle S$. Expanding the membership products yields
\begin{equation}\label{eq:score}
 F_h(P\triangle S)-F_h(P)=R_h(S):=
 \sum_{x\in S}w_h(x)+\sum_{\{x,y\}\subseteq S}\sigma(x)\sigma(y)E_h(x,y).
\end{equation}
The correction term counts interactions of two edits exactly. For example, a pair of deleted originals would otherwise be subtracted twice. For at most $B$ edits, the score vector $R(S)$ belongs to $[-M,M]^q$, where $M=Bn+\binom B2$. This bounded range, rather than a bound on the numerical targets, controls the resource tables.

\paragraph*{States.}
At a contraction stage, for each nonempty red-connected set $T$ of at most $B$ occupied bags, store deletion and insertion populations $d_A,i_A$ for $A\in T$. Require $d_A+i_A>0$ and $\sum_A(d_A+i_A)\le B$. The table $\mathcal V(T,\mathbf d,\mathbf i)$ consists of the exact vectors $R(S)$ of all selections in these bags with precisely those populations. All contributions internal to the selection are included, not only red interactions. A bag with equal positive deletion and insertion populations is still occupied. Initially only singleton supports occur: for the sole available edit at coordinate $x$, the table contains $w(x)$ for its allowed sign and is empty for all other populations. The empty selection has score zero.

\paragraph*{Recurrence.}
When $A,B$ merge to $Z$, states not containing $Z$ are unchanged. In a new connected support containing $Z$, distribute its two populations between $A$ and $B$ in all possible ways, omitting empty children. Decompose the resulting old support into its red-connected components $C_1,\ldots,C_\ell$. For two unions $C,C'$ of disjoint old components, their cross contribution is
\[
 K_h(C,C')=\sum_{X\in C,\,Y\in C'}\theta_h(X,Y)(i_X-d_X)(i_Y-d_Y),
\]
where $\theta_h(X,Y)$ is the uniform relation indicator between the old bags. It is defined because different red components have no red interaction. Consequently every realization of the same populations gives the same cross contribution.

Start with the singleton zero-vector set; process the old components one at a time. When adding $C_j$, take the Minkowski sum with its old table and translate by $K(C_1\cup\cdots\cup C_{j-1},C_j)$. The union over all child splits is the new table. The invariant is exact: any chosen old witnesses combine into a valid selection with the stated populations, and every new selection decomposes into such witnesses. Intermediate scores remain in the full signed box $[-M,M]^q$; clipping them to a desired final score would be unsound. Keeping the entire exact support also avoids assuming that it is an interval. At the final one-bag stage, the tables over all $(d,i)$ with $d+i\le B$ contain every attainable change. Add $\F(P)$, retain the least $d+i$ for each profile, and recover a witness by storing predecessor choices.

\paragraph*{Single-exponential accounting.}
A graph of maximum red degree $D$ has at most $(D+1)^{O(B)}$ connected supports of size at most $B$ containing a specified bag: enumerate depth-first walks of length at most $2B-2$ and deduplicate their visited sets. Only supports containing the newly merged bag require processing; initial singleton states cost $O(|U|)$. For a support of $s\le B$ bags, the population assignments are bounded by $\binom{B+2s}{2s}\le2^{3B}$, using weak compositions instead of labels for individual edits. Each state considers at most $(B+1)^2$ splits and at most $B$ component convolutions. Each score table has at most $(2M+1)^q$ entries. The running time after constructing the sequence is therefore
\[
 |U|(D+1)^{O(B)}2^{O(B)}\poly(B,q)(2M+1)^{2q}.
\]
Preprocessing and coordinate arithmetic cost a fixed polynomial in $|U|$, the descriptions and the polynomial bit length of the coordinates. Substituting Lemmas~\ref{lem:universe} and~\ref{lem:contraction} proves the bound in Theorem~\ref{thm:main}(1). For $B=0$, simply evaluate $\F(P)$. Every continuum solution has a normalized counterpart by Lemma~\ref{lem:universe}; conversely any finite-universe solution is a real solution. Hence the algorithm is exact on the original continuous domain. The minimum cost reported for any returned profile is its unrestricted minimum, since any cheaper solution would also lie within the budget. The number of returned witnesses is bounded by the number of score vectors, and each witness consists of at most $B$ edits.

\input{unitdisk_main}
\input{scale_boundary_main}
\input{scalar_approx_main}
\input{scalar_connections_main}
\input{sparse_targets_main}
\input{privacy_main}

%% file: introduction_new.tex
\begin{abstract}
We study the minimum number of point insertions and deletions needed to realize prescribed geometric pair counts. On the line, for a fixed number of statistics specified by a fixed number of rational affine comparisons, we compute every profile attainable within edit budget $B$, with optimal costs and rational witnesses, in $2^{O(B)}\poly(n,L)$ time. Insertions may be arbitrary real points. Our geometric ingredient is a universal finite sample, constructed by decomposing tight affine bases into anchored trees and cycles; a common interval contraction then permits exact signed-count optimization. This tractability has two independent limits: even one closed unit-proximity count is \Wone-hard by $B$ in the plane, and an input number of distance scales makes the line problem \Wone-complete jointly in the budget and number of scales. Even with four-point components, multiscale editing is strongly NP-complete and admits no PTAS unless $P=NP$. In contrast, for one radius on the line we give an exact-target EPTAS and establish polynomial reductions linking exact editing to prescribed-cardinality induced-edge selection and unit-interval MaxCut. The algorithm also enables exact sampling from a differentially private distribution over multiscale profiles without a public bound on dataset size.
\end{abstract}

\section{Introduction}\label{sec:intro}
The number of pairs of points within a distance $r$ is a simple statistic of spatial concentration. Counts at several radii capture concentration at different scales; on the line they can summarize, for example, the times of recorded events or positions along a route. We ask an inverse question: which profiles can result if some of the points are missing or spurious? The task is to compute the exact local spectrum, not just the worst possible change of an individual count. It differs from reconstructing point sets from distance data~\cite{turnpike}, because the existing configuration and the cost of changing it are part of the problem.

Even one-dimensional geometry matters after the counts have been computed. At radii $1$ and $3/2$, the sets $\{0,1/5,2/5,10\}$ and $\{0,4/5,8/5,12/5\}$ both have profile $(3,3)$. The second reaches $(2,2)$ by deleting an endpoint. For the first, one deletion removes either zero or two pairs and one insertion cannot reduce a count; deleting a clustered point and inserting near the isolated point achieves the target in two edits. Thus identical profiles can have different edit distances to the same target, and deletion-only editing need not be optimal even for decreasing counts.

\paragraph*{Problem and notation.}
The input is an explicit set $P\subseteq\Q^d$ of $n$ distinct points and $q\ge1$ symmetric pair relations $E_1,\ldots,E_q$. For a finite real point set $Q$, let
\[
 F_h(Q)=\sum_{\{x,y\}\subseteq Q}\mathbf1[E_h(x,y)],\qquad
 \F(Q)=(F_1(Q),\ldots,F_q(Q)),\qquad \cost_P(Q)=|P\triangle Q|.
\]
Each insertion or deletion costs one; replacing a point costs two. There are no multiplicities or pair weights. Inserted coordinates are not restricted to a candidate set. Define
\begin{equation}\label{eq:spectrum}
 \rho_P(\mathbf a)=\min_{Q:\F(Q)=\mathbf a}|P\triangle Q|,
 \qquad \mathcal S_B(P)=\{\F(Q):|P\triangle Q|\le B\}.
\end{equation}
An unattainable target has distance $+\infty$. Exact editing asks whether $\rho_P(\mathbf a)\le B$; the spectrum problem asks for all profiles in $\mathcal S_B(P)$, their minimum costs, and realizing edits. We write $L$ for the binary input length, and $m_r$ for the count of unordered pairs at distance at most $r$ on the line.

\paragraph*{Dimension: from continuous geometry to exact finite optimization.}
On the line, specify each relation on increasing pairs $x<y$ by a Boolean formula in rational affine atoms $a_jx+b_jy\mathrel{\triangleleft_j}c_j$, with $\triangleleft_j\in\{<,\le\}$. Let $t$ count the atoms across all formulas. This language includes nested distance thresholds, bands and position-dependent affine windows; coefficients are part of the input, and formulas need not be nested. Equality uses two weak inequalities.

\begin{theorem}[Dimensional boundary]\label{thm:main}
The following hold for exact editing of unweighted geometric pair counts.
\begin{enumerate}
\item On the line, the complete spectrum for $q$ relations using $t$ affine atoms, with minimum costs and rational witnesses, is computable in
\[
 (t+2)^{O(B+1)}(n+B+t+2)^{O(q+1)}\poly(L)
\]
bit operations. Witness coordinates have bit length polynomial in $B+L$. Thus the problem is single-exponential FPT in $B$ for fixed $q,t$.
\item In each fixed dimension $d\ge2$, exact editing of the single statistic
\[
 C_d(Q)=\#\{\{x,y\}\subseteq Q:\|x-y\|_2\le1\}
\]
is \Wone-hard by $B$ on rational inputs with polynomial coordinate encoding. Every feasible output within budget in the reduced instances deletes exactly $B$ originals and inserts none.
\end{enumerate}
\end{theorem}

For part (1), a tight affine basis on the inserted coordinates decomposes into anchored trees and unicyclic components. Enumerating short affine words, instead of tuples of originals, yields a sample of size $(n+1)(t+2)^{O(B+1)}$ independent of which originals are deleted. On that sample a simultaneous interval contraction has bounded mixed degree. The ensuing signed-population dynamic program preserves every attainable vector, including cancellation between insertions and deletions. In the plane, intersecting rank-consistency cycles and degree equalization instead give a fixed-threshold hardness reduction. The same planar construction proves budget-parameter hardness of Partial Vertex Cover on represented unit-disk graphs. Deletion-only exact editing is \Wone-complete (Appendix~\ref{app:membership}); we do not claim membership for unrestricted real insertions in the plane.

\paragraph*{Scale and the scalar frontier.}
The second boundary is independent of dimension. Theorems~\ref{scale-thm-joint} and~\ref{scale-thm-density} establish joint $(B,q)$-parameter hardness for nested thresholds and a constant-density obstruction even when every outer component has four vertices. With one radius, in contrast, an exact-target EPTAS is possible (Theorem~\ref{thm:approx-scalar}). Nevertheless the scalar decision problem contains unit-interval MaxCut, through a many-one equivalence with exact induced-edge selection at prescribed cardinality and a geometric compiler for bounded unary costs. This holds even when the optimum for the relaxed at-most-count problem and a witnessing deletion set are supplied (Section~\ref{sec:scalar-connections}). Neither the unrestricted scalar classification nor the classification for two fixed numerical radii is settled here. We also obtain global FPT in the largest target count for nested profiles, even with unbounded deletions, and an application to exact private sampling.

\paragraph*{Relation to prior work.}
For a single threshold, reducing the count to at most $a$ is Partial Vertex Cover on the original proximity graph: insertions can simply be dropped. Work on this problem includes~\cite{kneis2008,cai2008}. Equality and simultaneous counts require additional information. Tight equalities and perturbation are used for homogeneous constraint-language sampling in~\cite{sampling2022}; affine paths and cycles also occur in two-variable linear inequalities~\cite{tvpi}. Our sample is anchored to the given input, handles nonhomogeneous comparisons with input coefficients, and preserves identities as well as truth values. Compact representations of semilinear graphs are studied in~\cite{semilinear}. Qualitative bounded twin-width of the ordered affine matrices follows from~\cite{tww4}; we give a direct common adjacent contraction with explicit width. The graph DP builds on contraction-sequence optimization~\cite{tww3} and population corrections for Partial Vertex Cover~\cite{balaban2025}, but computes exact signed resource vectors with single-exponential budget dependence. The planar proof adapts Marx's rank-comparison geometry~\cite{marx2005}; degree equalization and the forced edit interpretation are the additional steps. Further comparisons with subset optimization, ordered embedding and privacy appear at the relevant results.

%% file: unitdisk_main.tex
\section{Hardness for ordinary planar proximity}\label{sec:diskhard}
We reduce from Clique on a regular graph $G$ with $s$ vertices and degree $d$, requesting a clique of size $k\ge3$. This source is \Wone-hard\cite{cai2008,cygan2015}; a parameter-preserving regularization is recalled in Appendix~\ref{app:disk}. Set $M=sd$ and $S=sM$. Every point block contains $S$ main points labelled by rank pairs $(a,b)\in[s]^2$. Full, identity, reversal, and adjacency blocks permit all pairs, $(a,a)$, $(a,s+1-a)$, and ordered edges of $G$, respectively. Multiplicities make every rank occur exactly $M$ times in each coordinate.

The blocks lie on the boundaries of $2k$ lattice rectangles, with $B=45k^2+19k$ distinct occupied lattice points. A rational perturbation of a slight lattice expansion makes each block a clique. Horizontally consecutive blocks have an edge exactly when the left rank exceeds the right rank; vertically, exactly when the lower rank exceeds the upper rank. All other blocks are anticomplete. These comparisons have strict geometric margins for the closed unit-distance threshold.

\begin{figure}[tb]
\centering\includegraphics[width=.68\linewidth]{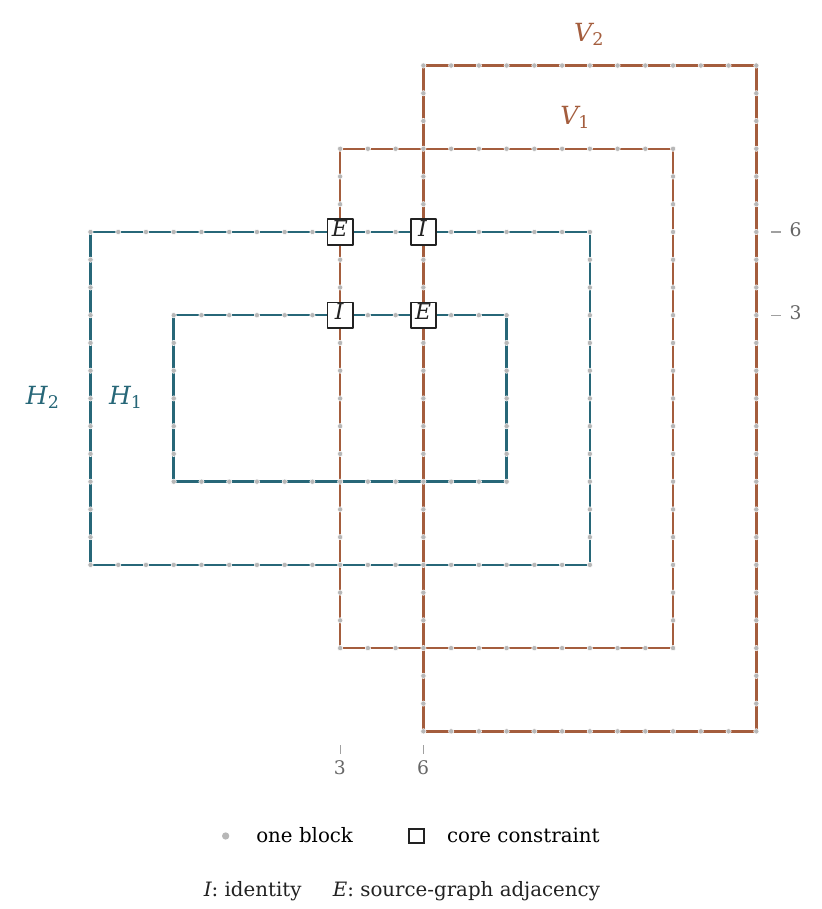}
\caption{Rectangular consistency cycles for $k=2$. Identity ($I$) and adjacency ($E$) blocks at the boxed crossings encode the source clique; all coordinates and padding clouds are specified in Appendix~\ref{app:disk}.}
\label{fig:disk}
\end{figure}

An independent choice in every block has nondecreasing horizontal and vertical ranks. Identity and reversal corners close these inequalities around each rectangle and force equality. The row and column rectangles carry values $x_i$ and $y_j$; core crossing $(i,j)$ selects $(x_i,y_j)$. Diagonal identity blocks force $x_i=y_i$, and off-diagonal adjacency blocks force a $k$-clique. Conversely a source clique extends to independent choices through all full blocks. This is the rank-comparison mechanism of Marx\cite{marx2005}.

Balanced populations make every main point in a four-way block have degree $D=M(3s-2)-1$. Degree-two blocks are lower by $K=M(s-1)$. Add a private $K$-point clique to each such block: rational perpendicular or outward displacement makes it adjacent to precisely that block's main points. Every main now has degree $D$, and every satellite has smaller degree. The full rational separation calculation appears in Appendix~\ref{app:disk}.

Prescribe $A=C_2(P)-BD\ge0$. For any edited output $Q$ and deleted-original set $X=P\setminus Q$,
\begin{equation}\label{eq:diskforce}
 C_2(P)-C_2(Q)\le\sum_{x\in X}\deg_P(x)-e_P(X)
 \le D|X|\le DB.
\end{equation}
Equality forces $B$ deletions, all of maximum-degree mains and with no internal edge. The budget leaves no insertion. As the mains partition into $B$ cliques, this is one independent choice per block, equivalent to a source clique. The construction uses $O(k^2s^3)$ distinct rational points with polynomial coordinate encoding, proving Theorem~\ref{thm:main}(2). The same extremal loss proves hardness for the at-most-count version.

%% file: scale_boundary_main.tex
\section{The number of distance scales is a second boundary}
\label{scale-sec-main}
The fixed-language assumption in Theorem~\ref{thm:main} has a
complexity-theoretic explanation even for nested distance thresholds.
Write $m_r(Q)=\#\{\{x,y\}\subseteq Q:|x-y|\le r\}$.

\begin{theorem}[Joint scale and budget complexity]\label{scale-thm-joint}
For input radii $0<r_1<\cdots<r_q$ on the line, exact editing is
\Wone-complete parameterized by $(B,q)$, and is solvable in
$f(B,q)(n+1)^{O(\min\{B,q\})}\poly(L)$ time for $B,q\ge1$.
For every fixed rational $\eta>0$, hardness holds for equally spaced
radii in $[1,1+\eta]$, equal-sized clique components at the largest radius,
and an unchanged shortest-radius count. Every successful edit within budget in the
reduced instances consists of exactly $B$ deletions.
\end{theorem}

The upper bound combines sample enumeration with Theorem~\ref{thm:main}.
For membership, the signed score identity~\eqref{eq:score} becomes a
bounded-arity constraint system. For hardness, realize exact-cardinality
vector sum: one point represents each item, its leaves in successive
bands encode its coordinates, and a slack coordinate equalizes total
annular degree. Appendix~\ref{scale-app-main} gives both reductions.

Define $\mu_R(P)=\max_{x\in\R}|P\cap[x-R,x+R]|$.
\begin{theorem}[Hardness at constant local density]\label{scale-thm-density}
For every fixed rational $\eta>0$, exact multiscale editing is strongly
NP-complete even for $B\ge1$, $q=3B+1$, equally spaced radii
$r_j=1+j\delta/(3B)$ with $\delta=\min\{\eta,1/10\}$, outer components
$K_4$, $\mu_R(P)=4$, an unchanged shortest-radius count, and a loss of
one pair in each subsequent band, from three to two. The reduction uses
a polynomial rational grid. Hardness holds even with $n=12B$ and
$m_{r_j}(P)=9B+3j$, $a_j=9B+2j$.
On the broader family above (without fixing $n$ or the short count),
minimizing edit cost with exact targets has no PTAS unless $P=NP$.
\end{theorem}

\paragraph*{Four points suffice.}
Reduce from restricted Exact Cover by Three-Sets, with $3B$ elements, each in precisely three triples~\cite{gonzalez1985}. Counting incidences gives $3B$ triples. For triple $S_i$, use a main at $5i$ and a leaf at $5i+1+(h-1/2)\delta/(3B)$ for each $h\in S_i$. The leaves are mutually short; the three main-to-leaf edges lie in their respective element bands. At the largest radius $R$, each gadget is $K_4$, and components are separated by more than $2R$. The resulting cumulative counts are $9B+3j$. Deleting the mains of an exact cover gives $9B+2j$. Conversely, any edited configuration realizing the target must destroy an original edge in every long band, since insertions cannot destroy an edge whose endpoints survive. Associate each deleted original with its gadget's triple. These triples cover all $3B$ elements, so a budget-$B$ output implies an exact cover. The total long loss $3B$ and maximum original annular degree three also force every budget-$B$ solution to delete exactly $B$ originals. This proves the decision result, including membership in NP on the restricted family and polynomial grid size.

For the approximation claim, a bounded-occurrence three-dimensional matching gap~\cite{petrank1994,bansal2016} implies a constant gap for minimum cover: a cover of size $s$ with a maximal disjoint subfamily of size $t$ covers at most $2s+t$ elements. If a matching covers at most a $(1-\gamma)$ fraction of the elements, with fixed $\gamma>0$, then $3B\le2s+(1-\gamma)B$ gives $s\ge(1+\gamma/2)B$. Perfect coverage has cost $B$, whereas every edited output in the negative case has at least that larger cover cost. Padding with separated four-point cliques, each having one long edge in a deficient band and five short edges, fills missing occurrences without lowering the cover bound. Details and gap preservation are in Appendix~\ref{scale-app-main}. For outer components of at most three vertices, weighted matching solves the deletion-only problem with unchanged short count when $R<2r_0$, and unrestricted editing at saturated long loss $2B$ for arbitrary ratios (Proposition~\ref{scale-prop-three}). These restrictions do not classify the general three-point case.

%% file: scalar_approx_main.tex
\section{Approximating the optimum while preserving a scalar target}
\label{sec:approx-scalar}
For one proximity threshold, the unrestricted optimum admits an efficient
approximation scheme even when neither the edit budget nor the target is
small. The prescribed pair count is satisfied exactly.

\begin{theorem}[Exact-target scalar EPTAS]\label{thm:approx-scalar}
Let $P\subseteq\Q$ be finite, let $r>0$ be rational, and let $a\ge0$ be a
binary integer. For every rational $0<\varepsilon\le1$, a rational
configuration $Q$ satisfying
\[
 m_r(Q)=a,
 \qquad |P\triangle Q|\le(1+\varepsilon)\rho_P(a)
\]
can be computed in
$2^{O(\varepsilon^{-1}\log(2/\varepsilon))}\poly(L)$ bit operations.
Here $m_r$ counts pairs at distance at most $r$, and $L$ includes the
accuracy encoding. For $a<m_r(P)$ the output is explicit and contains at
most $n+1$ points. For larger targets it has polynomially many explicit
points and at most one finite rational arithmetic progression.
\end{theorem}

The main discrete ingredient is an EPTAS for minimum-cardinality partial
vertex cover on represented unit interval graphs: it covers a prescribed
number of edges and approximates the number of selected vertices. Related
schemes for Sparsest $k$-Subgraph~\cite{watrigant2014} approximate a different
objective. Our proof uses the fractional-order population representation
underlying bubble algorithms~\cite{kratochvil2021} and balanced approximate
dynamic programming~\cite{lampis2014}.
Recent interval-graph schemes for maximum coverage~\cite{alimi2026}
and Max-Cut~\cite{ahmadzadeh2026} also approximate objective values.

Scale $r$ to one and partition the line into unit cells. For every shift,
assign each edge to the block of $h$ cells containing its leftmost endpoint
cell; include one additional cell as a right halo. Some shift duplicates
at most a $1/h$ fraction of the optimum selected vertices. Within a block,
sort points by fractional part, with ties in decreasing cell order. Across
any cut, each pair of cell types is complete or anticomplete. A balanced
dynamic program rounds deletion populations upwards by adding actual
vertices. Coverage therefore never decreases, and the stored witnesses
meet the original quota. Choosing $h=O(1/\varepsilon)$ and rounding by
$1+O(\varepsilon/\log(n+2))$ gives the stated running time.

To obtain an exact scalar count, first delete enough originals to leave
at most $a$ pairs, then restore any deletions that preserve this bound.
If a deficit remains, every still-deleted original has more neighbors than
that deficit. A nearby new point loses at most one such neighbor; moving
it along the line realizes every intervening degree. One insertion repairs
the deficit exactly. Small optima are solved exactly before this repair;
increasing targets have a direct polynomial-time insertion formula.
Appendix~\ref{app:approx-scalar} proves these statements, including the
binary-large output representation and an elementary scalar budget
algorithm independent of the general contraction machinery.

The scalar problem also admits an exact algorithm parameterized by the
requested count decrease. With $C=\max\{m_r(P)-a,0\}$, the optimum and
a witness are computable in $2^{O(\sqrt C)}\poly(L)$ bit operations
(Theorem~\ref{thm:approx-shortfall}). Its proof combines the elementary
budget algorithm with a high-degree/low-degree decomposition and an
exact sweep on the remaining low-degree unit interval graph.

\begin{corollary}\label{cor:approx-plane}
Unless $\mathrm{FPT}=\Wone$, exact scalar proximity editing in the plane
has no EPTAS, even for the fixed unit threshold and decreasing targets.
\end{corollary}
Indeed, applying an EPTAS with $\varepsilon=1/(2B)$ to the instances of
Theorem~\ref{thm:main}(2) would decide whether the integer optimum is at
most $B$ in fixed-parameter time. This implication does not exclude a PTAS.

%% file: scalar_connections_main.tex
\section{Exact scalar editing and unit-interval graph problems}\label{sec:scalar-connections}
Normalize the radius to one and write $m=m_1$. Define the relaxed deletion optimum $D_P(a)=\min\{|X|:X\subseteq P,\ m(P\setminus X)\le a\}$. For $a<m(P)$, the repair argument in Section~\ref{sec:approx-scalar} gives $D_P(a)\le\rho_P(a)\le D_P(a)+1$. The small gap does not make deciding exact equality easy: the following results show that the entire scalar decision problem can be encoded in this last choice.

\begin{theorem}[Scalar complexity transfers]\label{thm:scalar-main}
At radius one on the line, the following decision problems are polynomial-time many-one equivalent:
\begin{enumerate}
\item exact insertion/deletion editing;
\item selecting exactly $k$ vertices inducing exactly $a$ edges in a unit interval graph;
\item deciding whether $\rho_P(a)=D_P(a)$ or $D_P(a)+1$, given $a<m(P)$, the value $D_P(a)$, and a witnessing optimal relaxed deletion set.
\end{enumerate}
Maximum Cut and the prescribed-cut-side-size variant on unit interval graphs polynomially many-one reduce to each of these problems.
\end{theorem}

\paragraph*{Exact subsets and guard cliques.}
\textsc{Exact Subset} asks if a represented unit interval graph has a $k$-vertex induced subgraph with exactly $a$ edges. Theorem~\ref{thm:scalar-equivalence} proves polynomial many-one equivalence to scalar editing. To force retained cardinality and rule out insertions, place separated guard cliques of size $M=n+\binom n2+2$ so that every original sees exactly two cliques in full. A shifted, slightly expanded grid guarantees these incidences without moving the originals. Write $H$ for the total number of guard edges. Request $H+2Mk+a$ edges with budget $n-k$. If a selection omits $h$ guards and retains at least $k+h+s$ originals, then its count is at least $H+2Mk+2Ms+(M+1-n)h$. Thus any omission of a guard or any excess retained point overshoots the target (for $0\le a\le\binom n2$). All guards remain and the budget forces exactly $n-k$ original deletions. Conversely any exact $k$-subset realizes the target. For the reverse reduction, an isolated reservoir encodes the repair alternative: a $k$-subset with exactly $a$ edges or a $(k+1)$-subset with at most $a$ edges (Appendix~\ref{app:scalar-equivalence}). A second guard construction, in which neighboring guard cliques are completely joined, supplies a strict relaxed undershoot. Consequently \textsc{Exact Subset} is equivalent even to the promised decision between $D_P(a)$ and $D_P(a)+1$ with an optimal relaxed deletion set given (Corollary~\ref{cor:scalar-global-known-d}).

\paragraph*{Compiling unary costs.}
Theorem~\ref{thm:scalar-unary} extends the guard construction to simulate bounded integer vertex weights: exact selection with objective $m(S)+\sum_{v\in S}w_v$ reduces to unweighted \textsc{Exact Subset}. For $|w_v|\le W$, the construction has $O(n^4(W+1))$ points. It uses a fine grid of guard blocks and a graph-preserving fractional-order normalization of the source. Each source vertex sees a window of $2\ell$ blocks, where $\ell=n+1$; small population adjustments make its guard degree $D_0+w_v$. The distinct right endpoints of the windows allow triangular elimination: the next adjustment is its desired weight minus the sum of earlier adjustments in its window. The earlier pivots form a consecutive suffix, so all prefix sums have absolute value at most $nW$. Adding a common baseline and sealing the endpoint blocks gives every guard a degree high enough that omitting any guard forces the count below the target band. Thus the target witnesses correspond exactly to source witnesses. The weight dependence is numerical, not polynomial in $\log W$ (Appendix~\ref{app:scalar-unary}).

\paragraph*{The cut connection.}
Maximum Cut is NP-complete on general interval graphs~\cite{adhikary2021}; its exact unit-interval complexity is a longstanding open question~\cite{kratochvil2021,george2025}. Our reduction (Corollary~\ref{cor:scalar-maxcut}) encodes a cut by the pair $(d,a)$ of degree sum and induced-edge count on one side: its size is $d-2a$. Choose $L_0=m(P)+1$ and give each vertex weight $L_0\deg(v)$. Let $M_0=2L_0m(P)+m(P)$ and $H_0=2M_0+1$. For a requested cut size at least $c$, add an isolated selector of weight $H_0-L_0d-a$ for every $0\le d\le2m(P)$, $0\le a\le m(P)$ with $d-2a\ge c$, plus $n$ isolated zero-weight fillers. At cardinality $n+1$, target $H_0$ forces exactly one selector: every original subset contributes at most $M_0$, while every selector contributes at least $M_0+1$. The residual equation determines both $d$ and $a$ because $a<L_0$. Conversely any acceptable cut extends by its selector and fillers. The weights and number of selectors are polynomially bounded; the unary compiler and the exact-subset equivalence finish the reduction. The same holds for a prescribed cut-side size. Standard unit-interval recognition and rational representation~\cite{corneil1995} allow this to start from an abstract unit interval graph: shrink all distances slightly to make edge inequalities strict, then perturb coincident vertices by distinct sufficiently small rational amounts. Hence a polynomial scalar-editing algorithm would solve unit-interval MaxCut. The implication does not prove hardness of MaxCut or settle its complexity.

%% file: sparse_targets_main.tex
\section{Global editing toward a sparse profile}\label{sec:sparse-target}
The edit budget need not be small when the desired profile is sparse: many
original points may have to be deleted. For nested proximity counts, the
number of pairs in the target gives a different parameterization, without
fixing the number of radii.

\begin{theorem}[Sparse-target editing]\label{thm:sparse-target}
Let $P\subseteq\Q$ have $n$ distinct points, let
$0<r_1<\cdots<r_q$ be rational radii, and let
$0\le a_1\le\cdots\le a_q=A$ be an integer target.
For $F_j(Q)=\#\{\{x,y\}\subseteq Q:|x-y|\le r_j\}$, the unrestricted
minimum edit cost $\rho_P(\mathbf a)$ and a realizing rational point set
are computable in
\[
 2^{O(A\log(A+2))}(n+1)\poly(L)
\]
bit operations. Here $L$ includes all $q$ radii and target entries;
neither $q$ nor the number of deletions is fixed. The witness uses at most
$2A$ insertions, with coordinate bit length $O(L+\log(A+2))$.
\end{theorem}

In an optimum, no inserted point is isolated at the largest radius, so at most $2A$ insertions are needed. Keep only the first and last radii of each constant target run, leaving at most $2(A+1)$ thresholds. A distance-specific sampling lemma yields $(n+1)2^{O(A)}$ candidates by shortest paths in a system of difference constraints. Enumerate each nontrivial outer component's ordered interval pattern, bands and original/inserted vertex types; these are bounded by its edge count. A monotone propagation of lower bounds finds the componentwise least typed embedding into the sample. A suffix DP combines embeddings while tracking exact band counts; the product of resource ranges is at most $2^A$. Appendix~\ref{app:sparse-target} proves the theorem. The ordered embeddings and sparsest-subgraph methods of~\cite{heggernes2015,bougeret2015extended} are related; our normalization handles arbitrary insertions and exact multiscale counts. In the plane, $\rho_P(0)=n-\alpha(G_P)$ for the unit-disk graph $G_P$, so this parameterization is already NP-hard at zero by classical unit-disk Vertex Cover~\cite{clark1990}.

%% file: privacy_main.tex
\section{Private release and open questions}\label{sec:privacy}
For public radii and addition/removal adjacency, distance to an attainable level set is $1$-Lipschitz. The inverse-sensitivity principle\cite{asiduchi} therefore supplies a private score; our spectrum algorithm makes the corresponding local weights computable. Appendix~\ref{app:privacy-statement} gives an exactly sampled pure $\varepsilon$-private mechanism on the unbounded range of realizable profiles, using a rational prior and a logarithmic cap. For fixed $q,\varepsilon,\beta$, its expected running time is polynomial and, with probability $1-\beta$, its output has a witness within $O(\log(n+2))$ edits. The released object is the profile. The construction is an algorithmic application, without an instance-optimality claim.

The unrestricted exact complexity of one radius, and of two fixed numerical radii, remains open in this work. The scale-hardness theorem requires growing $q$; the EPTAS concerns one radius. A PTAS in the plane is not excluded by the no-EPTAS consequence. These questions separate the present results from a full complexity classification.

%% file: appendix.tex
\input{normalization_appendix}

\input{unitdisk_appendix}
\input{membership_appendix}
\input{scale_boundary_appendix}
\input{scalar_approx_appendix}
\input{scalar_shortfall_appendix}
\input{scalar_equivalence_appendix}
\input{scalar_unary_appendix}
\input{sparse_targets_appendix}
\input{privacy_statement_appendix}

\input{privacy_appendix}

%% file: normalization_appendix.tex
\section{Uniform strictness and coordinate bit bounds}\label{app:margin}
We prove the numerical assertion used in Lemma~\ref{lem:universe}. Let $H\ge1$ bound the binary heights of all possible rational entries of the signature systems, including $0,1$, atom coefficients, original points and the expressions obtained by substituting a single original in an atom. In particular, every numerator in absolute value and every positive denominator is at most $2^H$. One may compute such an $H=O(L+1)$ by inspecting all these rational numbers. Complementing an inequality and changing its sign do not change this bound.

Let a feasible signature have $k\le B$ unknowns. Replace each strict row $\alpha z<\beta$ by $\alpha z\le\beta-\epsilon$ and add $0\le\epsilon\le1$. Finitely many strictly satisfied inequalities admit a common positive slack, so some $\epsilon>0$ is feasible. Restrict $z$ to an orthant containing a positive-slack witness. The resulting polyhedron in $d=k+1$ variables is pointed (it contains no affine line), and the objective $\max\epsilon$ is bounded. The elementary linear-programming vertex theorem gives an optimal vertex with positive $\epsilon^*$.

Select $d$ independent tight rows there. Clearing the denominators separately in each row yields integer entries, including the right-hand side, of absolute value at most $2^{(d+1)H}$. Cramer's rule and the determinant expansion bound every numerator and denominator determinant by
\[
 d!2^{d(d+1)H}\le\Lambda=(B+1)!2^{(B+1)(B+2)H}.
\]
The denominator determinant is a nonzero integer. Consequently each $z$ coordinate has absolute value at most $\Lambda$, and $\epsilon^*\ge1/\Lambda$. Decreasing the slack to $\delta=1/\Lambda$ preserves feasibility. Thus the box $[-\Lambda,\Lambda]^k$ and margin $\delta$ work for every feasible signature. The orthant is used only in this existence proof, not in the subsequent tight-basis enumeration. This proves the claimed uniformity, including for unbounded original signatures.

The box and slack have bit length $O((B+1)^2H+(B+1)\log(B+2))$. The maps in $\mathcal T$ are precisely the two directions of each genuinely binary tight equation $ax+by=c+\eta\delta$:
\[
 x\longmapsto -\frac{a}{b}x+\frac{c+\eta\delta}{b},\qquad
 y\longmapsto -\frac{b}{a}y+\frac{c+\eta\delta}{a},
 \qquad \eta\in\{-1,0,1\}.
\]
If just one coefficient is nonzero, its equation fixes a unary constant; constant rows cannot be independent basis rows. There are at most $3t$ such constants (the added order atom is genuinely binary). For a row with one original substituted, the other unknown is one of these map evaluations or a unary constant. The graph of a full-rank basis decomposes into independent blocks by connected component; each component with $v$ unknowns has exactly $v$ independent rows. This justifies the edge/anchor counting in Section~\ref{sec:normal} even when the bounded polytope is lower dimensional.

All candidate coordinates are obtained by at most $B$ map compositions and at most one fixed-point computation. Rational numerators and denominators of products and sums grow by at most a polynomial in $B+L$ bits under these operations (one can track unreduced common denominators before each reduction). In particular an affine word has coefficients with $O(B(B^2H+B\log(B+2)+L))$ bits, a sufficient coarse bound. The two word families in Section~\ref{sec:normal} can be enumerated by length and the location of the cycle/tail split. The displayed candidate bound follows from
\[
 (n+3t+2)\sum_{j=0}^BC^j+\sum_{j=1}^BjC^j
 \le 2(n+3t+2+B)C^B\le (n+1)[24(t+2)]^{B+1}
\]
for $C=6(t+1)$ and $B\ge1$. Sorting the candidates and deduplicating costs a polynomial factor in their bit length and logarithmic number. This completes the uniform normalization proof and construction bound.

%% file: unitdisk_appendix.tex
\section{Full proof for the ordinary unit-disk count}\label{app:disk}
We prove part~(2) of Theorem~\ref{thm:main}. Throughout this appendix,
\[
 C(P)=\bigl|\{\{p,q\}\subseteq P:\|p-q\|_2\le1\}\bigr|.
\]
The construction uses the rank-comparison geometry and rectangular consistency cycles of Marx~\cite{marx2005}. Balanced multiplicities and private clique satellites make every selectable point have the same maximum degree, allowing an extremal count decrease to enforce the selection.

\subsection{A regular source and the block layout}
We reduce from Clique on a simple $d$-regular graph $G$ with vertex set $[s]$, requesting a clique of size $k\ge3$ (and $k\le s$; other cases can be decided directly). This restriction preserves \Wone-hardness~\cite{cai2008,cygan2015}. For completeness, the standard regularization takes $\Delta$ disjoint copies of an arbitrary source graph of maximum degree $\Delta$. For each original vertex $v$, add $\Delta-\deg(v)$ independent new vertices, each adjacent to all $\Delta$ copies of $v$. Every vertex has degree $\Delta$. The neighborhood of an added vertex is independent, so a clique of size at least three lies entirely in one original copy. The transformation is polynomial and preserves $k$. Trivial cases with $\Delta=0$ can be decided directly.

Indeed, a copied original vertex gains exactly the difference between its old degree and $\Delta$, while every new vertex has its $\Delta$ prescribed neighbors. All new vertices are pairwise nonadjacent. Their neighborhoods contain one copy of a fixed vertex in each component, with no edges between those copies. Thus no triangle, and hence no larger clique, uses a new vertex. The reverse implication is immediate because each original copy is induced.

Reject $d<k-1$ directly. Thus $s\ge3$ and $d\ge2$. Put
\[
 M=sd,\qquad S=sM,\qquad
 D=M(3s-2)-1,\qquad d_0=M(2s-1)-1,\qquad K=M(s-1).
\]
In particular, $D=d_0+K$ and $K>0$.
The rejected case can be mapped to the fixed negative instance with empty input, budget one, and target count one. Thus the preprocessing does not require a promise on the source input beyond regularity.

For $i,j\in[k]$, define rectangles
\[
 H_i=[-3i,3k+3i]\times[-3i,3i],\qquad
 V_j=[3j,6k+3j]\times[-3k-3j,3k+3j].
\]
Let $U\subset\mathbb Z^2$ consist of every integer lattice point on their boundaries. At each $u\in U$ place one block, merging coincident crossings. All horizontal supporting lines are distinct and have coordinates divisible by three; the same holds for vertical supporting lines. Consequently no corner lies on another boundary. The induced grid graph on $U$ has degree two at straight points and corners, and degree four at proper crossings. There are no other grid adjacencies: distinct parallel supports are at least three units apart, and every segment endpoint is a corner of its rectangle.

To see the last assertion explicitly, two unit-separated points on distinct vertical supports are impossible because the supports have coordinates divisible by three. An adjacency between a horizontal segment and a point on a vertical support must either occur on that segment or just beyond an endpoint. The latter would put two distinct multiples of three one unit apart. The argument with the axes exchanged is identical. Hence the occupied grid directions at each block are exactly its incident rectangle directions.

The $H_i$ boundaries are nested and disjoint. Each $H_i$ meets each $V_j$ twice, at $(3j,\pm3i)$. For $h<j$, the left side of $V_j$ crosses the top and bottom sides of $V_h$, giving exactly two intersections; there are no other intersections between their boundaries. Distinct horizontal and vertical supports exclude triple intersections. Summing the individual boundary lengths and subtracting duplicated crossings therefore gives
\begin{align*}
 c&=2k^2+2\binom{k}{2}=3k^2-k,\\
 B:=|U|&=(18k^2+12k)+(30k^2+6k)-c=45k^2+19k,
\end{align*}
where $c$ is the number of degree-four blocks.

Every block contains $S$ main points labelled by pairs $(a,b)\in[s]^2$, with the following multiplicities. A full block contains $d$ copies of every pair. An identity block contains $M$ copies of each $(a,a)$, and a reversal block contains $M$ copies of each $(a,s+1-a)$. An adjacency block contains $s$ copies of every ordered pair $(a,b)$ with $\{a,b\}\in E(G)$. Regularity implies that every block has exactly $M$ points of each horizontal rank and exactly $M$ points of each vertical rank.

For example, fixing a horizontal rank in an adjacency block leaves $d$ possible neighbors, each copied $s$ times, giving $sd=M$ points. In a full block it leaves $s$ possible second ranks, each copied $d$ times. The identity and reversal cases have one allowed second rank copied $M$ times. The vertical calculation is the same. Summing these marginals gives exactly $S=sM$ points in all four block types.

Use identity blocks at northwest and southeast corners, and reversal blocks at northeast and southwest corners. At the core crossing $(3j,3i)$ use identity when $i=j$ and adjacency otherwise. These crossings are not corners. All remaining blocks are full.

\subsection{Rational realization with strict separation}\label{app:diskgeometry}
Set
\[
 \xi=\frac1{10^4s^2},\qquad \lambda=1+\frac\xi8,
 \qquad r=\frac\xi{10^3}.
\]
For a pair $(a,b)$ of multiplicity $m\le M$ in block $u$, place its copies at
\begin{equation}\label{eq:diskmaincoordinates}
 p_{u,a,b,t}=\lambda\bigl(u+\xi(a,b)\bigr)
       +\left(\frac{t\xi}{10^3M},0\right),\qquad 1\le t\le m.
\end{equation}
The perturbation has norm at most $r$. Every main point is within distance
\[
 \rho:=\lambda\sqrt2\,s\xi+r<10^{-3}
\]
of its block center $\lambda u$. Each block is therefore a clique. Different copies of one pair are distinct; different pairs are separated in a coordinate by at least $\lambda\xi-r>0$. Different blocks have disjoint main clouds.

Consider horizontally adjacent blocks, with a left rank $a$ and a right rank $a'$. Before expansion and perturbation, their squared distance is
\[
 (1+\xi(a'-a))^2+\xi^2(b'-b)^2.
\]
If $a\le a'$, expansion gives distance at least $\lambda$, and perturbation leaves distance at least $\lambda-2r>1$. If $a>a'$, the squared distance before expansion is at most
\[
 (1-\xi)^2+(s-1)^2\xi^2
 \le1-2\xi+s^2\xi^2
 =1-(2-10^{-4})\xi.
\]
As $\xi\le10^{-4}$, multiplying by $\lambda^2=(1+\xi/8)^2$ leaves a quantity below $1-\xi$. The final distance is at most $\sqrt{1-\xi}+2r<1$. Thus the two points are adjacent exactly when $a>a'$. The identical argument vertically gives adjacency exactly when the lower vertical rank exceeds the upper vertical rank. Nonadjacent grid centers have distance at least $\sqrt2$, so their main clouds are anticomplete by $\lambda\sqrt2-2\rho>1$.

All these inequalities are strict. In particular, the same realization implements the desired comparisons for the closed distance threshold, and every copy has the adjacency pattern of its rank pair.

\subsection{Independent choices encode a clique}
An independent choice of one main point per block has nondecreasing horizontal ranks along each horizontal side, and nondecreasing vertical ranks along each side traversed upwards. Consider one rectangle, writing $a_{NW},a_{NE},a_{SW},a_{SE}$ for the horizontal ranks at its four corners. The identity and reversal corner relations, together with those monotonicities, give
\[
 a_{SW}\le a_{SE}\le s+1-a_{NE}
 \le s+1-a_{NW}\le a_{SW}.
\]
Every inequality is an equality. For some $z\in[s]$, the rectangle's top side has constant horizontal rank $z$, its left side constant vertical rank $z$, its bottom side constant horizontal rank $s+1-z$, and its right side constant vertical rank $s+1-z$. Intermediate ranks are constant because they lie between equal endpoint ranks.

Let $x_i$ be the parameter of $H_i$ and $y_j$ that of $V_j$. At $(3j,3i)$, the selected rank pair is necessarily $(x_i,y_j)$. The diagonal identity blocks force $x_i=y_i$, and the off-diagonal adjacency blocks force $\{x_i,x_j\}\in E(G)$ whenever $i\ne j$. As $G$ has no loops, these are distinct vertices forming a $k$-clique.

Conversely, a clique $v_1,\ldots,v_k$ supplies parameter $v_i$ to both $H_i$ and $V_i$. All core domains accept the prescribed pairs. At any other proper crossing, its horizontal side prescribes one coordinate and its vertical side prescribes the other; the full domain contains their combination. At straight blocks choose the free coordinate arbitrarily, and at corners use the required identity or reversal pair. This selects one main point in every block. Neighboring blocks have equal ranks in the relevant coordinate and hence are nonadjacent; all other blocks are anticomplete. The selection is independent.

This assignment also handles crossings between two column rectangles. A crossing lies on exactly one horizontal support and exactly one vertical support, so at most one value is prescribed for each coordinate. It is not a corner and, unless it is a designated core crossing, its domain is full. Thus simultaneous extension around all rectangles introduces no additional consistency requirement. One may choose any copy of each accepted pair, since the perturbations preserve its complete adjacency pattern.

Since each block is a clique, an independent set of $B$ main points contains exactly one point per block. Such a set exists if and only if the source graph contains a $k$-clique.

\subsection{Equal degrees and geometrically private cliques}
For a main point of ranks $(a,b)$, neighboring blocks to the west, east, south, and north contribute, respectively,
\[
 M(s-a),\qquad M(a-1),\qquad M(s-b),\qquad M(b-1)
\]
neighbors. A degree-four block therefore gives degree $S-1+2M(s-1)=D$. In a straight degree-two block the opposite directions contribute $M(s-1)$, giving degree $d_0$. Corners have the same degree: reversal pairs make the east--north or west--south contributions sum to $M(s-1)$, while identity pairs do so for west--north or east--south contributions.

Add $K$ satellites at each degree-two block $u$. For a horizontal straight block choose displacement $w_u=(0,1/10)$, and for a vertical straight block choose $w_u=(1/10,0)$. At a corner with incident unit grid directions $e,f$, choose $w_u=-(e+f)/10$, pointing into the outside quadrant. The satellite points are
\begin{equation}\label{eq:disksatellitecoordinates}
 z_{u,t}=\lambda u+w_u+
            \left(\frac{t\xi}{10^3K},0\right),\qquad 1\le t\le K.
\end{equation}
They are distinct and lie within distance $r$ of their anchor. Their mutual distances are below one, and their distance from any main point of their own block is at most $\sqrt2/10+\rho+r<1$.

We verify privacy of these cliques. For an adjacent occupied grid block, a straight anchor has distance at least $\sqrt{\lambda^2+1/100}$ from its expanded center. A corner anchor has an away-directed component and distance at least $\lambda+1/10$. Subtracting $\rho+r<0.0011$ still leaves distance above one. For a nonadjacent grid block, the lower bound is
\[
 \lambda\sqrt2-\sqrt2/10-\rho-r>1.
\]
Thus each satellite sees main points only in its own block.

Satellite cliques at different blocks are also anticomplete. Suppose their parents are horizontally adjacent, with $u$ left of $v$. Since the connecting edge is occupied, the horizontal displacement of $u$'s anchor is nonpositive and that of $v$'s anchor is nonnegative. Their anchor separation in that coordinate is at least $\lambda$, leaving distance at least $\lambda-2r>1$ after perturbation. Vertical adjacency is identical. For nonadjacent parents, distance is at least
\[
 \lambda\sqrt2-2\sqrt2/10-2r>1.
\]
Finally a satellite cannot coincide with a main point of its own block, since their distance is at least $1/10-\rho-r>0$. The full construction is therefore a finite set of distinct rational points.

The same-axis bound includes two neighboring straight blocks whose satellites are placed on the same side of the line. Their anchors have equal perpendicular displacement, but expansion supplies the strict gap $\lambda-1$ needed to separate the entire clouds. The bound applies independently of the sizes of those clouds because their total perturbation radius is fixed at $r$.

Every main point now has degree exactly $D$: the degree-two blocks gain precisely $K$ neighbors and the degree-four blocks gain none. Every satellite has degree
\[
 (K-1)+S=d_0<D.
\]
This strict degree separation is the required property; the full graph need not be regular.

\subsection{Target loss, insertions, and complexity}
Let $P$ be the constructed set and prescribe $A=C(P)-BD$. This target is nonnegative. Indeed, $S=s^2d\ge18$ and $D<3S$, while the $B$ main cliques alone contribute
\[
 C(P)\ge B\binom S2\ge3BS>BD.
\]
Consider any finite real set $Q$ with $|P\triangle Q|\le B$, and put $X=P\setminus Q$. Inserting points adds no negative contribution to the count. Deleting $X$ removes $\sum_{x\in X}\deg_P(x)-e_P(X)$ edges, where $e_P(X)$ counts edges with both ends in $X$. Hence the inequalities in~\eqref{eq:diskforce} apply. Achieving loss $BD$ forces equality throughout: $|X|=B$, every deleted point has maximum degree $D$, and $e_P(X)=0$. All deletions are therefore main points and form an independent set. The budget leaves no room for any insertion. By the preceding equivalence, the source graph has a $k$-clique.

Conversely, the independent main points supplied by a source clique have total degree $BD$ and no internal edge. Deleting them attains $A$. Since no budget-$B$ edit can lose more than $BD$ edges, a target of at most $A$ gives precisely the same equivalence. The argument also remains valid for unrestricted insertions in higher-dimensional space after embedding $P$ in a coordinate plane.

There are $BS$ main points and $(B-c)K$ satellites, hence $O(k^2s^3)$ points in total. All coordinates in~\eqref{eq:diskmaincoordinates} and~\eqref{eq:disksatellitecoordinates} have magnitude $O(k)$ and rational bit length $O(\log k+\log s)$. The construction and target computation are polynomial; alternatively, the degree formulas give
\[
 C(P)=\frac{BSD+(B-c)Kd_0}{2}.
\]
For the encoding bound, $U$ lies in $[-3k,9k]\times[-6k,6k]$, while $M\le s^2$ and $K\le s^3$. The denominators in the displayed coordinate formulas are products of a fixed number of integers polynomial in $s$, and their numerators have an additional factor at most polynomial in $k$. Distinct copies therefore require no exponential precision.
Thus this is an FPT reduction with $B=\Theta(k^2)$, proving \Wone-hardness. An algorithm of running time $f(B)N^{o(\sqrt B)}\poly(L)$ on $N$ input points would, on these instances, solve regular Clique in $f'(k)s^{o(k)}$ time. This is an unconditional transfer of running times to regular Clique; no exponential-time hypothesis is needed for the \Wone-hardness assertion. This completes the proof of Theorem~\ref{thm:main}(2).

%% file: membership_appendix.tex
\section{Membership in \Wone\ for deletion-only editing}\label{app:membership}
For completeness, consider any finite input graph on $N$ vertices and $m_0$ edges. The deletion-only problem specifies target $a$ remaining edges and budget $B$. Clamp $B$ to $N$. If $a=m_0$, accept; otherwise if $B=0$, reject. For each $1\le b\le B$, enumerate labeled adjacency patterns on $b$ chosen vertices. If the pattern has $p$ edges, a realizing ordered selection must have degree sum $m_0-a+p$. Build a multicolored clique instance with $b$ colors. In color $i$ use triples $(x,s_{\mathrm{prev}},s_{\mathrm{next}})$ where $x$ is an input vertex and both sums are integers in $[0,b(N-1)]$, subject to $s_{\mathrm{next}}=s_{\mathrm{prev}}+\deg(x)$. Require the first preceding sum to be zero and the last succeeding sum to be $m_0-a+p$.

Join triples of colors $i<j$ precisely when their vertex names increase, their adjacency agrees with the enumerated pattern, and, when $j=i+1$, their accumulator values agree at the common boundary. There are no edges within a color. A clique of size $b$ exists if and only if the pattern admits the required ordered deletion set. Each case has polynomial size in $N$ times a parameter factor, and there are $2^{O(B^2)}$ cases. Pad each case by $B-b$ mutually adjacent vertices joined to every vertex of that case; then take the disjoint union and ask for a clique of size $B$. This is an FPT reduction to Clique. For the geometric deletion-only variants, evaluating the relation on the finite rational input graph is polynomial, so membership follows. The argument does not assert membership for continuously positioned insertions in the plane.

%% file: scale_boundary_appendix.tex
\section{Proofs for the scale-complexity boundary}\label{scale-app-main}

\subsection{Upper bound and membership in \Wone}
\label{scale-app-membership}
For $q$ nested distance thresholds, there is one affine atom per radius
on increasing pairs. Lemma~\ref{lem:universe} therefore supplies a
universal rational sample $U\supseteq P$ with
$|U|\le f(B,q)(n+1)$ and polynomial coordinate bit length in $B+L$.
Every solution within budget $B$ is represented by at most $B$ toggles
in $U$, with membership in $P$ determining whether a toggle is a
deletion or insertion. Enumeration gives
$f(B,q)(n+1)^{B+O(1)}\poly(L)$ time.
Theorem~\ref{thm:main} alternatively gives
$f(B,q)(n+1)^{O(q+1)}\poly(L)$ time. Taking the smaller bound proves
the running time in Theorem~\ref{scale-thm-joint}; budget zero is immediate.

For membership, introduce $B$ selection variables with domain
$U\cup\{\bot\}$, where $\bot$ is a null symbol. Require all nonnull
selections to be distinct. Give an original coordinate sign $-1$,
a coordinate outside $P$ sign $+1$, and the null symbol sign zero.
All null incidences are zero. By~\eqref{eq:score}, the change in
threshold count $h$ is exactly
\begin{equation}\label{scale-eq-signed}
 \sum_i\sigma(v_i)\deg_{P,h}(v_i)
 +\sum_{i<j}\sigma(v_i)\sigma(v_j)E_h(v_i,v_j),
\end{equation}
where self-relations are zero. Here $\deg_{P,h}(x)$ counts its
radius-$r_h$ neighbors in $P$, excluding $x$ itself when $x\in P$.

For each threshold, order the unary and pair terms in this expression
and introduce a chain of partial sums. All partial sums belong to
$[-M,M]$, where $M=Bn+\binom B2$, because this bounds the sum of
the absolute values of all terms. Require the initial sum to be zero
and the final sum to be the target change. A target change outside this
interval can be rejected immediately. Every transition constraint
contains two consecutive sums and at most two selections, so has arity
at most four. There are $f(B,q)$ variables and constraints, and each
domain has $f(B,q)(n+1)^{O(1)}$ elements.

Construct a multicolored Clique instance with one part for each
constraint. Its vertices are the satisfying local assignments of that
constraint. Join vertices in different parts precisely when their
assignments agree on all shared variables. Include unary domain
constraints if necessary so every variable occurs. A clique choosing
one vertex from each part is equivalent to a consistent global
assignment. Constant arity bounds the construction size and time by
$f(B,q)(n+1)^{O(1)}\poly(L)$; the desired clique size depends only on
$B,q$. This proves \Wone\ membership for unrestricted real insertions,
using the universal sample before the discrete reduction.

\subsection{A slack-coordinate realization of unary vector sum}
\label{scale-app-compiler}
Let $u_1,\ldots,u_m\in\mathbb Z_{\ge0}^{d}$ be indexed vectors and
$T\in\mathbb Z_{\ge0}^{d}$. The source asks for exactly $B$ distinct
indices summing to $T$. Assume $d,m,B\ge1$ and $B\le m$. Put
\[
 W=2+\max_i\sum_hu_{ih},\qquad
 v_i=(u_i,W-\sum_hu_{ih}),\qquad V=(T,BW-\sum_h T_h).
\]
Reject negative target entries or an entry $V_h>\sum_i v_{ih}$.
The new vectors all have coordinate sum $W$. Write $D=d+1$,
$\delta=\min\{\eta,1/10\}$, and $r_j=1+j\delta/D$ for $0\le j\le D$.
At anchor $A_i=5i$, place the main and $v_{ih}$ leaves at
\begin{equation}\label{scale-eq-vector-points}
 A_i+r_{h-1}+\frac{\ell(r_h-r_{h-1})}{W+1},
 \qquad 1\le\ell\le v_{ih},\quad 1\le h\le D.
\end{equation}
Every leaf is in its designated open band from the main. Distinct leaves
are mutually short (distance below $\delta$), and different gadgets
have no edge at any threshold. Each short component is a leaf clique
$K_W$ and an isolated main, while each outer component is $K_{W+1}$.
There are $m(W+1)$ points with polynomial unary-input bit complexity.

\begin{lemma}[Forced main deletions]\label{scale-lem-compiler}
Keep the shortest-radius count unchanged and prescribe a loss of $V_h$
in each long band $h$. This instance with budget $B$ is feasible if and
only if the vector-sum instance is feasible. Every successful edit
consists of exactly $B$ main deletions.
\end{lemma}
\begin{proof}
Targets are valid by the prechecks. Let $X=P\setminus Q$ and
$Y=Q\setminus P$. The total loss of pairs in $(1,r_D]$ is $BW$.
Every destroyed original pair in this range is incident to $X$, and
insertions cannot destroy any additional original pair. Thus
\[
 BW\le\sum_{x\in X}\deg_{(1,r_D]}(x)\le W|X|\le WB.
\]
Equality forces $|X|=B$ and $Y=\varnothing$. Only mains have annular
degree $W$, since each leaf has degree one in this range and $W\ge2$.
Mains in distinct gadgets are nonadjacent. Their loss vector is the
sum of their $v_i$, and the short count is unchanged. The first $d$
coordinates enforce the original vector sum and the slack coordinate
then follows from cardinality. Conversely any source selection gives
these exact losses.\end{proof}

A failed precheck maps to a fixed negative instance satisfying the
geometric restrictions: take two four-point triple gadgets encoding
all three bands, set all three losses to two, and budget one. The
required annular loss six exceeds any one deletion's degree three.

\subsection{Parameterized hardness}
\label{scale-app-clique}
We reduce from Multicolored Clique with $k\ge2$ colors. Introduce one
role for every color and one for every unordered pair of colors.
There are $b=k+\binom k2$ roles, and the vector-sum selection size is
$b$. A vertex item is available for each input vertex, in its color
role; an edge item is available for each input cross-color edge, in
its color-pair role. Give every item a one-hot role coordinate and
set each role target to one.

Let the vertices within a color have distinct labels in $[s]$.
Introduce two additional coordinates for each color. The vertex item
with label $x$ in color $i$ contributes
$(k-1)(s-x)$ and $(k-1)(s^2-x^2)$ in its two coordinates.
An edge item contributes its endpoint labels and their squares in
the two coordinates for each endpoint color. The respective targets
are $(k-1)s$ and $(k-1)s^2$.

The role coordinates force exactly one item in every role. For a
color with selected vertex label $x$ and selected incident edge
labels $y_1,\ldots,y_{k-1}$, the other equations become
\[
 \sum_{j=1}^{k-1}y_j=(k-1)x,
 \qquad
 \sum_{j=1}^{k-1}y_j^2=(k-1)x^2.
\]
Hence $\sum_j(y_j-x)^2=0$, so all those endpoints equal the selected
vertex. Such a vector selection is exactly a multicolored clique.
All vector entries are nonnegative and bounded by a polynomial in
$s,k$. The dimension and selection size depend only on $k$, and the
explicit unary construction has size $f(k)s^{O(1)}$.
Lemma~\ref{scale-lem-compiler} now gives an FPT reduction, with
$B=b$ and $q=d+2$, and equally spaced radii in $[1,1+\eta]$.
Together with Section~\ref{scale-app-membership}, this proves
Theorem~\ref{scale-thm-joint}.

\subsection{Four-point components and strong NP-completeness}
\label{scale-app-density}
Consider a universe of $d=3B$ elements, and $m$ indexed triples $S_i$.
Write $f_h$ for the occurrence count of element $h$. Assume
$1\le f_h\le3$. Take $A_i=5i$, $\delta=\min\{\eta,1/10\}$, and
$r_j=1+j\delta/d$. The gadget for $S_i$ consists of
\[
 \{A_i\}\cup\{A_i+t_h:h\in S_i\},\qquad
 t_h=1+(h-1/2)\delta/d.
\]
The leaves are mutually short; the three main-to-leaf edges encode
exactly their bands. Every outer component is $K_4$. Consecutive
components are separated by more than $5-R>2R$ for $R=r_d\le1.1$.
Each fits in a length-$2R$ interval, proving $\mu_R(P)=4$.
The input band counts are $3m,f_1,\ldots,f_d$. Prescribe unchanged
short count and loss one in every long band.

\paragraph{Cover lower bound.}
Any finite real output with the target must destroy at least one
original edge in each long band: an edge whose endpoints both survive
is still present, independently of all insertions. Associate each deleted
original with its gadget's source triple. The distinct associated triples
cover the universe. Writing $\tau$ for minimum cover size, we have
$\tau\le |P\setminus Q|\le |P\triangle Q|$. An exact cover gives a
solution of cost $B$ by deleting its mains. Conversely a solution
within budget $B$ gives a cover of at most $B$ triples of $3B$ elements,
which must partition them.

For restricted exact cover by three-sets (RXC3) every element occurs
exactly three times, and the decision problem is NP-complete
\cite[Appendix A]{gonzalez1985}. Counting incidences gives $m=3B$.
Thus $n=12B$, the input counts are $9B+3j$ and the targets $9B+2j$.
If $\delta=a/b$ in lowest terms, a common denominator $2bd$ suffices,
with all scaled coordinates polynomial in $B$ for fixed $\eta$.
For the entire promised family in Theorem~\ref{scale-thm-density},
not just these reduced instances, every original has annular degree
at most three. The required total annular loss $3B$ forces exactly
$B$ deletions and no insertion by the same loss inequality. Hence
polynomial certificates are simply original indices; checking all
count equations is polynomial. This proves strong NP-completeness
on a polynomial-grid family even with unrestricted real insertions.

\subsection{A constant approximation gap with uniform bands}
\label{scale-app-gap}
Petrank's hard gap for bounded-occurrence three-dimensional matching
\cite[Theorem 4.4]{petrank1994} (see also the matching formulation in
\cite[Theorem 7]{bansal2016}) gives a fixed $\gamma>0$: distinguishing
perfect matching from maximum disjoint coverage of at most $(1-\gamma)$
of all elements is NP-hard when each occurs at most three times.
Assume $d=3B$ and no isolated elements; failures of these necessary
YES conditions can be rejected directly by a gap distinguisher.

For any cover of $s$ triples, let $t$ of them form a maximal disjoint
subfamily. Each other triple meets its union and adds at most two
new elements, so $3B\le3t+2(s-t)=2s+t$. On a NO instance,
$t\le (1-\gamma)B$, hence $s\ge(1+\gamma/2)B$. The cover lower bound
therefore yields the same gap for editing.

To obtain exactly three original pairs per long band, add $3-f_h$
padding components for every $h$, at fresh separated anchors $A$:
\[
 \{A,A+2/5,A+3/5,A+t_h\}.
\]
Precisely the extreme pair is long (in band $h$); all five other
pairs are short. The component remains $K_4$, with the same density
bound. With $p=\sum_h(3-f_h)$ pads, the short count is $3m+5p$ and
each long band has three edges; keep the short count and require two
per long band. For the cover lower bound, associate a deleted endpoint
of a padding edge in band $h$ with any source triple containing $h$.
Each such deletion pays for at most one source triple and irrelevant
middle deletions can be ignored. Every destroyed original long edge
still supplies a source triple for its band. Thus the cover lower bound
and the perfect-cover solution (which leaves pads untouched) survive.
The number of points is $4(m+p)=O(B)$, since $B\le m\le3B$; this
family need not have $n=12B$.

All constructed targets have polynomial-size feasible outputs. Choose
any source cover of $s$ triples, delete their mains, then insert isolated
pairs at distance $t_h$ to compensate excess losses in band $h$.
Place these pairs far from all originals and one another. No short
edge is added; the cost is $s+2(3s-3B)$, at most $15B$ since $s\le3B$.
Thus YES optima equal $B$, NO optima are at least $(1+\gamma/2)B$,
and every optimum is finite. A PTAS at a fixed accuracy strictly
below $\gamma/2$ would distinguish the gap in polynomial time.
This rules out a PTAS for exact targets unless $P=NP$ and does not
concern bicriteria approximations.

\subsection{A three-vertex component boundary in two restricted models}
\label{scale-app-three}
\begin{proposition}\label{scale-prop-three}
Suppose every component of the largest-radius graph has at most three
vertices, the short count is unchanged, and each long band has a
nonnegative prescribed loss. For $R<2r_0$, the minimum number of
\emph{deletions only} to realize these losses is computable in polynomial
bit time, even with an input number of radii. For arbitrary radii,
unrestricted editing within budget $B$ is decidable in polynomial bit
time under the additional promise that the total long-band loss is $2B$.
\end{proposition}
\begin{proof}
Write $c_h$ for the loss in band $h>0$; reject if it exceeds the original
band count. Make $c_h$ required demand vertices of each band, at most
one per original long edge in total. A port represents a long edge and
joins all demands of its own band. All internal edges stay in their own
component. Weighted matching with a large bonus for covering required
vertices enforces their saturation whenever feasible.

For deletions only, no short-edge endpoint can be deleted. Since
$R<2r_0$, a triangle cannot have three long edges (its extreme pair
would exceed $2r_0$). Ignore components with no long edge. A component
with one long edge is usable iff some endpoint has no short neighbor;
if usable, give it an optional port and a dummy joined internally.
Two long edges share a center with no short neighbor, whose deletion
removes both at cost one. If the third edge is short, losing just one
is impossible; otherwise either endpoint deletion loses one. Give this
component two ports joined internally, both required in the former
case and both optional in the latter. In each gadget, every allowed
nonempty local loss pattern has minimum cost one.

Each internal edge has weight one (a saved deletion), each external
edge weight zero, before bonuses. With $g$ gadgets, a bonus $g+1$ per
covered required endpoint first maximizes their coverage, then the
number of internal edges used. An inactive gadget always uses its
internal edge at optimum; an active one cannot. Thus if all required
vertices are covered, the minimum deletion cost is $g$ minus the
number of matched internal edges. The selected ports identify exactly
which long edges to destroy, and conversely every deletion witness
induces a matching of no greater cost. Cloned demands handle repeated
band labels.

For arbitrary radii and total loss $2B$, every original has annular
degree at most two. The inequalities
$2B\le\sum_{x\in P\setminus Q}\deg_{(r_0,R]}(x)\le2|P\setminus Q|\le2B$
force $B$ deletions, no insertions, degree two for every deleted vertex,
and no edge destroyed twice. At most one such vertex is deleted per
component: the only case with multiple eligible vertices is an
all-long triangle, where any two share an edge. All eligible deletions
preserve short edges. With two long edges, use two required ports
joined internally to implement zero or two losses. An all-long
triangle permits zero or any two of its three edges to be lost;
represent it by three required ports and one required dummy, forming
$K_4$ internally. Only ports can match to demands. Parity forces
exactly zero or two external ports, and each such choice is feasible.
Ignore other components. A matching covering all required vertices
is equivalent to a saturated edit: each active component loses two
edges at cost one, so total demand $2B$ forces exactly $B$ deletions.
The case $B=0$ is trivial. All matching instances have polynomial size
and yield deletion witnesses.\end{proof}

The four-point hardness theorem has $R<2r_0$ and total loss $3B$.
It therefore gives a component-size boundary for deletion-only editing
with unchanged short count and for saturated-budget editing (loss equal
to the component degree bound times $B$). Neither unrestricted editing
at component size three without saturation nor the weaker promise
$\mu_R(P)\le3$ is classified here.

%% file: scalar_approx_appendix.tex
\section{Scalar approximation with an exact target}
\label{app:approx-scalar}
Throughout this appendix, normalize the rational threshold to one and
write $m(S)$ for the number of pairs in $S$ at distance at most one.
All inputs are finite sets of distinct rational points. In particular,
there are no repeated point coordinates.

\subsection{An exact-quota partial-cover EPTAS}
\label{app:approx-quota}
For $0\le T\le m(P)$, let $\operatorname{OPT}(T)$ be the minimum
cardinality of $X\subseteq P$ incident to at least $T$ original edges.
We prove an algorithm with ratio $1+\varepsilon/2$, leaving room for
the scalar repair step below. The case $T=0$ is immediate.

\paragraph*{Edge ownership and overlap.}
Write $C_j=[j,j+1)$, and express each point as $j+u$, where $j$ is
an integer and $0\le u<1$. Edges are confined to the same or consecutive
cells. Fix an integer $h\ge1$ and an offset $s\in\{0,\ldots,h-1\}$.
For every integer $b$, a block has core cells
$C_{s+bh},\ldots,C_{s+(b+1)h-1}$ and right halo $C_{s+(b+1)h}$.
Assign each edge to the block whose core contains the smaller of its
endpoint cell indices. The assigned edge sets partition all original
edges, and both endpoints of an assigned edge lie in its block.
In particular, internal edges of the right halo belong to the next block.

A vertex occurs twice precisely when its cell index is congruent to $s$
modulo $h$, and otherwise occurs once. If $X^*$ is an optimum cover,
some offset consequently has
\begin{equation}\label{eq:approx-duplicate}
 \sum_W |X^*\cap W|
 \le (1+1/h)|X^*|.
\end{equation}
All $h$ offsets are tried. Enumerating the bucket of each nonempty cell
and its predecessor when it is a boundary cell creates at most $2n$
nonempty blocks. Empty coordinate gaps are never scanned. Floor division
also handles negative cell indices.

\paragraph*{Uniform cross interactions.}
A block has at most $H=h+1$ cell types. Sort its points by increasing
fractional part $u$, breaking ties by decreasing cell index. For two
points in this order, in cells $i$ and $j$ respectively, adjacency is
equivalent to $i=j$ or $i=j+1$. Assignment to the current block is
determined by the smaller cell index. Thus, across any cut of the order,
every ordered cell-type pair is complete or anticomplete in the assigned
edge set. Numeric cell indices determine adjacency even when some cells
are empty.

Build a balanced binary tree on this order. At a split into consecutive
sublists $U,V$, let $N_i^U,N_j^V$ be their fixed cell populations, and
$d_i^U,d_j^V$ their deletion populations. For a complete cross-type pair,
the number of covered assigned cross edges is
\begin{equation}\label{eq:approx-cross}
 N_i^U N_j^V-(N_i^U-d_i^U)(N_j^V-d_j^V).
\end{equation}
This expression is nondecreasing separately in both deletion populations.
It also applies to equal cell types: $U$ and $V$ are disjoint, so no
factor $1/2$ is needed. Anticomplete pairs contribute zero.

\paragraph*{Integer rounding.}
For $0<\delta\le1$ and an integer population $N>0$, construct a grid
starting with $0,1$, and, from its last positive value $g<N$, append
\[
 \min\{N,\max\{g+1,\lfloor(1+\delta)g\rfloor\}\}.
\]
For $N=0$, use only zero. Let $R_N(z)$ be the least grid element at least
the integer $z\in[0,N]$. Then
\begin{equation}\label{eq:approx-round}
 R_N(0)=0,\qquad z\le R_N(z)\le(1+\delta)z.
\end{equation}
Indeed, if consecutive grid elements differ by one, an integer between
them is an endpoint. Otherwise the multiplicative bound follows from
the formula for the next grid element. Capping at $N$ preserves it.
The grid has $O(\delta^{-1}\log(n+2))$ elements: below $2/\delta$ there
are $O(1/\delta)$ unit increments, and thereafter each uncapped step
grows by a factor at least $1+\delta/2$.

\paragraph*{Rounded states with actual witnesses.}
At every tree node, a state is a vector of grid deletion populations,
one per cell type. Store an actual deletion subset with these populations
maximizing the covered assigned internal edges among the constructed
witnesses. Its coverage is evaluated exactly, not rounded. At a leaf
the two possibilities are the empty set and the singleton.

At a merge, try every pair of child states and unite their witnesses.
For each type, round the summed population upwards on the parent's
grid, adding arbitrary unselected vertices of that type until the new
population is reached. There are enough vertices since $R_N(z)\le N$.
Evaluate the resulting witness's actual coverage and retain the best
witness for each resulting population vector.

\begin{lemma}\label{lem:approx-dominance}
For every literal deletion subset $X$ of a node of height $\ell$, there
is a stored witness $Y$ whose covered assigned internal-edge count is
at least that of $X$, and such that, for every cell type $i$,
\[
 |X\cap C_i|\le |Y\cap C_i|
 \le(1+\delta)^\ell |X\cap C_i|.
\]
\end{lemma}
\begin{proof}
At a leaf the statement is immediate. Apply induction to the two
restrictions of $X$. Their internal coverage does not decrease. Their
deletion populations are individually no smaller, so
\eqref{eq:approx-cross} gives at least the original cross coverage.
Their summed populations are at most $(1+\delta)^{\ell-1}$ times
those of $X$. Rounding and adding vertices preserves coverage and,
by~\eqref{eq:approx-round}, introduces one more factor $1+\delta$.
Keeping a better witness with the same population vector preserves both
claims. Zero populations remain zero.
\end{proof}

\paragraph*{Combining blocks and analyzing the ratio.}
Let $d=\lceil\log_2\max\{2,n\}\rceil$ bound every tree's height.
At each block root we have a list of actual pairs (cost, coverage),
and Lemma~\ref{lem:approx-dominance} dominates every literal local
solution at cost factor at most $(1+\delta)^d$.
Combine these lists by an integer knapsack table indexed by total
coverage, capped at $T$, and minimize summed cost. Its resource range
is polynomial since $T\le\binom n2$. Recover the chosen local
deletion sets and take their union. Its cardinality is at most the
summed cost, and it covers at least the sum of the local assigned-edge
counts, because the edge assignments are disjoint and adding deletions
cannot uncover an edge.

For the offset in~\eqref{eq:approx-duplicate}, an optimum global cover
therefore yields a feasible choice of local records with total cost at
most $(1+1/h)(1+\delta)^d\operatorname{OPT}(T)$. Choose
\[
 h=\lceil8/\varepsilon\rceil,
 \qquad \delta=\varepsilon/(8d).
\]
For $0<\varepsilon\le1$, $(1+\delta)^d\le e^{\varepsilon/8}
\le1+\varepsilon/4$. Hence
\[
 (1+1/h)(1+\delta)^d
 \le(1+\varepsilon/8)(1+\varepsilon/4)
 \le1+13\varepsilon/32<1+\varepsilon/2.
\]
Taking the best offset establishes the claimed exact-quota guarantee.

\paragraph*{Bit complexity.}
Each node has at most
$[O(\varepsilon^{-1}\log^2(n+2))]^{h+1}$ states. Trying state pairs
only doubles this exponent. Explicit witnesses, exact edge evaluations,
and the outer knapsack incur a fixed polynomial overhead; there are
polynomially many nodes and blocks per offset. For $x\ge1$ and $p>0$,
$(\log x)^p\le(p/e)^p x$. Applying this with $p=O(h)$ absorbs all
powers of $\log(n+2)$ into a fixed polynomial in $n$, leaving
\[
 2^{O(\varepsilon^{-1}\log(2/\varepsilon))}\poly(L).
\]
All rational comparisons and grid arithmetic have polynomial bit cost.
The exponent of $L$ is absolute. This use of balanced rounding and
polylogarithmic-state absorption is related to~\cite{lampis2014}; the
augmentation of actual witnesses is what preserves the coverage quota.

\subsection{Repairing a scalar deficit}
\label{app:approx-repair}
For $a<m(P)$ define
\[
 D_P(a)=\min\{|X|:X\subseteq P,\ m(P\setminus X)\le a\}.
\]
Every output with exactly $a$ edges retains originals inducing at most
$a$ edges, so it deletes at least $D_P(a)$ originals. In particular,
$D_P(a)\le\rho_P(a)$.

\begin{lemma}\label{lem:approx-repair}
Given any feasible deletion set $X$ with $m(P\setminus X)\le a<m(P)$,
one can construct an exact-target output with cost at most $|X|+1$,
using a subset of these deletions and at most one new rational point.
All additional computation and coordinate bit lengths are polynomial.
Moreover, $\rho_P(a)=D_P(a)$ if some $D_P(a)$ deletions leave exactly
$a$ edges, and $\rho_P(a)=D_P(a)+1$ otherwise.
\end{lemma}
\begin{proof}
Restore deleted originals whenever restoration leaves at most $a$ edges,
until the remaining deletion set is inclusion-minimal. Let $S$ be the
retained set. If $m(S)=a$, stop. Otherwise write $g=a-m(S)>0$.
Every still-deleted $p$ has more than $g$ neighbors in $S$, since
otherwise it could be restored. A sufficiently small move of $p$ to
the right loses at most one neighbor, the possible point at $p-1$;
choose the move outside all original coordinates. Thus the maximum
neighbor count on an open cell between breakpoints $x\pm1$, $x\in S$,
is at least $g$.

At any coordinate at most one breakpoint enters and at most one leaves.
Consecutive open-cell neighbor counts differ by at most one, and the
tail cells have count zero. Hence some open cell has count exactly $g$.
It contains a rational point outside the finite set $P$. Insert that
point. For an explicit polynomial-bit construction, sort
$P\cup\{x-1,x+1:x\in S\}$ and inspect midpoints of consecutive
distinct values and tail points, counting their neighbors in $S$.
At most $n$ restorations and polynomially many such evaluations suffice.

Applying this to a minimum deletion set proves
$D_P(a)\le\rho_P(a)\le D_P(a)+1$. A cost-$D_P(a)$ output must use
at least $D_P(a)$ deletions and therefore no insertions. This proves
the equality criterion.
\end{proof}

\subsection{An elementary exact algorithm for small scalar budgets}
\label{app:approx-small-budget}
The following special-purpose argument avoids a dependency of the
scalar approximation result on the general contraction algorithm.

\begin{lemma}\label{lem:approx-small-budget}
All deletion-only pair counts attainable from $P$ by at most $B$
deletions, with their minimum deletion costs and witnesses, can be
computed in $2^{O(B)}\poly(L)$ bit operations.
Consequently, the unrestricted single-threshold problem with edit budget
$B$ has an elementary algorithm with the same time bound.
\end{lemma}
\begin{proof}
For $B=0$, evaluate $m(P)$. Otherwise take $h=B+1$ in the overlapping
block construction. For each offset, forbid deleting any point in a
boundary cell $j\equiv s\pmod h$. This freezes both the first core
cell and the right halo of every block. Every deletion set of size at
most $B$ avoids the boundary cells for at least one of the $B+1$ offsets.

In each block there are at most $B$ movable interior cell types.
Sweep in increasing fractional part with decreasing cell index at ties.
Keep an exact vector $c$ of deletion populations so far, with
$\sum_i c_i\le B$, and an exact covered assigned-edge count.
For a point in a movable cell $j$, its earlier owned neighbors are
precisely earlier points in cells $j$ and $j+1$. If it is deleted, add
their total number to the covered count; if retained, add their deleted
number. A point in the first, frozen core cell uses the same retained
transition. A point in the last, frozen halo cell contributes zero:
its internal edges are not owned by the block and no point in a next
cell occurs. This counts every assigned edge once.

There are at most $\binom{2B}{B}\le4^B$ population vectors: they are
nonnegative $B$-tuples summing to at most $B$. The edge-count resource
has $O(n^2)$ values. The sweep therefore computes every local exact
coverage/cost pair in $2^{O(B)}\poly(L)$ time. Combine blocks by
knapsack on exact coverage and total deletion cost at most $B$.

Every selected vertex is nonboundary and consequently belongs to exactly
one block. Thus the united witness has exactly the summed cost, and
its globally covered-edge count equals the sum of the local assigned
counts. There are no additional effects from a selected halo vertex,
as all such vertices are forbidden. All resulting entries are exact,
and some offset captures every global deletion set of size at most $B$.
Taking the minimum cost per pair count proves the first claim.

For a decreasing target, the table determines whether $D_P(a)\le B$,
its value when so, and whether equality is attainable using exactly that
many deletions. Lemma~\ref{lem:approx-repair} then supplies the unrestricted
minimum if it is at most $B$, or reports that it is larger. Increasing
targets are handled in polynomial time as proved next. Rational cell
indices, residues and comparisons have polynomial bit complexity.
\end{proof}

\subsection{Increasing targets and succinct rational witnesses}
\label{app:approx-increasing}
We give the complete scalar construction needed when the binary target
can require exponentially many output points. Define
\[
 g_P(x)=|P\cap[x-1,x+1]|,
\]
and let $w$ be its largest value on the open cells between breakpoints
$p-1,p+1$, $p\in P$. Let
\[
 Z=\{x\in\R\setminus P:g_P(x)=w+1\},
 \qquad c=\max_t |Z\cap[t,t+1]|.
\]
At a breakpoint at most one neighbor enters and at most one leaves,
so $g_P(x)\le w+1$ everywhere and $Z$ is a finite set of rational
breakpoints. The parameters are computed by sorting and sweeping.
For empty $P$, take $w=c=0$.

\begin{lemma}\label{lem:approx-insertions}
For exactly $i$ inserted points outside $P$, the largest possible gain
in the pair count is
\[
 M(i)=iw+\binom i2+\min\{i,c\}.
\]
Every integer gain between zero and $M(i)$ is realizable. Consequently,
for $a\ge m(P)$, $\rho_P(a)$ is the least $i$ with
$M(i)\ge a-m(P)$. This value and a succinct rational witness are
computable in polynomial bit time.
\end{lemma}
\begin{proof}
Suppose an insertion set uses $t$ exceptional points of $Z$, and misses
$p$ mutual edges among these exceptional points. Removing one endpoint
of each missing pair leaves at least $t-p$ exceptional points forming
a clique; hence $t-p\le c$, and also $t-p\le i$. Original-to-insertion
edges contribute at most $iw+t$, while mutual insertion edges contribute
at most $\binom i2-p$. This proves the upper bound.

For attainment, choose $\min\{i,c\}$ points from a fixed maximum
exceptional clique. If $i>c>0$, place the other points in a sufficiently
short open interval immediately to the right of its leftmost point.
There the original degree is $w$, and every new point is within one
of all the chosen exceptional points. If $c=0$, use a short interval
inside an open cell of degree $w$. The inserted points form a clique,
giving the claimed gain.

For any fixed finite set of other points, moving one point towards a
separated position encounters all integer degrees between its initial
degree and zero. At most one neighbor starts or ends at each event;
when both occur, the allowed breakpoint value is one above the
neighboring open-cell value. If a breakpoint is a forbidden collision
coordinate, skipping it leaves neighboring open-cell degrees differing
by at most one. Moving inserted points one at a time therefore realizes
every total gain down to zero. Restoring deleted originals in any mixed
solution can only increase its count. Interpolation then gives an
insertion-only solution using no more edits, proving the formula for
$\rho_P(a)$. Binary search finds its value.

For completeness, interpolation need not enumerate $i$ points.
Choose a maximizing $i$-point configuration in which all generic points
form one rational arithmetic progression in the short interval above.
Choose its step using $i$, and remove its last point; if $i\le c$,
instead remove one of the chosen exceptional points. The remaining
configuration maximizes the gain for $i-1$ insertions. Minimality of
$i$ implies that the required degree of the last point is an integer
between one and $M(i)-M(i-1)$. Only this last point must be moved.

All explicit coordinates, the progression's start and step, and the
initial last point have a common positive integer denominator $D_0$
of polynomial bit length in $L+\log(i+1)$. The breakpoints and
forbidden coordinates of the other points lie on the grid $D_0^{-1}\mathbb Z$.
Consider the half-grid between the initial last point and a sufficiently
distant integer position. At a forbidden even grid index use the
preceding odd midpoint instead; every odd midpoint is allowed.
Neighbor counts at consecutive samples differ by at most one, including
simultaneous entry/exit events. The endpoint values bracket the desired
degree. Binary search preserving this bracketing, without assuming
monotonicity, finds an exact value in logarithmically many grid-index
evaluations. Each evaluation counts progression terms in the unit
neighborhood by integer floor and ceiling operations, and tests forbidden
progression membership in the same manner. Explicit points are checked
directly. The number of index bits is polynomial in $L+\log(i+1)$.
Thus the output uses polynomially many explicit points and one finite
arithmetic progression, with polynomial-bit parameters.
\end{proof}

\subsection{Completion of the approximation theorem}
\begin{proof}[Proof of Theorem~\ref{thm:approx-scalar}]
For $a\ge m(P)$, apply Lemma~\ref{lem:approx-insertions} exactly.
For $a<m(P)$, first use Lemma~\ref{lem:approx-small-budget} with
$B=\lceil2/\varepsilon\rceil$. If $\rho_P(a)\le B$, return the
exact optimum. Otherwise apply the quota scheme of
Appendix~\ref{app:approx-quota} with $T=m(P)-a$, then prune and repair
by Lemma~\ref{lem:approx-repair}. The output cost is at most
\[
 (1+\varepsilon/2)D_P(a)+1
 \le (1+\varepsilon/2)\rho_P(a)+1
 <(1+\varepsilon)\rho_P(a),
\]
because $\rho_P(a)>B\ge2/\varepsilon$. At most one point is inserted
in this case, and the output is explicit. The small-budget time
$2^{O(1/\varepsilon)}\poly(L)$ is dominated by the rounded-DP bound.
Scaling coordinates back by $r$ preserves every count and has
polynomial bit complexity.
\end{proof}

\begin{proof}[Proof of Corollary~\ref{cor:approx-plane}]
Use the decreasing-target planar instances of Theorem~\ref{thm:main}(2),
whose budget is an integer $B\ge1$. An EPTAS invoked with
$\varepsilon=1/(2B)$ returns a feasible solution of cost at most
$B+1/2$ on a yes-instance, hence of integer cost at most $B$. On a
no-instance every feasible cost exceeds $B$. Its running time would
be $f(B)\poly(L)$, contradicting $\mathrm{FPT}\ne\Wone$.
This is the standard implication from an approximation scheme to an
exact parameterized decision algorithm; no new planar reduction is used.
\end{proof}

%% file: scalar_shortfall_appendix.tex
\section{An exact algorithm parameterized by the count decrease}
\label{app:approx-shortfall}
The scalar budget algorithm also yields a complementary subexponential
bound in the requested change to the original pair count.

\begin{theorem}\label{thm:approx-shortfall}
Let $P\subseteq\Q$ be finite, let $r>0$ be rational, and let $a\ge0$
be a binary integer. Put $C=\max\{m_r(P)-a,0\}$.
The unrestricted optimum $\rho_P(a)$ and a realizing rational
configuration are computable in $2^{O(\sqrt C)}\poly(L)$ bit operations,
where the polynomial exponent is absolute. When $C>0$, the output is
explicit and uses at most one insertion. When $C=0$, it uses the
succinct representation of Lemma~\ref{lem:approx-insertions}.
\end{theorem}
\begin{proof}
Scale the radius to one and write $G$ for the input proximity graph.
If $a=m(P)$, return $P$. If $a>m(P)$, apply
Lemma~\ref{lem:approx-insertions}; both cases have $C=0$ and polynomial
bit complexity. Assume henceforth that $C=m(P)-a\ge1$.
Let
\[
 h=\lceil\sqrt C\rceil,
 \qquad k=\lceil2C/h\rceil,
 \qquad H=\{v\in P:\deg_G(v)\ge h\}.
\]
Both $h$ and $k$ are $O(\sqrt C)$.

If $|H|\ge k$, choose any $k$ vertices of $H$. Their degree sum is
at least $kh\ge2C$. Every edge incident to this set contributes at most
two to its degree sum, so the set covers at least $C$ edges. Hence
$D_P(a)\le k$ and, by Lemma~\ref{lem:approx-repair},
$\rho_P(a)\le k+1$. The elementary budget algorithm of
Lemma~\ref{lem:approx-small-budget}, run with budget $k+1$, computes
the exact optimum and witness in $2^{O(\sqrt C)}\poly(L)$ time.

Otherwise $|H|<k$. Enumerate every choice $X_H\subseteq H$ of deleted
high-degree vertices; all vertices of $H\setminus X_H$ are fixed as
retained. Let $e_H$ be the number of original edges incident to $X_H$,
counting each such edge once. These edges are already covered. Put
$P_0=P\setminus H$, and for $v\in P_0$ define
\[
 w(v)=|N_G(v)\cap(H\setminus X_H)|.
\]
Deleting $v$ covers its $w(v)$ edges to retained high-degree vertices.
Edges to deleted high-degree vertices have already been counted in
$e_H$ and are excluded from this weight.

Every low vertex has original degree less than $h$, and therefore the
induced unit interval graph $G[P_0]$ has clique number at most $h$.
Sweep its points in increasing coordinate order. Immediately before
processing $v$, forget all earlier low points at distance greater than
one from $v$. The remaining active earlier points, together with $v$,
form a clique; there are at most $h-1$ such earlier points. This is
the usual path decomposition, with bags of size at most $h$.

A dynamic-programming state records the deletion bits of the active
low points and the exact accumulated covered-edge count $e$. It stores
the minimum number of low deletions realizing that state and a
backpointer. Initialize $e=e_H$ and deletion cost zero. Forgetting a
vertex removes its bit without changing the count or cost. If there are
$t$ active earlier points, of which $d$ are deleted, the two introduction
transitions for $v$ are as follows:
\begin{itemize}
\item delete $v$: add $t+w(v)$ to $e$ and one to the deletion cost;
\item retain $v$: add $d$ to $e$, with no cost increment.
\end{itemize}
Append the chosen deletion bit for $v$ to the state. Every low--low edge
is counted at its later endpoint, every edge from a low point to a
retained high point is counted at its low endpoint if that point is
deleted, and all remaining covered edges belong to $e_H$. Forgotten
vertices have no later low neighbors. Thus the recurrence computes the
exact covered count for every deletion set consistent with $X_H$.
Keeping the minimum cost per state is valid because future increments
depend only on the active bits and the sweep position.

At completion, add $|X_H|$ to the deletion costs. Over all high-vertex
choices this computes a table $f(e)$: the minimum total deletion cost
covering exactly $e$ original edges, or infinity if no such deletion
set exists. Consequently it determines both
\[
 D=\min_{e\ge C}f(e)=D_P(a)
 \quad\text{and}\quad E=f(C).
\]
If $E=D$, return the corresponding deletion-only witness, which leaves
exactly $a$ pairs. Otherwise return the exact-target witness obtained
by pruning and repairing a cost-$D$ relaxed deletion set using
Lemma~\ref{lem:approx-repair}; its cost $D+1$ is the unrestricted
optimum. This distinction between $e\ge C$ and $e=C$ is necessary:
an optimum relaxed deletion need not attain the exact pair count.

There are $2^{|H|}=2^{O(\sqrt C)}$ high-vertex choices and at most
$2^h$ active bit patterns. The edge-count resource has at most
$\binom n2+1$ values. Each sweep and its backpointers therefore take
$2^{O(h)}\poly(L)$ time and space, with an absolute polynomial
exponent. Degrees, rational comparisons and weights are computable
in polynomial bit time. Combining the choices gives the stated time
bound. The repair uses polynomial-bit rational coordinates and at most
one insertion; scaling back by $r$ preserves the guarantee.
\end{proof}

%% file: scalar_equivalence_appendix.tex
\section{Scalar editing and prescribed-cardinality exact subsets}
\label{app:scalar-equivalence}

Throughout this appendix the radius is one. All graph inputs are represented
by finite sets of distinct rational points, and $m(S)$ counts pairs of points
in $S$ at distance at most one. Define
\[
 \mathcal E_P(k)=\{m(S):S\subseteq P,\ |S|=k\},
 \qquad f_P(k)=\min\mathcal E_P(k)
 \quad(0\le k\le |P|).
\]
The decision problem \textnormal{\textsc{Exact Subset}} asks, given $(P,k,a)$, whether
$a\in\mathcal E_P(k)$. The decision problem \textnormal{\textsc{Scalar Editing}} asks,
given $(P,a,B)$, whether $\rho_P(a)\le B$, allowing arbitrary finite sets of
distinct real output points. Cardinalities, budgets, and targets are
integers with binary encodings. We first construct a geometric device that
keeps an entire exact subset spectrum below the next cardinality minimum.

\subsection{Separated guard cliques}

\begin{lemma}[Guard cliques]\label{lem:scalar-guard}
Let $P=\{p_1,\ldots,p_n\}\subseteq\Q$ be nonempty and let $M\ge1$ be an
integer. One can add $q\le2n$ sets $G_j$ of $M$ distinct rational points
such that each $G_j$ is a clique at radius one, different $G_j$'s have no
edges between them, and every point of $P$ is adjacent to all points of
exactly two sets $G_j$ and to no other guard points. No original coordinate
is changed, and no guard point belongs to $P$.

The construction has $O(nM)$ output points, polynomial bit length per
coordinate in the input length and $\log(M+1)$, and time polynomial in
$nM$ and those bit lengths. In particular, when $M=O(n^2)$ it has
polynomial total bit complexity, even for binary-large coordinate gaps.
\end{lemma}
\begin{proof}
Let $\{x\}=x-\lfloor x\rfloor$. On the circle of circumference one,
choose $\alpha\in[0,1)$ to be the midpoint of a largest circular gap
between the distinct values $\{p_i\}$. If there is only one value, the
gap has length one. There are at most $n$ distinct values, so every
\[
 \theta_i=\{p_i-\alpha\}
 \quad\hbox{belongs to}\quad
 [\mu,1-\mu],\qquad \mu=\frac1{2n}.
\]
Set
\[
 z_i=\lfloor p_i-\alpha\rfloor,
 \qquad L_0=2+\max_i|z_i|,
 \qquad \eta=\frac{\mu}{8L_0},
 \qquad \tau=\frac{\eta}{4(M+1)}.
\]
Use only the indices
$J=\bigcup_i\{z_i,z_i+1\}$, so $q=|J|\le2n$. For $j\in J$, put
\[
 c_j=\alpha+j(1+\eta),
 \qquad
 G_j=\{c_j+\ell\tau:1\le\ell\le M\}.
\]
Each block has diameter less than $\eta/4<1$. Centers with distinct
integer indices are at distance at least $1+\eta$, so points in different
blocks are at distance greater than $1+\eta-\eta/4>1$.

For an original point,
\[
 p_i-c_{z_i}=\theta_i-z_i\eta
 \in[7\mu/8,\,1-7\mu/8],
\]
because $|z_i\eta|<\mu/8$. Its distance to the next center is
$c_{z_i+1}-p_i=1+\eta-(p_i-c_{z_i})$. Since $\eta\le\mu/16$,
both nearest-center distances are positive and at most $1-13\mu/16$,
and both are at least $7\mu/8$. A guard's displacement from its center
is less than $\eta/4\le\mu/64$. Thus $p_i$ is strictly within distance
one of every point in $G_{z_i}$ and $G_{z_i+1}$, and it coincides with
none of them. Every other center is more than $1+7\mu/8$ from $p_i$;
its block's displacement cannot create an edge or a coincidence. This
proves all geometric claims, including preservation of any original
pairs at distance exactly one.

The shift $\alpha$ is computed from at most two input fractional parts
and a midpoint. The integers $z_i,L_0$ have polynomial bit length, and
the displayed rational operations give polynomial bit length per guard
coordinate, also accounting for $\log(M+1)$. Only the indices in $J$ are
materialized; no unused grid positions are enumerated. The number of
coordinates written is $qM\le2nM$, proving the stated output and time
bounds.
\end{proof}

\subsection{The equivalence and the low-frontier embedding}

\begin{theorem}[Exact scalar equivalence]\label{thm:scalar-equivalence}
At the fixed radius one, \textnormal{\textsc{Scalar Editing}} and
\textnormal{\textsc{Exact Subset}} are polynomial many-one equivalent.
The forward construction maps $(P,k,a)$ with
$1\le k<n=|P|$ and $0\le a\le\binom n2$ to a strictly downward scalar
instance with edit budget $B=n-k$. The reverse construction for a
downward scalar instance with $0\le B<n$ has retained-population
deficit exactly $B$.

More precisely, for nonempty $P$ the forward construction produces
$P^+=P\cup G$ with
$|G|=qM$, $M=n+\binom n2+2$, and $H=q\binom M2$, such that
\begin{equation}\label{eq:scalar-guard-minimum}
 f_{P^+}(qM+k)=H+2Mk+f_P(k).
\end{equation}
For every $0\le k\le n$ and $0\le a\le\binom n2$,
\begin{equation}\label{eq:scalar-guard-spectrum}
 H+2Mk+a\in\mathcal E_{P^+}(qM+k)
 \iff a\in\mathcal E_P(k).
\end{equation}
The minimum identity also holds for every $0\le k\le n$. If $k<n$ and
$f_P(k)\le a\le\binom n2$, the encoded target lies in the low frontier:
\[
 f_{P^+}(qM+k)\le H+2Mk+a<f_{P^+}(qM+k+1).
\]
\end{theorem}

\begin{proof}
We give both reductions and their boundary cases.

\paragraph*{Counting in the guarded instance.}
Apply Lemma~\ref{lem:scalar-guard} with
$M=n+\binom n2+2$. Write $G=\bigcup_{j\in J}G_j$ and
$H=q\binom M2$. Let $U\subseteq P\cup G$, put $S=U\cap P$, and
let $h_j$ be the number of guard points omitted from $G_j$.
Set $h=\sum_jh_j$, and let $Z$ be the number of edges between $S$
and the omitted guard points. Since each omitted guard has at most
$n$ original neighbors, $0\le Z\le nh$. Exact edge accounting gives
\begin{equation}\label{eq:scalar-guard-count}
 m(U)=H-(M-1)h+\sum_j\binom{h_j}{2}
       +2M|S|-Z+m(S).
\end{equation}
In particular, if $|U|=qM+k+t$, then $|S|=k+t+h$ and
\begin{equation}\label{eq:scalar-guard-bound}
 m(U)\ge H+2Mk+2Mt+(M+1-n)h+m(S).
\end{equation}
Here $M+1-n=\binom n2+3$.

At cardinality $qM+k$, any set omitting a guard therefore induces more
than $H+2Mk+\binom n2$ edges. In contrast, every set $G\cup S$ with
$|S|=k$ induces exactly $H+2Mk+m(S)$ edges. This proves
\eqref{eq:scalar-guard-minimum} and~\eqref{eq:scalar-guard-spectrum}.
For the asserted low-frontier inequality, its lower bound is exactly
the hypothesis $a\ge f_P(k)$, and its upper bound follows from
\[
 a\le\binom n2<2M
 \le2M+f_P(k+1).
\]
Thus the low-frontier promise is conditional on $a\ge f_P(k)$; the
reduction below does not require or assume that promise.

\paragraph*{Exact subsets to unrestricted scalar editing.}
For $1\le k<n$ and $0\le a\le\binom n2$, set
\[
 P^+=P\cup G,\qquad
 A=H+2Mk+a,\qquad B=n-k,\qquad K=qM+k.
\]
An exact source $k$-subset gives the output $G\cup S$, with $A$ edges
and exactly $B$ deletions. Conversely, consider any finite real output
$Q$ with $m(Q)=A$ and $|P^+\triangle Q|\le B$. If it deletes $d$
original points of $P^+$ and inserts $i$ new points, then its retained
original set $U=P^+\cap Q$ has
\[
 |U|=|P^+|-d\ge |P^+|-B+i=K+i.
\]
Every $(K+1)$-subset of $P^+$ already induces more than $A$ edges by
\eqref{eq:scalar-guard-bound}, because $2M>a$. The same is true for
larger retained sets. Insertions cannot destroy their edges. It follows
that $|U|=K$, $d=B$, and $i=0$.
Equation~\eqref{eq:scalar-guard-spectrum} now forces $U$ to contain
every guard and to retain exactly $k$ source points inducing $a$ edges.
This soundness argument applies to arbitrary real insertion locations.

The constructed target is strictly downward, since
\[
 m(P^+)-A=2M(n-k)+m(P)-a>0
\]
when $k<n$. The guard construction has $O(n^3)$ points and polynomial
coordinate bit length, so this is a polynomial many-one reduction
preserving the stated deficit.

\paragraph*{The two alternatives for a downward scalar decision.}
For $0\le a<m(P)$ and $0\le B<n$, put $k=n-B$. We use the equivalence
\begin{equation}\label{eq:scalar-decision-disjunction}
 \rho_P(a)\le B
 \iff
 \left\{
 \begin{array}{l}
  \text{some $k$-subset induces exactly $a$ edges, or}\\
  \text{some $(k+1)$-subset induces at most $a$ edges.}
 \end{array}\right.
\end{equation}
An impossible cardinality is interpreted as false. To prove the forward
direction, if an output deletes exactly $B$ originals, it has no
insertions and yields the first alternative. If it deletes at most
$B-1$ originals, at least $k+1$ survive; any $k+1$ of them induce at
most the output's $a$ edges. Conversely, the first alternative gives
a deletion-only output. The second gives at most $B-1$ deletions
leaving at most $a$ edges, and Lemma~\ref{lem:approx-repair} supplies
an exact output with at most one further insertion. This proves
\eqref{eq:scalar-decision-disjunction}.

\paragraph*{Encoding the disjunction in one exact-subset instance.}
Take the same guards for $P$, so $M>n+a$. Add, beyond
$\max(P\cup G)+3$, the separated reservoir
\[
 R=\left\{\beta+\frac{j}{2M-a}:0\le j\le2M\right\}.
\]
The radius remains one. Its maximum degree is $2M$, and every integer
in $[2M-a,2M]$ occurs as a degree: the vertex indexed by $j$, for
$0\le j\le a$, has degree $2M-a+j$. Indeed, $a<M$, so the reservoir
is the $(2M-a)$-th power of a path on $2M+1$ vertices. Also
\[
 m(R)=\binom{2M+1}{2}-\binom{a+1}{2}.
\]
On $P\cup G\cup R$, request retained population and edge count
\[
 K'=qM+|R|+k,\qquad
 A'=H+m(R)+2Mk+a.
\]
The total population minus $K'$ is exactly $n-k=B$.

Consider a $K'$-subset $U$. Let $g=|G\setminus U|$,
$h=|R\setminus U|$, and $S=U\cap P$. Its population forces
$|S|=k+g+h$. Omitting $g$ core guards loses at most $(M-1)g$
internal guard edges and at most $ng$ source-to-guard edges. Omitting
$h$ reservoir points loses at most $2Mh$ reservoir edges. Hence
\begin{align*}
 m(U)
 &\ge H-(M-1)g+2M(k+g+h)-ng+m(S)+m(R)-2Mh\\
 &=H+m(R)+2Mk+(M+1-n)g+m(S).
\end{align*}
Because $M+1-n>a$, the equality $m(U)=A'$ forces $g=0$.
Let $L_R$ be the actual reservoir edge loss. With all core guards
retained, the exact target equation becomes
\begin{equation}\label{eq:scalar-reservoir-loss}
 m(S)=a+L_R-2Mh\le a,
\end{equation}
using $L_R\le2Mh$. If $h=0$, then $|S|=k$ and $m(S)=a$.
If $h\ge1$, then $|S|\ge k+1$ and $m(S)\le a$; any $k+1$ points
of $S$ satisfy the second alternative in
\eqref{eq:scalar-decision-disjunction}. This proves soundness.

For completeness, an exact source $k$-subset is combined with all of
$G\cup R$. For the second alternative, take a $(k+1)$-subset inducing
$e\le a$ edges, keep all core guards, and omit one reservoir vertex
of degree $2M+e-a$. That degree lies in $[2M-a,2M]$ and therefore
occurs. The resulting set has $K'$ points and
\[
 H+2M(k+1)+e+m(R)-(2M+e-a)=A'
\]
edges. Thus the disjunction is realized by a single exact-subset
instance, completing the reverse reduction.

This construction adds $O(n^3)$ points. Since $a<m(P)\le\binom n2$,
the reservoir denominator $2M-a$ and all counts have $O(\log(n+2))$
bits. Its anchor may be chosen as $\max(P\cup G)+4$, so its coordinates
also have polynomial bit length. No bound on the original coordinate
span is needed.

\paragraph*{Boundary cases and the full scalar problem.}
Invalid exact-subset cardinalities or trivially impossible targets may
be rejected directly;
$k=0$ and $k=n$ are decided by their unique retained set. To map such
already decided cases to strictly downward scalar instances, use
$P=\{0,1/2\}$, target zero, and budget one or zero for an affirmative
or negative instance, respectively. No parameter-preservation claim
is made for these direct branches.

For scalar editing, a target equal to $m(P)$ is immediate. Larger
targets are decided in polynomial bit complexity by
Lemma~\ref{lem:approx-insertions}, including binary-large targets.
For a downward target, $B\ge n$ is affirmative: retaining any one
original point leaves zero edges, and Lemma~\ref{lem:approx-repair}
gives an exact output of cost at most $n$. Empty inputs have no
downward target. These direct branches may be mapped to fixed
\textnormal{\textsc{Exact Subset}} instances: $(\{0,2\},1,0)$ is affirmative and
$(\{0,2\},2,1)$ is negative. The nontrivial downward construction
above applies to $0\le B<n$ and preserves its deficit exactly;
it does not expand a binary-large budget into that many points.
Together the branches establish the claimed equivalence for the full
scalar decision problem.
\end{proof}

\paragraph*{An explicit repair inside the encoded frontier.}
The forward embedding also gives a direct interpretation of the one-edit
difference at a missing source value. Suppose $k<n$ and
$f_P(k)\le a\le\binom n2$.
Retain all guards and a source $k$-subset inducing $b=f_P(k)$ edges.
If $g=a-b>0$, then $g\le\binom n2<M$. Let $c$ be the center of the
leftmost guard block from Lemma~\ref{lem:scalar-guard}. The new point
\[
 x=c-1+(g+1/2)\tau
\]
has exactly $g$ neighbors in that block and none elsewhere. The strict
separations in the guard proof put every source point farther than one
from $x$; all other guard blocks are farther still. The point $x$ is
outside the input and has polynomial rational bit length. Consequently,
for $A=H+2Mk+a$ and $B=n-k$,
\[
 \rho_{P^+}(A)=
 \begin{cases}
  B,&a\in\mathcal E_P(k),\\
  B+1,&a\notin\mathcal E_P(k),
 \end{cases}
 \qquad\text{provided }f_P(k)\le a\le\binom n2.
\]
The lower bounds follow from the forward reduction, so this conclusion
does not depend on restricting possible insertions to rational points.

\subsection{Single-instance reductions from extremal subset problems}

\begin{corollary}[Extremal subset reductions]
\label{cor:scalar-extremal-reductions}
On inputs represented by distinct rational points at radius one, each of
the following has a polynomial many-one reduction to
\textnormal{\textsc{Exact Subset}}, and hence to \textnormal{\textsc{Scalar Editing}}:
\begin{enumerate}
 \item deciding whether a $k$-subset induces at most $a$ edges;
 \item deciding whether a $k$-subset induces at least $a$ edges.
\end{enumerate}
For the displayed nontrivial constructions, with $n=|P|$ and
$1\le k<n$, the exact-subset deletion deficit and the composed scalar
edit budget are both $n-k+1$.
\end{corollary}
\begin{proof}
Let $m_0=m(P)$, first resolving trivial cardinalities and target ranges.
If $m_0=0$, both source questions are immediate. Otherwise put
$d=m_0+2$. For any integer $0\le h_0\le m_0$, add a separated reservoir
\[
 R_0=\{\gamma+j/d:0\le j\le d+h_0\},
 \qquad \gamma>\max(P)+3.
\]
Its degrees attain exactly the integers in $[d,d+h_0]$, and
\[
 m(R_0)=\binom{d+1}{2}+dh_0.
\]
The vertex indexed by $j$, for $0\le j\le h_0$, has degree $d+j$;
the degree formula for every index is
$\min\{d,j\}+\min\{d,d+h_0-j\}$. In particular, any two reservoir
omissions destroy at least
\[
 2d-1=2m_0+3
\]
reservoir edges. The inequality subtracts at most one edge counted at
both omitted endpoints, and further omissions cannot reduce the loss.

Write $B=n-k$. In each reduction request exactly
$k'=|R_0|+k-1$ retained points of $P\cup R_0$, so exactly $B+1$
points are omitted. We choose a total required edge loss $T$ with
\[
 m_0<T<2d-1.
\]
Source-only omissions cannot lose $T$ edges, while two reservoir
omissions already lose too many. Hence every exact solution omits
exactly one reservoir point and exactly $B$ source points. If those
source omissions lose $L$ edges, the required reservoir degree is $T-L$.

\paragraph*{At most $a$ retained edges.}
The case $a\ge m_0$ is affirmative for a valid cardinality, and negative
targets are impossible. For $0\le a<m_0$, choose
\[
 h_0=a,\qquad T=d+m_0,
 \qquad a'=m_0+m(R_0)-T=m(R_0)-d.
\]
Here $m_0<T=2m_0+2<2d-1$. Since $0\le L\le m_0$, a reservoir
degree $T-L\in[d,d+a]$ exists exactly when $L\ge m_0-a$.
This is equivalent to the retained source $k$-subset inducing at most
$a$ edges. A source witness chooses the reservoir vertex of degree
$T-L$, and the forced single omission proves the reverse implication.

\paragraph*{At least $a$ retained edges.}
For a valid cardinality, targets $a\le0$ are affirmative and targets
$a>m_0$ are negative. For $0<a\le m_0$, put
\[
 C=m_0-a,\qquad h_0=C,\qquad T=d+C,
 \qquad a'=m_0+m(R_0)-T.
\]
Again $m_0<T\le2m_0+2<2d-1$. A reservoir degree
$T-L\in[d,d+C]$ exists exactly when $0\le L\le C$, which is
equivalent to retaining at least $a$ source edges. The case $C=0$
is included: the reservoir is a clique and the source omissions
must destroy no edges.

Both constructions use $O(m_0)=O(n^2)$ additional points with
polynomial coordinate bit length, all at the unchanged radius one.
Their exact-subset deficit is
\[
 (n+|R_0|)-k'=n-k+1.
\]
The constructed cardinality satisfies $1\le k'<n+|R_0|$, so composing
with the forward construction in Theorem~\ref{thm:scalar-equivalence}
gives precisely that scalar budget. The composed output has $O(n^6)$
points and polynomial coordinate bit length. In both cases
$0\le m(R_0)-d\le a'\le m(P\cup R_0)$, so the guard theorem's window
through $\binom{n+|R_0|}{2}$ applies even if
$a'>\binom{k'}2$. Already decided source
cases may instead be sent to fixed affirmative or negative instances;
the displayed budget identity is asserted for the constructions, not
for those direct branches.
\end{proof}

\begin{corollary}[A known relaxed optimum]
\label{cor:scalar-known-relaxation}
For each nontrivial source construction in
Corollary~\ref{cor:scalar-extremal-reductions}, with $1\le k<n$, the
resulting scalar instance $(\widetilde P,A)$ has the explicitly known
relaxed deletion optimum
\[
 D_{\widetilde P}(A)
 =\min\{|X|:X\subseteq\widetilde P,
                  \ m(\widetilde P\setminus X)\le A\}
 =n-k+1.
\]
A deletion set of this cardinality leaving at most $A$ edges can be
constructed without knowing the source answer. Moreover,
\[
 \rho_{\widetilde P}(A)=
 \begin{cases}
  n-k+1,&\text{if the source instance is affirmative},\\
  n-k+2,&\text{if the source instance is negative}.
 \end{cases}
\]
\end{corollary}
\begin{proof}
Use the notation of the reservoir construction above, and put $B=n-k$,
so $B\ge1$. Its intermediate exact-subset input is
$\widehat P=P\cup R_0$, with requested population
$k'=|R_0|+k-1$ and requested count
$a'=m(\widehat P)-T$. Omit any two reservoir points and any $B-1$
source points. There are enough source points for these omissions.
The two reservoir points alone destroy at least $2d-1>T$ edges;
the other omissions cannot decrease the loss. This gives, independently
of the source answer, a $k'$-subset $S'$ satisfying
\[
 m(S')<a'.
\]
In particular $f_{\widehat P}(k')\le a'$, and
$0\le a'\le m(\widehat P)\le\binom{|\widehat P|}{2}$.

Apply the guard embedding to $(\widehat P,k',a')$. Retaining its guards
and $S'$ gives a ceiling-feasible output with exactly
$|\widehat P|-k'=B+1$ deletions. The next-cardinality bound in
Theorem~\ref{thm:scalar-equivalence} forbids fewer deletions from leaving
at most the encoded target $A$. Thus
$D_{\widetilde P}(A)=B+1$, with the displayed explicit witness.

By Corollary~\ref{cor:scalar-extremal-reductions}, an exact output of
cost $B+1$ exists precisely for an affirmative source instance. The
target is downward, so Lemma~\ref{lem:approx-repair} places its optimum
in $\{B+1,B+2\}$. This proves the dichotomy. Equivalently, the explicit
leftmost-guard insertion above supplies the $B+2$ upper bound.
\end{proof}

\paragraph*{Direct branches with a supplied relaxed optimum.}
Already decided source instances can also be mapped to fixed scalar
instances with known $D=1$. At target two and radius one, use
$P_{\rm yes}=\{0,1/5,6/5,7/5\}$ and
$P_{\rm no}=\{0,1/5,2/5,8/5\}$. Both inputs have three edges and
one deletion can leave at most two. The former has a one-deletion
exact witness; in the latter every single deletion leaves either one
or three edges, while an insertion cannot reduce the count.
Its exact optimum is two by Lemma~\ref{lem:approx-repair}.
Thus the supplied-relaxation promise is also available when the
source preprocessing determines the answer directly.

%% file: scalar_unary_appendix.tex
\section{Unary fields and a supplied scalar deletion optimum}
\label{app:scalar-unary}

Throughout this appendix the radius is one and $m(S)$ counts unordered
pairs at distance at most one. We first remove the hypothesis
$a\ge f_P(k)$ from the low-frontier promise in
Theorem~\ref{thm:scalar-equivalence}. We then compile polynomially bounded
integer unary weights into ordinary exact subset instances. These are
reduction theorems; they do not establish an NP-hardness classification
for scalar editing on the line.

\subsection{A normalization and high-degree guard cliques}

\begin{lemma}[Fractional-order normalization]
\label{lem:unary-normalization}
Given $n\ge1$ distinct rational points and a rational $0<\lambda\le1$,
one can construct an adjacency-equivalent unit interval representation
\[
 p_i'=c_i+\lambda\frac{r_i}{n+1},
 \qquad 0\le c_i\le2n-2,
 \qquad \{r_1,\ldots,r_n\}=\{1,\ldots,n\}.
\]
The $c_i$ are integers and the new points are distinct. The construction
has polynomial bit complexity in the input length and the bit length of
$\lambda$.
\end{lemma}
\begin{proof}
Write each point as its integer cell plus its fractional part. Sort the
fractional parts increasingly, breaking a tie by decreasing integer cell,
and use this order for the distinct ranks $r_i$. Compress the occupied
integer cells, starting with zero, by replacing each successive cell gap
$g$ by $\min(g,2)$. Their compressed labels are the $c_i$.

Points in one cell remain adjacent. For a point in cell $j$ and a point
in cell $j+1$, adjacency holds exactly when the first fractional part is
at least the second. The rank order preserves a strict comparison; when
the fractions are equal, the point in the later cell receives the smaller
rank, so the pair becomes a strict edge. A separation of at least two
cells remains a nonedge because the new fractional range is less than
one. These observations prove the claimed graph equality. There are at
most $n$ occupied cells and their compressed gaps are at most two, giving
the bound $2n-2$. All operations are rational comparisons and elementary
rational arithmetic.
\end{proof}

\begin{lemma}[High-degree path of guard cliques]
\label{lem:unary-high-path}
Let $(P,k,a)$ be an \textnormal{\textsc{Exact Subset}} instance with
$n=|P|\ge1$, $0\le k<n$, and $0\le a\le\binom n2$. In polynomial time
one can construct a represented unit interval graph $X$, a cardinality
$K$, and an integer target $T$ such that
\[
 |X|-K=n-k,
 \qquad
 T\in\mathcal E_X(K)\iff a\in\mathcal E_P(k).
\]
The construction has $O(n^3)$ points and polynomial coordinate bit
length. It also supplies a $K$-subset $U_0$ with
\[
 m(U_0)<T<m(X).
\]
In particular, the strict relaxed witness exists independently of the
answer to the source instance.
\end{lemma}
\begin{proof}
Apply Lemma~\ref{lem:unary-normalization} with $\lambda=1/100$.
Write $P'$ for the new source set and put $R=\max_i c_i\le2n-2$.
Every source point in cell $c$ lies in $(c,c+1/100)$. Set
\[
 M=n(n-1)+2,\qquad
 \eta=\frac1{100(R+3)},\qquad
 \varepsilon=\frac\eta{10},\qquad
 \tau=\frac\varepsilon{2M+1}.
\]
For each $j=-2,-1,\ldots,R+1$, put
\[
 g_j=j+\tfrac12-j\eta,
 \qquad
 G_j=\{g_j+\ell\tau:1\le\ell\le b_j\},
\]
where $b_{-2}=b_{R+1}=2M$ and every other $b_j=M$.
Let $G=\bigcup_jG_j$ and $H=m(G)$.

Every block is a clique, consecutive blocks are completely joined, and
nonconsecutive blocks have no edges between them. The maximum distance
across consecutive blocks is less than $1-\eta+\varepsilon<1$; the
minimum distance across blocks at index separation at least two is
greater than $2(1-\eta)-\varepsilon>1$. All these inequalities are strict.
The center drift satisfies $|j\eta|<1/100$, and each guard cluster has
width less than $1/1000$. A source point in cell $c$ is therefore adjacent
to every point of exactly $G_{c-1}$ and $G_c$: the intended distances are
less than $0.521$, whereas every other block lies more than $1.479$ away.
No source point coincides with a guard. Neither endpoint block sees a
source point, so every source vertex has exactly $2M$ guard neighbors.

There are at least four blocks. Every guard has degree within $G$ at
least $3M-1$: an interior block sees itself and its two neighbors, and
an endpoint block has $2M$ vertices and sees its neighboring $M$-block.
Set
\[
 X=P'\cup G,\qquad K=|G|+k,\qquad T=H+2Mk+a.
\]
If all guards are retained, a $K$-subset has the form $G\cup S$ with
$|S|=k$, and its edge count is $H+2Mk+m(S)$.

Suppose instead that a $K$-subset $U$ omits $h\ge1$ guards. It retains
$k+h$ source points, so $h\le n$. The number of lost guard edges is at
least $(3M-1)h-\binom h2$, and at most $2M(k+h)$ source--guard edges
survive. Hence
\begin{equation}\label{eq:unary-high-band}
 \begin{aligned}
 m(U)-(H+2Mk)
 &\le -(M-1)h+\binom h2+\binom n2\\
 &\le -(M-1)+2\binom n2=-1.
 \end{aligned}
\end{equation}
Since $a\ge0$, an exact-target witness must retain every guard. This
proves the exact-spectrum equivalence and the deficit identity.

Choose any $k+1$ source points and all but one guard. The resulting
$K$-subset $U_0$ satisfies $m(U_0)<H+2Mk\le T$ by
\eqref{eq:unary-high-band}. Also
\[
 m(X)-T=2M(n-k)+m(P)-a
 \ge2M-\binom n2>0.
\]
There are $(R+6)M=O(n^3)$ guards. The displayed rational coordinates have
polynomial bit length, completing the construction and its bounds.
\end{proof}

\begin{corollary}[The deletion optimum can be supplied]
\label{cor:scalar-global-known-d}
\textnormal{\textsc{Exact Subset}} is polynomially many-one equivalent
to the following promised scalar problem: given $(Q,b,D)$ with
$0\le b<m(Q)$ and $D=D_Q(b)$, decide whether $\rho_Q(b)=D$ rather than
$D+1$. For every source instance with $0\le k<n$ and
$0\le a\le\binom n2$, the forward reduction produces
\[
 D_Q(b)=n-k,\qquad
 \rho_Q(b)=
 \begin{cases}
 n-k,&a\in\mathcal E_P(k),\\
 n-k+1,&a\notin\mathcal E_P(k).
 \end{cases}
\]
It supplies an optimal relaxed deletion set whose retained graph has
strictly fewer than $b$ edges. The output has $O(n^9)$ points and
polynomial coordinate bit length.
\end{corollary}
\begin{proof}
Apply Lemma~\ref{lem:unary-high-path}, obtaining $(X,K,T)$ and $U_0$;
write $N=|X|$. In particular, $0\le T<m(X)\le\binom N2$ and $K<N$.
Apply the separated guard construction of
Theorem~\ref{thm:scalar-equivalence} to $X$, with clique size
$M_L=N+\binom N2+2$. Write $L$ for its guard set, $H_L=m(L)$,
$Q=X\cup L$, and
\[
 K_f=|L|+K,\qquad b=H_L+2M_LK+T.
\]
The set $L\cup U_0$ has $K_f$ points and strictly fewer than $b$ edges.
By \eqref{eq:scalar-guard-minimum},
\[
 f_Q(K_f+1)\ge H_L+2M_L(K+1)>b,
\]
because $2M_L>\binom N2\ge T$. Larger retained sets also have more than
$b$ edges. Thus
\[
 D_Q(b)=|Q|-K_f=N-K=n-k,
\]
and the displayed relaxed deletion set is optimal. The exact-spectrum
identity \eqref{eq:scalar-guard-spectrum} and
Lemma~\ref{lem:unary-high-path} identify its equality case with the
source exact subset. Lemma~\ref{lem:approx-repair} now gives the two
possible unrestricted costs, including arbitrary-real insertions.
The low-guard construction has $O(N^3)$ points; since $N=O(n^3)$, the
composed bound is $O(n^9)$.

For the reverse reduction, a promised input $(Q,b,D)$ asks exactly
whether $b\in\mathcal E_Q(|Q|-D)$. Indeed, a $D$-edit exact output
cannot insert a point: it would then delete at most $D-1$ originals,
whose retained edges already exceed $b$ by the definition of $D$.
Thus a cost-$D$ output is a pure exact deletion, and the converse is
immediate.

Source parameters outside $0\le k\le n$ and
$0\le a\le\binom n2$, an empty source, and $k=n$ are decided directly.
Fixed promised yes- and no-instances are, respectively,
\[
 (\{0,3/4,3/2,9/4\},2,1)
 \quad\hbox{and}\quad
 (\{0,1/4,1/2,3\},2,1).
\]
The first graph is $P_4$: an endpoint deletion leaves two edges and an
internal deletion leaves one. The second is $K_3\sqcup K_1$: a deletion
leaves either one or three edges, while deleting $1/2$ and inserting
$7/2$ gives two edges. Hence their exact costs are one and two, and
both have relaxed deletion minimum one and a strict undershoot witness.
Deficit preservation is asserted for the nontrivial construction, not
for these directly decided cases.
\end{proof}

\subsection{Compiling bounded integer unary fields}

\begin{theorem}[Unary fields]
\label{thm:scalar-unary}
Let $P$ be a represented unit interval graph on $n$ distinct rational
points, let $0\le k\le n$, and give each vertex an integer weight
$w_i$ with $|w_i|\le W$. Deciding whether some $k$-subset $S$ satisfies
\[
 m(S)+\sum_{i\in S}w_i=t
\]
reduces to ordinary \textnormal{\textsc{Exact Subset}} in time polynomial
in the rational input length, $n$, and $W$, with $O(n^4(W+1))$ output
points. On the construction branch $n\ge1$ and
$-nW\le t\le\binom n2+nW$, it preserves the deletion deficit $n-k$,
and every target witness retains all added guards. Source and target
witnesses are therefore in bijection on this branch.

In particular, this is a polynomial many-one reduction for unary-encoded
or polynomially bounded integer weights. No such claim is made for
unrestricted binary weights.
\end{theorem}
\begin{proof}
An empty source and targets outside the displayed range are handled
directly. Assume $n\ge1$. Apply
Lemma~\ref{lem:unary-normalization} with $\lambda=1$, translate the
leftmost point to zero, and sort the result together with its weights.
Writing $\ell=n+1$, the source coordinates now have the form
\[
 p_i'=s_i/\ell,\qquad
 0=s_1<s_2<\cdots<s_n=R<2n\ell,
\]
where the $s_i$ are integers.

\paragraph*{The fine grid.}
Use every integer block index from $j_-=-\ell-1$ through
$j_+=R+\ell$, and set
\[
 J=\max(|j_-|,|j_+|),\qquad
 \eta=\frac1{100\ell(J+1)},\qquad
 c_j=\frac{j+1/2}{\ell}-j\eta,\qquad
 \varepsilon=\frac{\ell\eta}{10}.
\]
After choosing block populations $b_j$, realize each block by
\[
 G_j=\{c_j+q\tau:1\le q\le b_j\},
 \qquad \tau=\frac{\varepsilon}{b_{\max}+1},
 \qquad b_{\max}=\max_jb_j.
\]
These blocks form the $\ell$th power of a path of cliques: blocks
$j,h$ are completely joined exactly when $|j-h|\le\ell$. At separation
$\ell$, the maximum distance is less than
$1-\ell\eta+\varepsilon<1$; at separation $\ell+1$, the minimum
distance is greater than
$1+1/\ell-(\ell+1)\eta-\varepsilon>1$.

The source vertex $p_i'$ sees exactly the complete blocks
\begin{equation}\label{eq:unary-window}
 \mathcal W_i=\{s_i-\ell,\ldots,s_i+\ell-1\},
\end{equation}
of which there are $2\ell$. Before the drift, the farthest included
center has distance $1-1/(2\ell)$ and the nearest excluded center has
distance $1+1/(2\ell)$. Every cluster point moves by less than
\[
 |j|\eta+\varepsilon
 <\frac1{100\ell}+\frac1{1000\ell}<\frac1{2\ell},
\]
so these block incidences are unchanged. The endpoint blocks lie outside
all source windows. The same bounds imply distinctness of all source
and guard points.

\paragraph*{Integer fields from extra populations.}
Initially set $z_j=0$. For $i=1,\ldots,n$, use the distinct pivot
$q_i=s_i+\ell-1$ and assign
\begin{equation}\label{eq:unary-field-pivot}
 z_{q_i}=w_i-\sum_{h<i:\ q_h\in\mathcal W_i}z_{q_h}.
\end{equation}
Later pivots lie to the right of earlier windows, so
$\sum_{j\in\mathcal W_i}z_j=w_i$ for every $i$.
This triangular elimination has polynomially bounded values. Indeed,
put $Z_i=\sum_{h\le i}z_{q_h}$, $Z_0=0$, and let $h_i$ be the first
index with $s_{h_i}\ge s_i-2\ell+1$. The earlier pivots in the window
are exactly those indexed $h_i,\ldots,i-1$, giving
\[
 Z_i=w_i+Z_{h_i-1},\qquad
 |Z_i|\le iW,\qquad
 |z_{q_i}|\le(2i-1)W\le2nW.
\]
Define
\[
 c_0=2nW+1,\qquad
 a_j=c_0+z_j\quad(j_-<j<j_+),\qquad C=2\ell c_0.
\]
Every $a_j$ is a positive integer at most $4nW+1$. Each source window
contains $2\ell$ interior blocks and hence satisfies
\begin{equation}\label{eq:unary-field-sum}
 \sum_{j\in\mathcal W_i}a_j=C+w_i.
\end{equation}

\paragraph*{Baseline populations and endpoint seals.}
Set
\[
 M=C+2nW+n(n-1)+2,
\qquad
 b_j=
 \begin{cases}
 (\ell+1)M,&j\in\{j_-,j_+\},\\
 M+a_j,&j_-<j<j_+.
 \end{cases}
\]
Let $G=\bigcup_jG_j$, $H=m(G)$, and $D_0=2\ell M+C$.
By \eqref{eq:unary-window} and \eqref{eq:unary-field-sum}, every source
vertex has exactly $D_0+w_i$ guard neighbors. Every guard has degree
within $G$ at least
\begin{equation}\label{eq:unary-guard-degree}
 \delta(G)\ge(2\ell+1)M-1.
\end{equation}
A block more than $\ell$ indices from both endpoints sees $2\ell+1$
baseline blocks. A block within $\ell$ indices of an endpoint sees at
least $\ell+1$ baseline blocks and the extra $\ell M$ vertices at that
endpoint. This proves \eqref{eq:unary-guard-degree}. There are at least
$2\ell+2$ blocks, so neither boundary argument is doubly truncated.

\paragraph*{Forcing every guard.}
Output $P'\cup G$ with cardinality $K=|G|+k$ and target
\[
 T=H+D_0k+t.
\]
This target is nonnegative: an endpoint guard clique gives
$H\ge\binom{(\ell+1)M}{2}>nW$, whereas $t\ge-nW$.
Retaining all guards gives the desired target exactly when the chosen
$k$-subset satisfies the source equation. For the converse, suppose a
$K$-subset $U$ omits a guard set $Y$ of size $h\ge1$, and put
$S=U\cap P'$. Then $|S|=k+h$ and $h\le n$. If $L_G(Y)$ is the number
of guard edges lost, \eqref{eq:unary-guard-degree} gives
\[
 L_G(Y)=\sum_{y\in Y}\deg_G(y)-m(Y)
 \ge[(2\ell+1)M-1]h-\binom h2.
\]
Let $Z\ge0$ count missing edges between $S$ and $Y$. Exact accounting is
\[
 m(U)=H-L_G(Y)+D_0(k+h)+\sum_{i\in S}w_i-Z+m(S).
\]
It follows that
\begin{equation}\label{eq:unary-field-omission}
 \begin{aligned}
 m(U)-(H+D_0k)
 &\le -(M-C-1)h+\binom h2+nW+\binom n2\\
 &\le -(M-C-1)+nW+2\binom n2\\
 &=-nW-1<t.
 \end{aligned}
\end{equation}
Thus every exact-target witness retains all guards, proving the claimed
equivalence, bijection, and deficit preservation.

There are $R+2\ell+2=O(n^2)$ blocks,
$C=O(n^2W+n)$, and $M=O(n^2(W+1))$. Their total population, including
the endpoint seals, is $O(n^4(W+1))$. All coordinates use rational
operations with numerator and denominator bit lengths polynomial in
the input length and $\log(n+W+1)$. Explicit output time is polynomial
in $n$, $W$, and the input bit length, as asserted.
\end{proof}

\paragraph*{Prescribed retained vertices.}
Arbitrary prescribed inclusions can be compiled by
Theorem~\ref{thm:scalar-unary}. To force a set $F$ of source vertices
into a $k$-subset with target $a$, assign weight $B$ to each vertex in
$F$, zero to the others, and request weighted target $B|F|+a$, where
$B>\binom n2$ and $0\le a\le\binom n2$. Omitting a prescribed vertex
cannot be compensated by induced edges. Prescribed excluded vertices
can be removed before the construction.

\paragraph*{The weighted relaxed witness.}
When $k<n$, choosing $k+1$ source vertices and omitting one guard gives
a strict undershoot witness by \eqref{eq:unary-field-omission}.
The endpoint seal gives $T\ge H-nW>0$. Moreover,
$D_0>\binom n2+2nW$, so the encoded target is strictly downward.
Composing this weighted construction directly with the
low-guard construction of Theorem~\ref{thm:scalar-equivalence} therefore
also supplies the known deletion minimum $n-k$, with
$O(n^{12}(W+1)^3)$ output points.

\subsection{A many-one reduction from cut problems}

\begin{corollary}[Maximum Cut and the known-deletion promise]
\label{cor:scalar-maxcut}
Maximum Cut on represented unit interval graphs polynomially many-one
reduces to \textnormal{\textsc{Exact Subset}}, and hence to the promised
scalar problem in Corollary~\ref{cor:scalar-global-known-d}. The same
holds when the size of one cut side is prescribed, including Maximum
Bisection. These implications do not assert NP-hardness of the source
problems.
\end{corollary}
\begin{proof}
Let the source graph be represented by $P$, let $n=|P|$, let
$m_0=m(P)$, and let $c$ be the requested cut threshold. Put
\[
 L_0=m_0+1,\quad D_{\max}=2m_0,\quad
 M_0=L_0D_{\max}+m_0,\quad H_0=2M_0+1.
\]
Give original vertex $v$ weight $L_0\deg(v)$. For every pair
\[
 0\le d\le2m_0,\qquad 0\le a\le m_0,\qquad d-2a\ge c,
\]
add one isolated selector vertex of weight $H_0-L_0d-a$. Add $n$
isolated zero-weight filler vertices. All new points are placed more
than one from the source and from one another, so the resulting graph
is still represented by distinct rational unit interval points.
Request cardinality $n+1$ and weighted target $H_0$.

For any original subset $S$, its weighted contribution is
\[
 F(S)=L_0\sum_{v\in S}\deg(v)+m(S)\in[0,M_0].
\]
Every selector has weight in $[M_0+1,2M_0+1]$. Without a selector, the
target cannot be attained; at least two contribute more than $H_0$, since every
other contribution is nonnegative. Hence exactly one selector is used.
If its pair is $(d,a)$, the target equation becomes
\[
 L_0\sum_{v\in S}\deg(v)+m(S)=L_0d+a.
\]
Because $0\le m(S),a<L_0$, it forces both $m(S)=a$ and
$\sum_{v\in S}\deg(v)=d$. The cut of $S$ has size $d-2a\ge c$.
Conversely, any cut meeting the threshold supplies its corresponding
selector and $n-|S|$ fillers, yielding the required cardinality and
weighted target.

There are $O((m_0+1)^2)$ selectors and all weights are
$O((m_0+1)^2)$, hence polynomially bounded in the source size.
An empty selector family is a directly resolved no-instance.
Theorem~\ref{thm:scalar-unary} converts this weighted exact problem to
ordinary \textnormal{\textsc{Exact Subset}}, and
Corollary~\ref{cor:scalar-global-known-d} gives the promised scalar
instance. For a prescribed cut-side size $k$, omit the fillers and
request cardinality $k+1$ instead. The same proof then forces exactly
$k$ original vertices.
\end{proof}

%% file: sparse_targets_appendix.tex
\section{Proof of the sparse-target theorem}\label{app:sparse-target}
We prove Theorem~\ref{thm:sparse-target} on the unrestricted real line.
The sample below depends on the number of inserted points alone; retained
original isolated points and deletions need no parameter bound.

\input{threshold_sample}
\input{typed_multiscale_theorem}

\subsection{Completion of the global editing algorithm}
\begin{proof}[Proof of Theorem~\ref{thm:sparse-target}]
If $A=0$, every inserted point can be removed without changing the target.
The optimum is a largest subset of $P$ with mutual distances greater than
$r_q$. Select the leftmost available original and continue strictly beyond
its radius-$r_q$ neighborhood. Exchanging the first point of an independent
set for the leftmost available original cannot obstruct later points, so
this greedy procedure is optimal. It also covers empty $P$.

Suppose $A\ge1$. Compress the target by retaining both endpoint radii of
each maximal constant run, as in Corollary~\ref{sample-sparse}. Write the
retained radii as $r'_1<\cdots<r'_s$ and their targets as
$a'_1\le\cdots\le a'_s=A$, with $s\le2(A+1)$. Put $a'_0=0$ and
$b_h=a'_h-a'_{h-1}$. Then $\sum_hb_h=A$.

Construct the sample of Lemma~\ref{sample-lemma} with $K=2A$, using all
originals and the retained radii. Corollary~\ref{sample-sparse} guarantees
$N=|U|\le(n+1)2^{O(A)}$ and an optimal continuum output contained in $U$.
Deduplicate by coordinate, and mark a coordinate original exactly when it
belongs to $P$. Apply Lemma~\ref{sparse-lem-typed-dp} to the annular demand
vector $\boldsymbol b$. If the returned optimum is $W^*$, output cost
$n-W^*$ and the selected point set. For every $Q\subseteq U$,
\[
 n-w(Q)=n-|Q\cap P|+|Q\setminus P|=|P\triangle Q|.
\]
Every finite-universe output is a valid real output, so
$\rho_P(\mathbf a)\le n-W^*$. Conversely, normalizing a continuum optimum
gives $n-W^*\le\rho_P(\mathbf a)$. The two optima coincide. All omitted target
constraints follow from nesting between their retained endpoints.

For completeness, every nonnegative nondecreasing target at distinct
positive radii is feasible. For each band $(r'_{h-1},r'_h]$, take $b_h$
disjoint pairs at a rational distance in that band, with different pairs
separated by more than $r'_s$. Translate the construction away from the
finite set $P$ and delete the originals. This uses at most $2A$ new
points and proves existence of an optimum, without asserting that this
particular construction is optimal.

The sample takes $(n+1)2^{O(A)}\poly(L)$ bit operations to construct.
The finite optimization takes
$N(A+s+1)^{O(1)}(8s)^A$ operations on polynomial-bit indices and resource
counters. Substituting $s\le2(A+1)$ and the sample bound yields
$2^{O(A\log(A+2))}(n+1)\poly(L)$ bit operations. Reading and compressing
the original threshold list is included in $\poly(L)$; its length does
not enter the parameter exponent. All selected coordinates have
$O(L+\log(A+2))$ bits by Lemma~\ref{sample-lemma}. The returned optimum
has at most $2A$ inserted points because new singleton components were
excluded, and every other inserted point is incident to an outer edge.
\end{proof}

The parameter is the numerical value $A$. An explicit witness may contain
$n+2A$ points, so this theorem is not a polynomial-time claim for binary-large
$A$. Its guarantee is complementary to the edit-budget algorithm of
Theorem~\ref{thm:main}(1): it permits unbounded deletions and an input number
of radii, while using the nested threshold structure.

\subsection{The planar zero-target obstruction}
\begin{proposition}[Classical consequence at zero target]\label{sparse-zero-plane}
Given rational $P\subseteq\Q^2$ and a budget $B$, deciding whether
$\rho_P(0)\le B$ for the single closed unit-proximity count is NP-complete.
Consequently parameterizing planar editing by the target count is
para-NP-hard even at parameter value zero.
\end{proposition}
\begin{proof}
Let $G_P$ be the graph joining pairs of originals at Euclidean distance
at most one. In an output with no close pair, every inserted point is
isolated and can be removed without changing the target. The retained
originals must form an independent set, and every independent original
set is a feasible output. Therefore
\[
 \rho_P(0)=|P|-\alpha(G_P)=\tau(G_P),
\]
where $\tau$ denotes minimum vertex-cover size. Membership in NP follows
by certifying the retained subset and comparing squared rational distances.

Clark, Colbourn, and Johnson~\cite[Theorem~4.1]{clark1990} prove
NP-completeness of unit-disk Vertex Cover through a geometric construction
of even subdivisions of planar graphs of maximum degree three.
Their proof supplies a representation; the following elementary refinement
makes its rational encoding explicit. Start from the polynomial orthogonal
integer-grid drawing used there and scale it by ten. Put vertices at unit
steps along every routed edge. On a straight portion of each route, away
from its endpoints and bends, replace three consecutive unit steps by four
steps of length $3/4$. Each whole route had even integer length and now
has an odd number of graph edges, hence an even number of internal
vertices. Nonconsecutive points on a straight portion are more than one
apart; around a right-angle bend their nearest distance is $\sqrt2$;
distinct nonincident routes remain separated by the grid scaling. Thus
the proximity graph is exactly the required subdivision. All coordinates
have denominator at most four and polynomial magnitude, and the number
of subdivision points is polynomial. The vertex-cover equivalence in
the cited reduction therefore holds with a supplied polynomial-bit
rational point representation at threshold one. Combining it with the
displayed identity proves the claim.
\end{proof}
This proposition uses established unit-disk hardness. The positive
sparse-target algorithm is the additional result; the proposition identifies
its dimensional limit without supplying another new hardness reduction.

%% file: threshold_sample.tex
% Standalone, self-contained normalization lemma for distance thresholds.
% All labels are prefixed sample- for safe integration into a new manuscript.
\subsection{A small rational sample for nested distance thresholds}
\label{sample-section}

Let $P\subset\mathbb Q$ be a set of $n$ distinct originals, and let
$r_1,\ldots,r_s>0$ be rational thresholds. Their binary input length is
$L$. Let $K\ge1$ be an insertion bound. Empty $P$ and $s=0$ are allowed,
with a maximum over an empty set interpreted as zero.
Choose a positive integer $D$ divisible by all denominators of the
original coordinates and thresholds; their product or least common
multiple suffices and has $O(L)$ bits. Define
\begin{align}
 \delta&=\frac{1}{D(K+2)},\label{sample-delta}\\
 W&=\left\lceil\max_{p\in P}|p|\right\rceil
       +\left\lceil\max_{1\le h\le s}r_h\right\rceil+2,
 &R&=(K+1)W.\label{sample-anchor}
\end{align}
Let
\begin{equation}\label{sample-universe}
 U=\left\{a+\sum_{h=1}^{s}c_hr_h-d\delta:
 a\in P\cup\{R\},\quad \mathbf c\in\mathbb Z^s,\quad
 \|\mathbf c\|_1\le K,\quad d\in\{0,\ldots,K\}\right\}.
\end{equation}
In particular $P\subseteq U$.

\begin{lemma}[Uniform threshold sample]\label{sample-lemma}
For every set of at most $K$ real insertions outside $P$, there is a
replacement by distinct coordinates in $U\setminus P$ preserving their
order, their order relative to every original, and every truth value
$|x-y|\le r_h$ on pairs from the union of originals and insertions.
This guarantee is independent of how many originals are deleted.
Moreover
\begin{equation}\label{sample-size}
 |U|\le(n+1)(K+1)\,2^{\min\{K,s\}}\binom{K+s}{s}.
\end{equation}
Every coordinate has $O(L+\log(K+2))$ bits. The set can be enumerated
and deduplicated within its displayed cardinality bound times a fixed
polynomial in $s+L+\log(K+2)$.
\end{lemma}
\begin{proof}
Fix a feasible real configuration with $k\le K$ insertions, represented
by unknowns $x_1,\ldots,x_k$. Record every order comparison involving an
insertion and every threshold truth value on each increasing pair
$u<v$ involving an insertion. An order comparison is $u-v<0$.
A true threshold is $v-u\le r_h$; a false threshold is $u-v<-r_h$.
After substituting the fixed originals, all constraints have the form
\[
 x_v-x_u\mathrel{\triangleleft} b,
 \qquad \triangleleft\in\{<,\le\},
\]
on vertices $0,1,\ldots,k$, where $x_0=0$. Every right-hand side $b$
is a multiple of $1/D$. A row represents a directed edge $u\to v$ of
weight $b$. Replace the weight by $b-\delta$ exactly when the row is
strict.

First, the tightened graph has no negative directed cycle. It suffices
to consider simple cycles, whose length is at most $k+1\le K+1$.
Summing the original inequalities around a cycle gives a nonnegative
total weight, and gives a strictly positive total if any row is strict.
In the latter case the total is at least $1/D$, because all original
weights are multiples of $1/D$. Tightening subtracts at most
$(K+1)\delta<1/D$. A cycle containing no strict row is unchanged.
Thus every simple cycle remains nonnegative.

Now add the upper bound $x_i\le R$ for every unknown, represented by
an edge $0\to i$ of weight $R$. Every old tightened edge has absolute
weight at most $W$: before tightening its magnitude is at most
$\max_{p\in P}|p|+\max_h r_h$, with zero terms omitted, and
$\delta<1$. A simple cycle using an added edge uses exactly one such
edge, since all added edges leave vertex $0$, and at most $k$ old edges.
Its total weight is at least
\[
 R-kW\ge(K+1)W-KW=W>0.
\]
Consequently the augmented graph also has no negative cycle, and every
vertex is reachable from $0$.

Let $x_i'$ be the shortest-path distance from $0$ to $i$. A minimum
path can be chosen simple by removing nonnegative cycles; hence it
contains at most $k$ edges. Also the distance from $0$ to itself is zero.
For each edge $u\to v$ of weight $b'$, shortest paths give
$x_v'-x_u'\le b'$. Thus the distances satisfy every tightened constraint
and, because $\delta>0$, every original strict or weak constraint.
In particular, no two inserted coordinates coincide and none equals
any original, including an original that is subsequently deleted.

It remains to place the distances in the same signature-independent
set $U$. A simple path from $0$ cannot return to $0$. Its first edge
has either weight $R$, or weight
\[
 p+\sigma r_h-\epsilon\delta
 \quad\hbox{or}\quad p-\delta,
 \qquad p\in P,\quad \sigma\in\{-1,1\},\quad
 \epsilon\in\{0,1\}.
\]
These are precisely the possible unary upper bounds obtained by
substituting an original; listing both signs and both slack choices is
a harmless superset of the actual cases. Every later edge joins two
unknowns and contributes either $\pm r_h-\epsilon\delta$ or $-\delta$.
Because the entire path has at most $k\le K$ edges, its weight is
$a+\sum_hc_hr_h-d\delta$ for an anchor $a\in P\cup\{R\}$ with
$\|\mathbf c\|_1\le K$ and $0\le d\le K$. Therefore every $x_i'$ lies
in $U$.

For the size bound, there are $\binom{K+s}{s}$ nonnegative integer
vectors of coordinate sum at most $K$. Each such vector has at most
$\min\{K,s\}$ nonzero coordinates, so assigning their signs gives at
most $2^{\min\{K,s\}}$ signed vectors. Multiply by the $n+1$ possible
anchors and $K+1$ slack coefficients. Duplicate resulting coordinates
only decrease the size, and $P$ is already included by $\mathbf c=0,d=0$.

All original coordinates and thresholds have denominators dividing
$D$, and $R$ is an integer. Thus each candidate has denominator dividing
$D(K+2)$. Its magnitude is bounded by
$\max\{R,\max|p|\}+K\max_h r_h+K\delta$.
Both the denominator and the numerator consequently have
$O(L+\log(K+2))$ bits. Enumerating the signed vectors recursively,
forming these rational numbers, and sorting them establishes the stated
construction bound.
\end{proof}

\begin{corollary}[Sparse multiscale target universe]\label{sample-sparse}
Let $0<r_1<\cdots<r_q$ and let the requested cumulative profile satisfy
$0\le a_1\le\cdots\le a_q=A$. There is a universal rational coordinate
set of size $(n+1)2^{O(A)}$ containing some optimum for unrestricted
exact insertion/deletion editing to that profile. It can be constructed
in $(n+1)2^{O(A)}\operatorname{poly}(L)$ bit operations, and each
coordinate has $O(L+\log(A+2))$ bits. No bound on the number of deletions
or the input number $q$ of thresholds is required.
\end{corollary}
\begin{proof}
Retain the first and last radius of each maximal constant run of the
target. There are at most $A+1$ runs, so the resulting number of thresholds
is $s\le2(A+1)$. The compressed target is equivalent to the full target:
any omitted count is squeezed between its two retained, equal endpoint
counts. In particular the outermost threshold is retained.

In a minimum-cost solution, each inserted point has a neighbor within
the outermost threshold: otherwise it can be removed without changing
any requested count. A graph with exactly $A$ edges has at most $2A$
nonisolated vertices. Hence at most $K=2A$ insertions occur, even though
arbitrarily many originals may be deleted or retained as isolated points.

For $A\ge1$, apply Lemma~\ref{sample-lemma} to the compressed thresholds.
Its size bound is at most
\[
 (n+1)(2A+1)\,2^{2A}\,2^{4A+2}
 =(n+1)(2A+1)2^{6A+2}.
\]
The normalization preserves all compressed pair truths and all original
identities, and hence the compressed target and the edit cost. Nesting
then gives the complete original target. When $A=0$, all insertions can
be discarded, so $U=P$ suffices. Reading and compressing the original
threshold list takes polynomial time in its full encoding length $L$.
\end{proof}

\paragraph*{Scope of this corollary.}
The parameter is the numerical outer target $A$, rather than its binary
length. This is a finite-sampling result; a separate exact optimization
argument is required to obtain an FPT editing algorithm from the sample.
For fixed $s$, the stronger bound~\eqref{sample-size} is polynomial in
$K$ rather than exponential in $K$.

%% file: typed_multiscale_theorem.tex
\subsection{Exact optimization over a typed distance universe}
\label{sparse-app-typed}

This section gives the finite optimization algorithm used for sparse target
profiles.  It is independent of the construction of the candidate universe.
We use extremal order-preserving induced embeddings, as developed
in~\cite{heggernes2015}, and give the required form with unary
types and exact distance bands explicitly.  The component dynamic program
tracks exact band counts and signed, rather than cardinality, objectives.

Let $U=\{u_0<\cdots<u_{N-1}\}\subseteq\mathbb Q$ be a deduplicated universe,
let $P\subseteq U$ be the original points, and put
\[
 \tau(u)=\begin{cases}1,&u\in P,\\-1,&u\in U\setminus P.\end{cases}
\]
Fix rational radii $0<r_1<\cdots<r_s$ and write $r_0=0$.
For $Q\subseteq U$, let $b_h(Q)$ count the pairs whose distance lies in
$(r_{h-1},r_h]$, and let $w(Q)=\sum_{u\in Q}\tau(u)$.
The input demand vector is $\boldsymbol b\in\mathbb Z_{\ge0}^{s}$, and
$A=\sum_{h=1}^{s}b_h$.  We call the graph joining the pairs at distance at
most $r_s$ the \emph{outer graph}.

\begin{lemma}[Typed finite-universe optimization]
\label{sparse-lem-typed-dp}
After sorting $U$ and rational boundary preprocessing, a maximum-weight
subset $Q\subseteq U$ with $b_h(Q)=b_h$ for every $h$, or a report of
infeasibility, can be computed in
\[
 O\!\left(N(A+s+1)(8s)^A\right)
\]
word operations.  A witnessing subset is returned within the same bound.
The algorithm also computes the optimum for every demand vector
coordinatewise bounded by $\boldsymbol b$.  In particular, for
$s\le2(A+1)$ its running time is
$N2^{O(A\log(A+2))}$, apart from polynomial bit-arithmetic factors.
\end{lemma}

The empty universe is immediate, so assume $N\ge1$.
An isolated vertex of the outer graph contributes to no band count.
Deleting such a vertex of type $-1$ increases the weight by one.
Thus an optimum has no new isolated point.  All other new points are
incident to one of its $A$ outer edges, so an optimum contains at most
$2A$ new points.  Original singleton components are unrestricted in number.

\subsubsection{Connected typed patterns}
\label{sparse-sec-patterns}

Consider a nontrivial connected outer component, with its vertices in
increasing coordinate order $0,\ldots,t-1$.  Its left neighbors at position
$j$ form an interval $\ell_j,\ldots,j-1$, and the indices $\ell_j$ are
nondecreasing.  Connectivity implies that consecutive vertices are adjacent:
otherwise the gap between them separates the component.  Consequently the
positive left-neighbor counts $d_j=j-\ell_j$, for $1\le j<t$, satisfy
\begin{equation}
 \label{sparse-eq-pattern-code}
 d_1=1,\qquad d_j\le d_{j-1}+1,\qquad
 \sum_{j=1}^{t-1}d_j=e,
\end{equation}
where $e$ is the component's number of outer edges.  Conversely, such a
sequence determines a connected proper interval ordered graph: its
nondecreasing left boundary has the umbrella property.  In particular,
there are at most $2^{e-1}$ ordered patterns with exactly $e\ge1$ edges,
because their degree sequences are distinct positive compositions of $e$.
Each has $t\le e+1$ vertices.

For every such outer pattern, label each edge by a band in $\{1,\ldots,s\}$
and each vertex by a type in $\{1,-1\}$.  Discard a pattern if its vector
$\boldsymbol c(H)$ of band populations exceeds $\boldsymbol b$ in any
coordinate.  The labels need not be geometrically consistent; the embedding
test below rejects inconsistent patterns.  A pattern's signed weight
$w(H)$ is the sum of its vertex labels and is independent of its embedding.

The number of typed, band-labeled patterns with $e\ge1$ outer edges is at
most $2^{e-1}s^e2^{e+1}=(4s)^e$.  Include one additional pattern, the
singleton of type $1$, but not the dominated singleton of type $-1$.
Thus the number $C$ of enumerated patterns satisfies
\begin{equation}
 \label{sparse-eq-pattern-count}
 C\le1+\sum_{e=1}^{A}(4s)^e\le2(4s)^A.
\end{equation}
Patterns with more than $N$ vertices can also be discarded.

\subsubsection{Least embeddings with types and exact bands}
\label{sparse-sec-typed-embedding}

For $1\le h\le s$ and $0\le j<N$, precompute
\begin{align*}
 L_h(j)&=\min\{i:u_i\ge u_j-r_h\},\\
 R_h(j)&=\min\bigl(\{i:u_i>u_j+r_h\}\cup\{N\}\bigr).
\end{align*}
Both arrays are nondecreasing in $j$.  The weak comparison in $L_h$ and
the strict comparison in $R_h$ reflect that a pair at distance exactly
$r_h$ belongs to band $h$ or an earlier band.  For
$\varepsilon\in\{1,-1\}$, also precompute the nondecreasing projection
\[
 \pi_\varepsilon(v)
 =\min\bigl(\{i\ge v:\tau(u_i)=\varepsilon\}\cup\{N\}\bigr),
 \qquad 0\le v\le N.
\]
All these arrays take $O(sN)$ rational comparisons and index operations
after sorting.

Fix a pattern $H$ with ordered vertices $0,\ldots,t-1$, outer left
boundaries $\ell_j$, vertex labels $\varepsilon_j$, and edge-band labels
$h(i,j)$.  An induced ordered embedding in the host suffix starting at
$v$ is exactly a vector of indices $x_0,\ldots,x_{t-1}$ satisfying its
type domains, the range $0\le x_j<N$, and
\begin{align}
 x_0&\ge v,\qquad x_j\ge x_{j-1}+1
 &&(1\le j<t),
 \label{sparse-eq-order}\\
 x_i&\ge L_{h(i,j)}(x_j)
 && (ij\in E(H),\ i<j),
 \label{sparse-eq-upper}\\
 x_j&\ge R_{h(i,j)-1}(x_i)
 && (ij\in E(H),\ i<j,\ h(i,j)>1),
 \label{sparse-eq-lower}\\
 x_j&\ge R_s(x_{\ell_j-1})
 && (1\le j<t,\ \ell_j>0).
 \label{sparse-eq-outer-nonedge}
\end{align}
Here the type domain of $x_j$ is the set of indices of coordinates of
type $\varepsilon_j$.
Equations~\eqref{sparse-eq-upper}--\eqref{sparse-eq-lower} impose precisely
$r_{h(i,j)-1}<u_{x_j}-u_{x_i}\le r_{h(i,j)}$; for band one, the strict
lower inequality follows from~\eqref{sparse-eq-order}.
Equation~\eqref{sparse-eq-outer-nonedge} excludes the last forbidden outer
predecessor and therefore every earlier predecessor.  Every required outer
edge receives its own band constraints.  Thus these conditions preserve
all pair labels, including outer nonedges.

Each bound has the form $x_i\ge f(x_j)$ for a nondecreasing function $f$.
To enforce it, raise $x_i$, if necessary, to
$\pi_{\varepsilon_i}(f(x_j))$.  Initialize
$x_i=\pi_{\varepsilon_i}(v)$ for every $i$, and propagate violated bounds
using a queue of changed coordinates.  A coordinate reaching the sentinel
$N$ reports infeasibility.

\begin{lemma}[Least typed embedding]
\label{sparse-lem-least-typed}
The propagation procedure either reports that no embedding exists or
returns an embedding componentwise at most every feasible embedding in the
suffix.  For a fixed pattern $H$, its least embeddings for all suffixes
$v=0,\ldots,N-1$ can be computed in $O(N(A+1))$ operations, including
writing their coordinate tuples.
\end{lemma}

\begin{proof}
The initial vector is componentwise at most every feasible embedding.
Suppose this remains true for a feasible vector $y$ immediately before
enforcing $x_i\ge f(x_j)$.  Since $f$ and the projection are nondecreasing,
and $y_i$ is in its required domain,
\[
 \pi_{\varepsilon_i}(f(x_j))
 \le\pi_{\varepsilon_i}(f(y_j))\le y_i.
\]
Every update therefore preserves the invariant.  The coordinates increase
and have finite domains, so propagation terminates.  At termination all
constraints hold.  Reaching $N$ contradicts the invariant for any feasible
embedding.  This proves both correctness and componentwise leastness.

For the all-suffix computation, first obtain the least embedding for
$v=0$.  On increasing $v$ by one, reuse the current fixed point and raise
$x_0$ to $\pi_{\varepsilon_0}(v)$ if necessary, then propagate again.
Strict order implies the new suffix floor for every other variable.
Every embedding feasible in the new suffix was feasible in the old one,
and hence dominates the old least vector.  The preceding invariant proof
therefore applies unchanged.  Once a suffix is infeasible, every later
suffix is infeasible as well.

Throughout this entire sequence, each coordinate index increases at most
$N$ times.  There are $O(A+1)$ constraints: at most two per outer edge,
one per consecutive pattern pair, and one per nonempty forbidden outer
prefix.  A constraint is reevaluated only initially or after its source
coordinate changes.  Thus the total number of evaluations is $O(N(A+1))$.
Copying the at most $N$ tuples of length at most $A+1$ has the same bound.
\end{proof}

\subsubsection{Exact signed resource recurrence}
\label{sparse-sec-typed-recurrence}

Let
\[
 \mathcal B=\prod_{h=1}^{s}\{0,\ldots,b_h\}.
\]
Since $d+1\le2^d$ for every nonnegative integer $d$,
\begin{equation}
 \label{sparse-eq-state-count}
 |\mathcal B|=\prod_{h=1}^{s}(b_h+1)\le2^{\sum_hb_h}=2^A.
\end{equation}
In particular, zero-demand bands do not increase the number of states.

For a pattern with a feasible least embedding in suffix $v$, denote its
last host index by $z_H(v)$.  Define $F(v,\boldsymbol\beta)$ to be the
maximum signed weight of a selected subset in that suffix with exact band
vector $\boldsymbol\beta\in\mathcal B$, and use $-\infty$ for infeasibility.
The terminal conditions are
$F(N,\boldsymbol0)=0$ and
$F(N,\boldsymbol\beta)=-\infty$ for
$\boldsymbol\beta\ne\boldsymbol0$.
For $v<N$, the recurrence is
\begin{equation}
 \label{sparse-eq-typed-dp}
 F(v,\boldsymbol\beta)=
 \max\left\{
 \begin{array}{l}
 0\quad\text{if }\boldsymbol\beta=\boldsymbol0,\\[2pt]
 w(H)+F\!\left(R_s(z_H(v)),\,
                    \boldsymbol\beta-\boldsymbol c(H)\right)
 \end{array}\right\},
\end{equation}
where the second line ranges over the patterns with a feasible least
embedding and $\boldsymbol c(H)\le\boldsymbol\beta$ coordinatewise.
The maximum of an empty set is $-\infty$.
Because $R_s(z_H(v))>z_H(v)\ge v$, states can be evaluated in decreasing
order of $v$.

\begin{proof}[Correctness of the recurrence]
Every transition is sound.  All points of its suffix solution lie strictly
more than $r_s$ to the right of its selected pattern.  Hence no pair joining
the two parts contributes to any band, and both exact band vectors and
signed weights add.

Conversely, take an optimal nonempty solution in suffix $v$, after removing
any new isolated points.  Its leftmost outer component is an enumerated
pattern $H$, including the original singleton case.  Replace its embedding
by the least embedding supplied by Lemma~\ref{sparse-lem-least-typed}.
The replacement preserves its band vector and its signed weight, because
these are fixed by the edge and vertex labels of $H$.  Its right endpoint
moves weakly left.  Therefore the original remaining components are still
strictly more than $r_s$ to its right and are available in the transition's
suffix.  Induction on the suffix proves that the recurrence attains the
optimal weight.  A component may have negative signed weight; no part of
the argument discards such a component when it is needed for exact
resources.
\end{proof}

To finish Lemma~\ref{sparse-lem-typed-dp}, enumerate the patterns and compute
their least-embedding tables in $O(N(A+1)C)$ operations.
There are at most $(N+1)2^A$ resource states.  Testing a pattern and forming
the residual vector takes $O(s)$ operations, so the dynamic program takes
$O(Ns2^AC)$ operations.  Together with~\eqref{sparse-eq-pattern-count},
these bounds give $O(N(A+s+1)(8s)^A)$.
Store the maximizing pattern and successor for every feasible state and
the least-embedding tuples.  Backtracking then returns a witnessing subset
within the same parameterized bounds.  Sorting and computing the boundary
arrays require exact rational comparisons; all later operations use
indices, labels, and resource counters of polynomial bit length.

\paragraph*{Interface to continuum editing.}
The preceding lemma needs only a candidate-universe guarantee that
preserves all relevant comparisons and the distinction between originals
and new points for configurations with at most $2A$ insertions.
The observation preceding Section~\ref{sparse-sec-patterns} supplies that
insertion bound for an optimum, independently of its number of deletions.
For a deduplicated universe, mark a coordinate original exactly when it
belongs to $P$; in particular, an original coordinate is never also offered
as a new point.  The signed objective then gives exactly
\[
 |P\triangle Q|=|P|-w(Q).
\]
Thus any candidate universe with the stated preservation guarantee can
be combined directly with Lemma~\ref{sparse-lem-typed-dp}, without a bound
on the total edit distance.

%% file: privacy_statement_appendix.tex
\section{Private release: statement and construction}\label{app:privacy-statement}
Fix public rational radii $0<r_1<\cdots<r_q=R$ and let $F_h$ count pairs at distance at most $r_h$. Datasets are finite rational sets on the line, adjacent under one addition or removal. Define
\[
 \mu_R(P)=\max_{x\in\R}|P\cap[x-R,x+R]|,\qquad
 \omega_P(r)=\max_{\mathbf a\in\mathcal S_r(P)}\|\mathbf a-\F(P)\|_\infty.
\]
The second quantity measures the largest count change achievable in $r$ edits. Deleting $d$ points loses at most $d\mu_R(P)$ pairs at each scale; inserting $i$ points creates at most $i\mu_R(P)+\binom i2$. Consequently
\begin{equation}\label{eq:localmodulus}
 \omega_P(r)\le r\mu_R(P)+\binom r2.
\end{equation}

\begin{theorem}[Private release from the local spectrum]\label{thm:private}
For public rational $0<\varepsilon\le1$ and $0<\beta<1$, there is a pure $\varepsilon$-differentially private mechanism that always returns a rationally realizable proximity profile. It requires no public bound on dataset size or output counts. For $n=|P|$, an integer
\[
 b_n=O\!\left(\frac{q\log(n+q/\varepsilon+2)+\log(1/\beta)}{\varepsilon}\right)
\]
can be chosen so that, with probability at least $1-\beta$, the released profile lies in $\mathcal S_{b_n-1}(P)$. Its expected $\ell_\infty$ error is at most $\omega_P(b_n-1)+\beta$. Exact sampling uses expected time
\[
 (q+2)^{O(b_n+1)}(n+b_n+q+2)^{O(q+1)}\poly(L+\ell_{\varepsilon,\beta}),
\]
where $\ell_{\varepsilon,\beta}$ is the parameter encoding length. This is polynomial in $n,L+\ell_{\varepsilon,\beta},1/\beta$ for fixed $q,\varepsilon$.
\end{theorem}

\paragraph*{Why only a local spectrum is needed.}
Use a fixed rational prior $\pi$ on nondecreasing count vectors, obtained by independently sampling their increments with mass $p(j)=3\cdot2^{-3\lfloor\log_2(j+1)\rfloor-2}$. Every such vector is realizable by sufficiently separated pairs. Set $\tau=(1+\varepsilon/2)^{-1}$ and choose the logarithmic cap $b_n$ so that $b_{n+1}-b_n\in\{0,1\}$ and $\tau^{b_n}/\pi(\F(P))\le\beta/(n+C)^2$ for a public constant $C$. The construction and bounds are explicit in Appendix~\ref{app:privacy}.

Both $\rho_P(\mathbf a)$ and the cap change by at most one on adjacent inputs. Thus $c_P(\mathbf a)=\min\{\rho_P(\mathbf a),b_n\}$ has sensitivity one, and probabilities proportional to $\pi(\mathbf a)\tau^{c_P(\mathbf a)}$ satisfy pure $\varepsilon$-privacy. The identity
\[
 \pi(\mathbf a)\tau^{c_P(\mathbf a)}
 =\tau^{b_n}\pi(\mathbf a)
 +\mathbf1[\rho_P(\mathbf a)<b_n]\pi(\mathbf a)
       (\tau^{\rho_P(\mathbf a)}-\tau^{b_n})
\]
expresses the distribution as a public baseline plus finitely many positive corrections. Theorem~\ref{thm:main}(1) supplies exactly those corrections and their distances. Rational integer weights and an exact prior sampler avoid floating-point privacy errors. The baseline mixture probability is at most $\beta/(n+C)^2$; all remaining outputs have nearby witnesses. Its finite first moment gives the stated expected error. Only the profile is released, not a witness or the computed cap. Privacy is a guarantee on the distribution of that output, not on observable implementation timing.

For fixed $q,\varepsilon,\beta$, the high-probability count error is $O(\mu_R(P)\log(n+2)+\log^2(n+2))$. This is an instance-dependent guarantee, not a minimax improvement or an instance-optimality claim. The running-time exponent depends on $1/\varepsilon$, and exact fair-bit sampling has an expected, not worst-case, time bound. The privacy parameter is $(\varepsilon,0)$; $\beta$ controls utility.

%% file: privacy_appendix.tex
\section{Exact private release from local spectra}\label{app:privacy}

We prove Theorem~\ref{thm:private}. The radii and the rational parameters
$0<\varepsilon\le1$ and $0<\beta<1$ are public. The input domain consists
of all finite rational point sets on the line, with add/remove adjacency;
there is no cardinality restriction. Inverse distances continue to allow
arbitrary real insertions. The mechanism releases only a count profile.
Its cap, local spectrum, minimum distances, and realizing edits remain
internal.
The function $\rho_P$ is defined using the same public statistics on
every input. For any nonempty level set, its minimum exists: the
possible costs form a nonempty set of nonnegative integers. Thus no
compactness assumption on the real insertion locations is needed.
The spectrum theorem computes these unrestricted distances exactly
when they are below the requested budget.

\paragraph*{A public prior with an exact sampler.}
For an integer $j\ge0$, put
\[
 \ell(j)=\lfloor\log_2(j+1)\rfloor,\qquad
 p(j)=3\cdot2^{-3\ell(j)-2}.
\]
The block $\{2^\ell-1,\ldots,2^{\ell+1}-2\}$ contains $2^\ell$
integers and has total mass $3/4^{\ell+1}$, so $p$ is a probability
mass function. It satisfies
\begin{equation}\label{eq:privacy-prior-properties}
 p(j)\ge\frac{3}{4(j+1)^3},
 \qquad \mathbb E_{J\sim p}J=\frac34.
\end{equation}
For the second identity, a sample conditional on block $\ell$ has mean
$\frac32(2^\ell-1)$, and summing against $3/4^{\ell+1}$ gives $3/4$.
The first inequality follows from $2^{\ell(j)}\le j+1$.

To sample exactly, read pairs of independent fair bits, continuing on
$00$ and stopping on the first different pair. Let $\ell$ be the number
of continuations. Then $\Pr[\ell=s]=3/4^{s+1}$. Read $\ell$ fresh fair
bits to obtain a uniform integer $J$ in $\{0,\ldots,2^\ell-1\}$ and
return $2^\ell-1+J$. Since $\mathbb E\ell=1/3$, this takes
$2\mathbb E(\ell+1)+\mathbb E\ell=3$ random bits in expectation.
The geometric tail of $\ell$ also gives finite expected arithmetic
cost and output bit length.
Indeed, the returned integer has at most $\ell+1$ binary digits,
and it can be constructed by shifts and addition in time polynomial
in $\ell+1$. This observation matters because the support is
unbounded: exact sampling is efficient in the expected bit model,
without treating an arbitrarily large sampled integer as a
constant-size object. Every occurrence of $\ell(j)$ in the
implementation is obtained from the bit length of $j+1$, rather
than by a numerical logarithm.

Let
$\mathcal A=\{\mathbf a\in\mathbb Z_{\ge0}^q:
a_1\le\cdots\le a_q\}$.
For $\mathbf a\in\mathcal A$, set $a_0=0$,
$\Delta_h=a_h-a_{h-1}$, and use the public prior
\begin{equation}\label{eq:privacy-prior}
 \pi(\mathbf a)=\prod_{h=1}^q p(\Delta_h)
       =3^q2^{-h(\mathbf a)},\qquad
 h(\mathbf a)=\sum_{h=1}^q(3\ell(\Delta_h)+2).
\end{equation}
Independent increment samples followed by cumulative summation sample
this prior exactly. Its expected largest coordinate is
$\mathbb E_\pi a_q=3q/4$.

Every profile in $\mathcal A$ is rationally realizable. To see this,
make $\Delta_j$ pairs of type $j$, with separation $r_1/2$ if $j=1$
and $(r_{j-1}+r_j)/2$ otherwise. A type-$j$ pair is counted precisely
at thresholds $h\ge j$. Place successive left endpoints at multiples
of $3R$; each right endpoint is at most $R$ farther right. Distances
between different pairs exceed $R$, and the resulting profile is
$\mathbf a$. This construction uses $2a_q$ points, with the empty
set realizing the zero vector. Thus the prior's whole support is
geometrically consistent, although its canonical realizations need
not have the input's cardinality.

Write $M_n=\binom n2$. Every increment of $\F(P)$ is at most $M_n$,
and $2(M_n+1)\le(n+2)^2$. Equation~\eqref{eq:privacy-prior-properties}
therefore implies
\begin{equation}\label{eq:privacy-true-mass}
 \pi(\F(P))\ge(n+2)^{-6q}.
\end{equation}
This lower bound is used only for utility; it does not restrict the
common output support.

\paragraph*{Choosing a stable cap.}
Define the following public quantities:
\begin{equation}\label{eq:privacy-parameters}
 \tau=(1+\varepsilon/2)^{-1},\qquad
 \kappa=6q+2,\qquad
 C=\left\lceil\frac{\kappa}{1-\tau}\right\rceil+2.
\end{equation}
For $n\ge0$, choose the smallest nonnegative integer $b_n$ satisfying
\begin{equation}\label{eq:privacy-cap}
 (n+C)^\kappa\tau^{b_n}\le\beta.
\end{equation}
This integer exists and is positive. It is nondecreasing in $n$.
Furthermore, using $\log(1+x)\le x$ and $-\log\tau\ge1-\tau$,
\[
 \log\left(\tau
       \left(\frac{n+C+1}{n+C}\right)^\kappa\right)
 \le -(1-\tau)+\frac{\kappa}{n+C}\le0.
\]
Hence feasibility of $b_n$ at $n$ implies feasibility of $b_n+1$ at
$n+1$, proving $b_{n+1}-b_n\in\{0,1\}$.

For a fixed attainable profile, the triangle inequality gives
$|\rho_P(\mathbf a)-\rho_{P'}(\mathbf a)|\le1$ on adjacent inputs.
Explicitly, any realization $Q$ has
$|P\triangle Q|\le|P'\triangle Q|+1$; minimizing over the same
level set and then interchanging $P,P'$ proves the claim.
The minimum of two functions that each change by at most one has the
same property: both arguments at one input are at most their
counterparts at the other input plus one, and conversely. It follows
that
\[
 c_P(\mathbf a)=\min\{\rho_P(\mathbf a),b_{|P|}\}
\]
has sensitivity one. In particular, the dependence of the cap on
private cardinality is compatible with this sensitivity bound.

\paragraph*{Privacy of the distribution.}
Define
\begin{equation}\label{eq:privacy-distribution}
 \Pr[\mathcal M(P)=\mathbf a]
   =\frac{\pi(\mathbf a)\tau^{c_P(\mathbf a)}}{Z_P},
 \qquad
 Z_P=\sum_{\mathbf a\in\mathcal A}
             \pi(\mathbf a)\tau^{c_P(\mathbf a)}.
\end{equation}
The sum is well defined, with
$0<\pi(\F(P))\le Z_P\le1$. For adjacent inputs, every ratio of
unnormalized weights lies in $[\tau,\tau^{-1}]$. Summation gives the
same bounds for the ratio of normalizers. Thus each output
probability ratio is at most
$\tau^{-2}=\exp(2\log(1+\varepsilon/2))\le e^\varepsilon$.
Summing over any output event proves pure $\varepsilon$-differential
privacy on the entire input domain. The parameter $\beta$ is a utility
failure probability and contributes no privacy failure term.
The support $\mathcal A$ and its prior are identical for every
input. The infinite sums cause no difficulty: they are nonnegative
and bounded by one, so the pointwise weight inequalities pass
directly to their sums. In particular, the mechanism never
restricts its output support to a data-dependent local spectrum.

\paragraph*{Utility from the finite correction set.}
Fix an input, put $b=b_n$, and let
$E_P=\mathcal S_{b-1}(P)$. The identity
\begin{equation}\label{eq:privacy-mixture}
 \pi(\mathbf a)\tau^{c_P(\mathbf a)}
 =\tau^b\pi(\mathbf a)
  +\mathbf1[\mathbf a\in E_P]\pi(\mathbf a)
       \bigl(\tau^{\rho_P(\mathbf a)}-\tau^b\bigr)
\end{equation}
expresses the weights as a public-prior component of total mass
$\tau^b$ and finitely many positive corrections. After normalization,
the prior component has mixture probability
\[
 \theta_P=\frac{\tau^b}{Z_P}
 \le \frac{\tau^b}{\pi(\F(P))}
 \le(n+C)^{6q}\tau^b
 \le\frac{\beta}{(n+C)^2}.
\]
Every correction output belongs to $E_P$. In particular,
\[
 \Pr[\rho_P(\mathcal M(P))\ge b]
 \le\theta_P\le\frac{\beta}{(n+C)^2}\le\beta.
\]
A profile at distance exactly $b$ belongs to the baseline part, so
the guaranteed edit radius is $b-1$. Theorem~\ref{thm:main}(1)
supplies rational witnesses for all profiles in $E_P$.
Only this finite set requires inverse-distance computation.
Profiles at or above the cap are handled together through the
prior component, with no feasibility test or distance evaluation
for individual tail outcomes. The normalization is consequently
the finite rational expression
\[
 Z_P=\tau^b+\sum_{\mathbf a\in E_P}
       \pi(\mathbf a)(\tau^{d_{\mathbf a}}-\tau^b),
 \qquad d_{\mathbf a}=\rho_P(\mathbf a).
\]

Correction outputs have error at most $\omega_P(b-1)$. A prior
output has expected error at most $M_n+3q/4$, because every true
count is at most $M_n$ and the prior's largest coordinate has mean
$3q/4$. Consequently
\begin{align*}
 \mathbb E\|\mathcal M(P)-\F(P)\|_\infty
 &\le \omega_P(b-1)
      +\frac{\beta}{(n+C)^2}\left(M_n+\frac{3q}{4}\right)\\
 &\le \omega_P(b-1)+\beta.
\end{align*}
The last inequality uses $C\ge6q+4$, which implies
$M_n+3q/4\le(n+C)^2$. Combined with
\eqref{eq:localmodulus}, this proves the stated local-occupancy
accuracy. The nearby witness need not be the prior's canonical
separated-pair realization and is not released.

\paragraph*{Sampling with integer weights.}
Write $\tau=u/v$ in lowest terms, with $0<u<v$. The local-spectrum
algorithm computes $E_P$ and every exact distance
$d_{\mathbf a}=\rho_P(\mathbf a)<b$. This set is nonempty because it
contains $\F(P)$. Put $H=\max_{\mathbf a\in E_P}h(\mathbf a)$.
Multiplying the component masses in \eqref{eq:privacy-mixture} by
the common denominator $v^b2^H$ gives the integers
\begin{equation}\label{eq:privacy-integer-weights}
 \begin{split}
 W_0&=u^b2^H,\\
 W_{\mathbf a}
  &=3^q2^{H-h(\mathbf a)}
       \bigl(u^{d_{\mathbf a}}v^{b-d_{\mathbf a}}-u^b\bigr),
       \qquad \mathbf a\in E_P .
 \end{split}
\end{equation}
Their sum is $W=Z_Pv^b2^H$. Draw a uniform integer in
$\{0,\ldots,W-1\}$ and select a component by consecutive intervals
of lengths $W_0,(W_{\mathbf a})_{\mathbf a\in E_P}$. Component zero
returns an independent sample from $\pi$; component $\mathbf a$
returns that profile. The baseline may itself return an exceptional
profile: this overlap is exactly what
\eqref{eq:privacy-mixture} requires.
To verify this directly, for an exceptional profile its probability
is $(W_0\pi(\mathbf a)+W_{\mathbf a})/W$, which simplifies to
$\pi(\mathbf a)\tau^{d_{\mathbf a}}/Z_P$. For any other profile
the correction is absent and the probability is
$W_0\pi(\mathbf a)/W=\pi(\mathbf a)\tau^b/Z_P$.
All correction weights are strictly positive because
$d_{\mathbf a}<b$ and $0<\tau<1$.

A uniform integer below $W>1$ is obtained from
$\lceil\log_2W\rceil$ fair bits by rejecting values at least $W$.
Acceptance probability exceeds $1/2$, so fewer than two trials are
needed in expectation; $W=1$ needs no bits. This procedure and the
prior sampler realize \eqref{eq:privacy-distribution} exactly.
There is no floating-point evaluation or rounding of exponential
probabilities.

The cap is also computed exactly. Writing
$\beta=p_\beta/q_\beta$, condition \eqref{eq:privacy-cap} is the
integer comparison
\[
 q_\beta(n+C)^\kappa u^b\le p_\beta v^b.
\]
Successive multiplication, or doubling followed by binary search,
finds the smallest feasible $b$ using polynomially many operations
in $b$ and the relevant integer bit lengths.

\paragraph*{Bit complexity and parameter dependence.}
Every exceptional profile has a realization with at most $n+b-1$
points. Its coordinates and increments are thus at most
$\binom{n+b-1}{2}$, so
$H=O(q\log(n+b+2))$. Since $Z_P\le1$, the nonnegative weights and
all their partial sums are at most $v^b2^H$. Their bit lengths are
therefore
$O(b\log v+q\log(n+b+2))$. The number of exceptional profiles is at
most $(n+b+2)^{O(q)}$ and is already covered by the spectrum
algorithm's output bound. Computing the weights, selecting a
component, and drawing the prior take only additional expected
polynomial bit complexity in these quantities. Rare prior draws
can have long encodings, but their geometric bit-length tail makes
this expectation finite. This is an expected running-time statement,
not a bounded worst-case random-bit claim.
Integer powers up to exponent $b$ can be tabulated once and reused
for all profiles. Prefix sums of the component weights allow
selection by binary search; none of these steps enumerates the
prior's infinite support. A baseline draw requires $q$ independent
increment samples. Forming their cumulative sums adds only
polynomial cost in their total bit length and in $q$, whose
expectation is finite by the geometric tail established above.

With $\lambda=\log(1/\tau)$, the exact cap equals
\[
 b_n=\left\lceil
       \frac{\kappa\log(n+C)+\log(1/\beta)}{\lambda}
      \right\rceil.
\]
For $0<\varepsilon\le1$,
$\varepsilon/3\le\lambda\le\varepsilon/2$ and
$C=O(q/\varepsilon+1)$. These inequalities give the claimed bound
on $b_n$. Applying Theorem~\ref{thm:main}(1), with $t=q$ for the
cumulative thresholds, and the preceding arithmetic bounds gives
the expected running time in Theorem~\ref{thm:private}. Its
exponential factor is
\[
 (n+C)^{O(\kappa\log(q+2)/\lambda)}
 (1/\beta)^{O(\log(q+2)/\lambda)}.
\]
Thus the time is polynomial in $n,L+\ell_{\varepsilon,\beta},1/\beta$ for fixed
$q,\varepsilon$. Neither a uniform polynomial dependence on
$1/\varepsilon$ nor polynomial time in $\log(1/\beta)$ is claimed.
This completes the proof of Theorem~\ref{thm:private}.

\paragraph*{Comparison with the full inverse-sensitivity law.}
On the same public prior, consider probabilities proportional to
$\pi(\mathbf a)\tau^{\rho_P(\mathbf a)}$. Clipping only increases
weights, and the total increase is at most $\tau^b$. The normalized
clipped distribution is therefore a mixture of the normalized
unclipped distribution and these added weights, with mixture
probability at most $\tau^b/Z_P$. Their total variation distance
is at most $\beta/(n+C)^2$. This comparison does not relax the
mechanism's pure privacy guarantee.
More explicitly, if $Z_\infty$ is the unclipped normalizer, then
$0<Z_\infty\le Z_P$ and
$Z_P-Z_\infty\le\tau^b$. The clipped distribution contains the
unclipped distribution with mixture coefficient
$Z_\infty/Z_P$; its remaining coefficient bounds their total
variation distance. Both distributions use the same public prior.

\paragraph*{Other Boolean-affine profiles.}
For arbitrary $q$ pair counts described by $t$ affine atoms, the same
construction uses the product prior $\prod_h p(a_h)$ directly on
$\mathbb Z_{\ge0}^q$. The true-profile mass bound and first-moment
bound remain valid. Globally unattainable profiles have
$\rho_P=+\infty$, and their clipped cost is $b_n$, so sensitivity
one still holds. Pure privacy, the nearby-realization probability,
and the expected local-modulus error bound follow unchanged, with
expected running time
$(t+2)^{O(b_n+1)}(n+b_n+t+2)^{O(q+1)}
\poly(L+\ell_{\varepsilon,\beta})$.
Always-realizable output is specific to the cumulative-profile
prior: the generic product prior can return an impossible profile
only through its baseline component, whose probability has already
been bounded.

%% file: main.bbl
\begin{thebibliography}{99}
\bibitem{asiduchi} H. Asi and J. C. Duchi. \emph{Instance-optimality in differential privacy via approximate inverse sensitivity mechanisms}. Advances in Neural Information Processing Systems 33, 2020. \href{https://papers.neurips.cc/paper_files/paper/2020/hash/a267f936e54d7c10a2bb70dbe6ad7a89-Abstract.html}{Proceedings entry}.
\bibitem{turnpike} S. S. Skiena, W. D. Smith, and P. Lemke. \emph{Reconstructing sets from interpoint distances (extended abstract)}. Proc. 6th Annual Symposium on Computational Geometry, 1990. \url{https://doi.org/10.1145/98524.98598}.
\bibitem{kneis2008} J. Kneis, A. Langer, and P. Rossmanith.
\emph{Improved Upper Bounds for Partial Vertex Cover}. WG 2008, LNCS 5344, 240--251.
\url{https://doi.org/10.1007/978-3-540-92248-3_22}.
\bibitem{sampling2022} M. Bodirsky, M. Mamino, and C. Viola.
\emph{Piecewise Linear Valued CSPs Solvable by Linear Programming Relaxation}.
ACM Transactions on Computational Logic 23(1), Article 7, 2022.
\url{https://doi.org/10.1145/3488721}. Preprint: \url{https://arxiv.org/abs/1912.09298}.
\bibitem{tvpi} D. S. Hochbaum and J. Naor.
\emph{Simple and Fast Algorithms for Linear and Integer Programs with Two Variables Per Inequality}. SIAM Journal on Computing 23(6), 1179--1192, 1994.
\url{https://doi.org/10.1137/S0097539793251876}.
\bibitem{semilinear} J. Cardinal and Y. Yuditsky.
\emph{Compact Representation of Semilinear and Terrain-Like Graphs}. ESA 2025, LIPIcs 351, Article 67.
\url{https://doi.org/10.4230/LIPIcs.ESA.2025.67}.
\bibitem{tww3} \'E. Bonnet, C. Geniet, E. J. Kim, S. Thomass\'e, and R. Watrigant.
\emph{Twin-width III: Max Independent Set, Min Dominating Set, and Coloring}. ICALP 2021, LIPIcs 198, 35:1--35:20.
\url{https://doi.org/10.4230/LIPIcs.ICALP.2021.35}.
\bibitem{balaban2025} J. Balab\'an, D. Mock, and P. Rossmanith.
\emph{Solving Partial Dominating Set and Related Problems Using Twin-Width}.
MFCS 2025, LIPIcs 345, Article 13.
\url{https://doi.org/10.4230/LIPIcs.MFCS.2025.13}.
\bibitem{tww4} \'E. Bonnet, U. Giocanti, P. Ossona de Mendez, P. Simon, S. Thomass\'e, and S. Toru\'nczyk.
\emph{Twin-width IV: Ordered Graphs and Matrices}. STOC 2022, 924--937.
\url{https://doi.org/10.1145/3519935.3520037}.
\bibitem{marx2005} D. Marx.
\emph{Efficient Approximation Schemes for Geometric Problems?} ESA 2005, LNCS 3669, 448--459.
\url{https://doi.org/10.1007/11561071_41}.
\bibitem{cai2008} L. Cai.
\emph{Parameterized Complexity of Cardinality Constrained Optimization Problems}.
The Computer Journal 51(1), 102--121, 2008.
\url{https://doi.org/10.1093/comjnl/bxm086}.
\bibitem{cygan2015} M. Cygan, F. V. Fomin, \L. Kowalik, D. Lokshtanov, D. Marx, M. Pilipczuk, M. Pilipczuk, and S. Saurabh.
\emph{Parameterized Algorithms}. Springer, 2015. Theorem 13.4 and Corollary 14.23.
\url{https://doi.org/10.1007/978-3-319-21275-3}.
\bibitem{mcsherry2007} F. McSherry and K. Talwar.
\emph{Mechanism Design via Differential Privacy}. FOCS 2007, 94--103.
\url{https://doi.org/10.1109/FOCS.2007.66}.
\bibitem{knrs2013} S. P. Kasiviswanathan, K. Nissim, S. Raskhodnikova, and A. Smith.
\emph{Analyzing Graphs with Node Differential Privacy}. TCC 2013, LNCS 7785, 457--476.
\url{https://doi.org/10.1007/978-3-642-36594-2_26}.
\bibitem{adenali2026} I. Aden-Ali, A. Sealfon, A. Smith, T. Steinke, and J. Ullman.
\emph{Node Differential Privacy via Node-Stable Graph Projections}. Preprint, 2026.
\url{https://arxiv.org/abs/2611.33672}.
\bibitem{heggernes2015} P. Heggernes, P. van 't Hof, D. Meister, and Y. Villanger.
\emph{Induced Subgraph Isomorphism on Proper Interval and Bipartite Permutation Graphs}.
Theoretical Computer Science 562, 252--269, 2015.
\url{https://doi.org/10.1016/j.tcs.2014.10.002}.
\bibitem{bougeret2015extended} M. Bougeret, N. Bousquet, R. Giroudeau, and R. Watrigant.
\emph{Parameterized Complexity of the Sparsest $k$-Subgraph Problem in Chordal Graphs}.
Unpublished extended author manuscript, file version 16 April 2015, Theorem 6.
\url{https://www.lirmm.fr/~bougeret/publis/ToCS-revised1-16-04-15.pdf}.
\bibitem{clark1990} B. N. Clark, C. J. Colbourn, and D. S. Johnson.
\emph{Unit Disk Graphs}. Discrete Mathematics 86(1--3), 165--177, 1990.
\url{https://doi.org/10.1016/0012-365X(90)90358-O}.

\bibitem{gonzalez1985} T. F. Gonzalez. Clustering to minimize the maximum intercluster distance. \emph{Theoretical Computer Science} 38:293--306, 1985. \href{https://doi.org/10.1016/0304-3975(85)90224-5}{doi:10.1016/0304-3975(85)90224-5}.
\bibitem{watrigant2014} R. Watrigant, M. Bougeret, and R. Giroudeau. Approximating the Sparsest $k$-Subgraph in Chordal Graphs. In \emph{WAOA 2013}, LNCS 8447, 2014. \href{https://doi.org/10.1007/978-3-319-08001-7_7}{doi:10.1007/978-3-319-08001-7\_7}.
\bibitem{kratochvil2021} J. Kratochv\'il, T. Masa\v{r}\'ik, and J. Novotn\'a. $\mathcal U$-Bubble Model for Mixed Unit Interval Graphs and Its Applications: The MaxCut Problem Revisited. \emph{Algorithmica} 83:3649--3680, 2021. \href{https://doi.org/10.1007/s00453-021-00837-4}{doi:10.1007/s00453-021-00837-4}.
\bibitem{lampis2014} M. Lampis. Parameterized Approximation Schemes Using Graph Widths. In \emph{ICALP 2014}, LNCS 8572, pages 775--786, 2014. \href{https://arxiv.org/abs/1311.2466}{arXiv:1311.2466}.
\bibitem{alimi2026} M. Alimi, T. M\"omke, A. Popa, and M. Ruderer. NP-Hardness and a PTAS for Maximum Interval Multicover, with Applications to Dense Subgraphs. Preprint, 2026. \href{https://arxiv.org/abs/2611.04889}{arXiv:2611.04889}.
\bibitem{ahmadzadeh2026} H. Ahmadzadeh and M. Alimi. An EPTAS for Max-Cut on Interval Graphs. Preprint, 2026. \href{https://arxiv.org/abs/2611.16076}{arXiv:2611.16076}.

\bibitem{petrank1994} E. Petrank. The hardness of approximation: Gap location. \emph{Computational Complexity} 4:133--157, 1994. \url{https://doi.org/10.1007/BF01202286}.
\bibitem{bansal2016} N. Bansal, T. Oosterwijk, T. Vredeveld, and R. van der Zwaan. Approximating Vector Scheduling: Almost Matching Upper and Lower Bounds. \emph{Algorithmica} 76:1077--1096, 2016. \url{https://doi.org/10.1007/s00453-016-0116-0}.

\bibitem{adhikary2021} R. Adhikary, K. Bose, S. Mukherjee, and B. Roy. Complexity of Maximum Cut on Interval Graphs. In \emph{SoCG 2021}, LIPIcs 189, 7:1--7:11. \url{https://doi.org/10.4230/LIPIcs.SoCG.2021.7}.
\bibitem{george2025} F. George, A. Louis, and R. Paul. Triangles Improve $0.878$ Approximation for Maxcut. In \emph{APPROX/RANDOM 2025}, LIPIcs 353, 27:1--27:25. \url{https://doi.org/10.4230/LIPIcs.APPROX/RANDOM.2025.27}.
\bibitem{corneil1995} D. G. Corneil, H. Kim, S. Natarajan, S. Olariu, and A. P. Sprague. Simple linear time recognition of unit interval graphs. \emph{Information Processing Letters} 55(2), 99--104, 1995. \url{https://doi.org/10.1016/0020-0190(95)00046-F}.
\end{thebibliography}
